\documentclass[acmsmall, screen]{acmart}

\usepackage{xcolor-material}
\usepackage[inline,shortlabels]{enumitem}
\usepackage{setspace}
\usepackage{multirow}
\usepackage[most]{tcolorbox}
\colorlet{papergray}{gray!10}
\tcbset{paperbox/.style={
  colback=papergray,
  colframe=black!42.5,
  colbacktitle=black!70,
  coltitle=white,
  boxrule=0.5pt,
  titlerule=0.45pt,
  fonttitle=\small\bfseries,
  fontupper=\small,
  boxsep=0pt,
  left=4pt,
  right=4pt,
  top=3pt,
  bottom=3pt,
  toptitle=3pt,
  bottomtitle=3pt,
  sharp corners
}}
\tcbset{rqbox/.style={paperbox,before skip=5pt,after skip=5pt}}

\usepackage[linesnumbered,vlined,ruled,algonl]{algorithm2e}

\SetKwFunction{kllCompressFn}{\kllCompress}
\SetKwFunction{kllEstimateFrequencyFn}{\kllEstimateFrequency}
\SetKwFunction{kllGetCountInRangeFn}{\kllGetCountInRange}
\SetKwFunction{kllGetRankFn}{\kllGetRank}
\SetKwFunction{kllMergeFn}{\kllMerge}
\SetKwFunction{kllRebuildFn}{\kllRebuild}
\SetKwFunction{kllUpdateFn}{\kllUpdate}

\SetKwFunction{rskEstimateFn}{\rskEstimate}
\SetKwFunction{rskResizeFn}{\rskResize}
\SetKwFunction{rskFindBucketFn}{\rskFindBucket}
\SetKwFunction{rskHashFn}{\rskHash}
\SetKwFunction{rskMergeFn}{\rskMerge}
\SetKwFunction{rskRecoverPartitionHashFn}{\rskRecoverPartitionHash}
\SetKwFunction{rskReinsertFn}{\rskReinsert}
\SetKwFunction{rskRedistributeRowFn}{\rskRedistributeRow}
\SetKwFunction{rskPartitionFn}{\rskPartition}
\SetKwFunction{rskUpdateFn}{\rskUpdate}
\SetKwFunction{rskModInverseFn}{\rskModInverse}

\SetKwProg{Fn}{Procedure}{}{end}

\SetCommentSty{commentstyle}

\SetKwSty{keywordstyle}

\SetAlFnt{\small}
\SetAlCapFnt{\small\sffamily}%
\SetAlCapNameFnt{\small\sffamily\bfseries}%

\SetFuncArgSty{texttt}      
\SetArgSty{textnormal}      

\SetVlineSkip{1pt}

\SetAlgoSkip{}

\DontPrintSemicolon

\newcommand{\FuncCall}[2]{\texttt{\textbf{#1}}(#2)}

\let\oldnl\nl
\newcommand{\nonl}{\renewcommand{\nl}{\let\nl\oldnl}}

\renewcommand{\BlankLine}{\vskip 0.5ex}

\usepackage{subcaption}

\usepackage{colortbl}
\usepackage{tabularx}
\usepackage{ragged2e}  
\usepackage{array}

\usepackage{makecell}

\renewcommand\theadfont{\bfseries}
\newcolumntype{R}{>{\RaggedRight\arraybackslash}X}

\usepackage[column=Q]{cellspace}
\usepackage{amsthm}
\newtheorem{theorem}{Theorem}
\newtheorem{lemma}{Lemma}

\newtheorem{definition}{Definition}
\makeatletter
\let\c@lemma\c@theorem
\let\c@corollary\c@theorem
\let\c@definition\c@theorem
\makeatother

\usepackage{tikz}
\usetikzlibrary{arrows.meta, shapes.geometric, calc, intersections}
\definecolor{figRed}{HTML}{E57373}
\definecolor{figBlue}{HTML}{4FC3F7}
\definecolor{figGreen}{HTML}{80C784}
\definecolor{figYellow}{HTML}{FFF176}

\definecolor{figPinkFill}{HTML}{FFCDD2}
\definecolor{figBlueFill}{HTML}{BBDEFB}
\definecolor{figGreenFill}{HTML}{C8E6C9}
\definecolor{figYellowFill}{HTML}{FFF9C4}
\definecolor{figOrangeFill}{HTML}{FFE0B3}

\definecolor{figCompFill}{HTML}{EEEEEE}
\definecolor{figMiniCompFill}{HTML}{F5F5F5}

\definecolor{figPurple}{HTML}{311B92}
\definecolor{figHatchOrange}{HTML}{F4511E}

\definecolor{figEvalData}{HTML}{F2F3F5}
\definecolor{figEvalOrangeLight}{HTML}{FFF0D9}
\definecolor{figEvalBlueLight}{HTML}{DCEEFF}

\newcommand{\figfont}{\footnotesize}
\newcommand{\figtinyfont}{\scriptsize}

\newlength{\figkllunit}
\newlength{\figopsunit}
\newlength{\figdagunit}
\newlength{\figevalunit}
\newcommand{\figlinewidth}{0.6pt}
\newcommand{\figthinlinewidth}{0.45pt}

\tikzset{
  fig base/.style={
    line cap=round,
    line join=round,
    line width=\figlinewidth,
    font=\figfont
  },
  fig arrow/.style={
    -{Triangle[length=4.8pt, width=3.6pt]}
  },
  fig dotted/.style={
    densely dotted,
    line width=\figthinlinewidth
  },
  fig marker/.style={
    draw=black,
    line width=\figthinlinewidth
  },
  fig slash/.style={
    draw=figHatchOrange,
    line width=\figthinlinewidth
  },
}

\newcommand{\figinlineball}[2][3.2pt]{%
  \vcenter{\hbox{\tikz{%
    \filldraw[fig marker, fill=#2]
      (0,0) circle[radius=#1];
  }}}%
}

\newcommand{\opsRingRadius}{16\figopsunit}
\newcommand{\opsDotSize}{3\figopsunit}
\newcommand{\opsDotRadius}{\dimexpr\opsDotSize/2\relax}
\newcommand{\opsBucketSize}{4.5\figopsunit}
\newcommand{\opsCellSize}{9\figopsunit}

\newcommand{\opsInsetWidth}{29\figopsunit}
\newcommand{\opsInsetHeight}{11\figopsunit}
\newcommand{\opsInsetGap}{0.75\figopsunit}
\newcommand{\opsInsetRowGap}{0.5\figopsunit}
\newcommand{\opsInsetRingGap}{3\figopsunit}
\newcommand{\opsInsetCompHeight}{%
  \dimexpr\opsDotSize+\opsInsetGap*2\relax}
\newcommand{\opsInsetCompWidth}[1]{%
  \dimexpr\opsDotSize*#1+\opsInsetGap*2\relax}

\tikzset{
  ops picture/.style={
    fig base,
    x=\figopsunit,
    y=\figopsunit,
    node distance=6\figopsunit and 34\figopsunit
  },
  ops ring/.style={
    circle,
    draw,
    minimum size=\dimexpr\opsRingRadius*2\relax,
    inner sep=0pt,
    outer sep=0pt
  },
  ops dot/.style={
    fig marker,
    circle,
    fill=#1,
    minimum size=\opsDotSize,
    inner sep=0pt,
    outer sep=0pt
  },
  ops bucket/.style={
    rectangle,
    draw,
    fill=#1,
    minimum size=\opsBucketSize,
    inner sep=0pt,
    outer sep=0pt
  },
  ops cell/.style={
    ops bucket=#1,
    minimum size=\opsCellSize
  },
  ops label/.style={
    inner sep=0pt
  },
  ops inset/.style={
    fig dotted,
    rectangle,
    draw,
    minimum width=\opsInsetWidth,
    minimum height=\opsInsetHeight,
    inner sep=0pt,
    outer sep=0pt
  },
  ops compactor/.style={
    rectangle,
    draw,
    fill=figMiniCompFill,
    minimum height=\opsInsetCompHeight,
    minimum width=\opsInsetCompWidth{#1},
    inner sep=0pt,
    outer sep=0pt
  },
  ops inset label/.style={
    ops label,
    font=\figtinyfont
  }
}

\newcommand{\figevalradius}{5.94pt}
\tikzset{
  eval picture/.style={
    fig base,
    x=\figevalunit,
    y=\figevalunit,
    node distance=1.5\figevalunit and 10.5\figevalunit
  },
  eval box/.style={
    draw,
    minimum height=6.6\figevalunit,
    minimum width=21.5\figevalunit
  },
  eval pill/.style={
    eval box,
    rounded corners=\figevalradius,
    inner ysep=0pt
  },
  eval div/.style={
    dash pattern=on 3pt off 3pt,
    line width=\figthinlinewidth
  }
}

\newcommand{\opsSplitDot}[3]{%
  \begin{scope}[shift={(#1)}]
    \fill[#2]
      (\opsDotRadius,0)
      arc[start angle=0, end angle=180, radius=\opsDotRadius]
      -- cycle;
    \fill[#3]
      (\opsDotRadius,0)
      arc[start angle=0, end angle=-180, radius=\opsDotRadius]
      -- cycle;
    \draw[fig marker]
      (0,0) circle[radius=\opsDotRadius]
      (-\opsDotRadius,0) -- (\opsDotRadius,0);
  \end{scope}
}

\newcommand{\figkllinset}[4]{%
  \node[ops inset, #2] (#1) {};

  \node[ops compactor=4, anchor=north east]
    (#1-top) at
    ($(#1.north east)-(\opsInsetGap,\opsInsetGap)$) {};

  \node[ops compactor=2, below=\opsInsetRowGap of #1-top]
    (#1-bottom) {};

  \node[ops inset label, anchor=west]
    at ($(#1.west |- #1-top.center)+(\opsInsetGap,0)$)
    {KLL:};

  \node[ops inset label, anchor=west]
    at ($(#1.west |- #1-bottom.center)+(\opsInsetGap,0)$)
    {\rskBktCount:\,#3};

  #4
}

\newcommand{\opsInsetSlot}[1]{%
  \dimexpr\opsInsetGap+\opsDotSize*#1-\opsDotRadius\relax}

\newcommand{\opsInsetDot}[3]{%
  \node[ops dot=#3]
    at ($(#1.west)+(\opsInsetSlot{#2},0)$) {};
}

\newcommand{\opsInsetSplitDot}[4]{%
  \coordinate (splitItem)
    at ($(#1.west)+(\opsInsetSlot{#2},0)$);
  \opsSplitDot{splitItem}{#3}{#4}
}

\newcommand{\dagHatch}[3]{%
  \draw[fig slash]
    ($(#1)+(#2,#3)-(0.7,0.85)$) --
    ($(#1)+(#2,#3)+(0.7,0.85)$);
}

\usepackage{siunitx}
\DeclareSIUnit{\kib}{\kibi\byte}
\DeclareSIUnit{\mib}{\mebi\byte}
\DeclareSIUnit{\ops}{ops}
\DeclareSIUnit{\mops}{\mega\ops\per\second}

\graphicspath{ {figures/} }
\colorlet{amaranth}{MaterialRed600}

\makeatletter
\input{t1zi4.fd}
\makeatother
\DeclareFontShape{T1}{zi4}{m}{sc}{<->ssub*zi4/m/n}{}

\newcommand{\bcircle}[1]{%
  \begin{tikzpicture}[baseline=(char.base)]
    \node[shape=circle, fill=black, text=white, inner sep=1pt, outer sep=0pt, minimum size=1.2em, font=\bfseries\rmfamily] (char) {#1};
  \end{tikzpicture}%
}

\newif\ifincludeappendix
\includeappendixtrue
\newcommand{\proofsref}{\ifincludeappendix\autoref{app:proofs}\else\href{\extendedversionurl}{the extended version}~\cite{ngoReSketchExtended2026}\fi}

\newcolumntype{E}{>{\hsize=0.28\hsize}R >{\hsize=0.72\hsize\looseness=-1\tolerance=2500}X}
\newcolumntype{I}{l ccccc cc c c}
\newenvironment{evaloverviewfloat}{\begin{table}[p]\centering}{\end{table}}
\newenvironment{lemmaenum}{\begin{enumerate}[(i),leftmargin=*,topsep=2pt,itemsep=1pt]}{\end{enumerate}}

\newlength{\tablefootnotesep}
\newcommand{\algoname}{\textsc{ReSketch}}
\newcommand{\cms}{\texorpdfstring{Count\nobreakdashes-Min Sketch}{Count-Min Sketch}}

\newcommand{\coderepo}{https://doi.org/10.5281/zenodo.25378541}
\newcommand{\extendedversionurl}{https://doi.org/10.5281/zenodo.25383161}

\newcommand{\cmark}{\ensuremath{\checkmark}}
\newcommand{\xmark}{\ensuremath{\times}}
\newcommand{\pmark}{\ensuremath{\circ}}

\newcommand{\sketchWidth}{\ensuremath{w}}
\newcommand{\sketchHeight}{\ensuremath{d}}
\newcommand{\sketchWidthNew}{\ensuremath{\sketchWidth'}}
\newcommand{\sketchMemory}{\ensuremath{M}}
\newcommand{\hashRow}[1]{\ensuremath{h_{#1}}}
\newcommand{\itemHash}{\ensuremath{\mathit{\dataKey\_hash}}}
\newcommand{\partition}{\ensuremath{\mathit{fp}}}
\newcommand{\hashPart}[1]{\ensuremath{h_{\mathit{fp}}(#1)}}
\newcommand{\hashPartSeed}[1]{\ensuremath{\mathit{seed}_{#1}}}
\newcommand{\hashPrime}{\ensuremath{p}}
\newcommand{\hashParamA}[1]{\ensuremath{a_{#1}}}
\newcommand{\hashParamB}[1]{\ensuremath{b_{#1}}}
\newcommand{\hashPlacement}{\ensuremath{y}}

\newcommand{\rskSeeds}{\ensuremath{\mathit{seeds}}}
\newcommand{\rskRing}{\ensuremath{\mathit{ring}}}
\newcommand{\rskRings}{\ensuremath{\mathit{rings}}}
\newcommand{\rskBuckets}{\ensuremath{\mathit{buckets}}}
\newcommand{\rskIndexed}[2]{\ensuremath{\rskBuckets\idxd{#1}\idxd{#2}}}
\newcommand{\rskBktCount}{\ensuremath{\mathit{count}}}
\newcommand{\rskBktQSketch}{\ensuremath{\mathit{q\_sketch}}}

\newcommand{\rskEstimate}{Query}
\newcommand{\rskExpand}{Expand}
\newcommand{\rskFindBucket}{FindBucket}
\newcommand{\rskHash}{Hash}
\newcommand{\rskMergeLabel}[1]{Enhanced#1Merge}
\newcommand{\rskMerge}{\rskMergeLabel{}}
\newcommand{\rskModInverse}{ModInverse}
\newcommand{\rskPartition}{Partition}
\newcommand{\rskRecoverPartitionHash}{RecoverFingerprint}
\newcommand{\rskRedistributeRow}{RedistRow}
\newcommand{\rskReinsert}{Reinsert}
\newcommand{\rskResize}{Resize}
\newcommand{\rskShrink}{Shrink}
\newcommand{\rskUpdate}{Update}

\newcommand{\kllParam}{\ensuremath{k}}
\newcommand{\kllLevel}{\ensuremath{l}}
\newcommand{\kllEps}{\ensuremath{\varepsilon_{\mathit{KLL}}}}
\newcommand{\kllDelta}{\ensuremath{\delta_{\mathit{KLL}}}}
\newcommand{\kllComps}{Compactors}
\newcommand{\kllCompress}{CompactKLL}
\newcommand{\kllEstimateFrequency}{QueryFrequency}
\newcommand{\kllGetCountInRange}{Query{\allowbreak}Count{\allowbreak}In{\allowbreak}Range}
\newcommand{\kllGetRank}{QueryRank}
\newcommand{\kllMerge}{MergeKLL}
\newcommand{\kllRebuild}{FilterKLL}
\newcommand{\kllUpdate}{UpdateKLL}

\newcommand{\universe}{\ensuremath{\mathcal{U}}}
\newcommand{\streamLength}{\ensuremath{N}}
\newcommand{\deltaStreamWeight}[1]{\ensuremath{\Delta \streamLength_{\mathit{#1}}}}  
\newcommand{\dataStream}{\ensuremath{S}}
\newcommand{\dataKey}[1]{\ensuremath{e_{#1}}}
\newcommand{\frequency}[1]{\ensuremath{f(#1)}}
\newcommand{\frequencyId}[2]{\ensuremath{f_{\mathit{#1}}(#2)}}
\newcommand{\frequencyEst}[1]{\ensuremath{\widehat{f}(#1)}}
\newcommand{\frequencyEstId}[2]{\ensuremath{\widehat{f}_{\mathit{#1}}(#2)}}
\newcommand{\sketchInst}[1]{\ensuremath{\mathcal{A}_{\mathit{#1}}}}
\newcommand{\withId}[2]{\ensuremath{#1_{\mathit{#2}}}}
\newcommand{\streamId}[1]{\withId{\dataStream}{#1}}
\newcommand{\streamWeightId}[1]{\withId{\streamLength}{#1}}

\newcommand{\pluseq}{\ensuremath{\mathbin{{+}{=}}}}
\newcommand{\quantileRank}{\textup{Rank}}
\newcommand{\bigO}{\ensuremath{\mathcal{O}}}
\newcommand{\idxd}[1]{\ensuremath{[#1]}}

\newcommand{\processingPeriods}[1]{\ensuremath{\mathcal{P}_{\mathit{#1}}}}
\newcommand{\structureOps}[1]{\ensuremath{\mathcal{Q}_{\mathit{#1}}}}
\newcommand{\quantileRankInclusive}[1]{\ensuremath{\widehat{\quantileRank}_{\leq}(#1)}}
\newcommand{\quantileRankExclusive}[1]{\ensuremath{\widehat{\quantileRank}_{<}(#1)}}
\newcommand{\expectedValue}[1]{\ensuremath{\mathbb{E}[#1]}}

\newcommand{\bucketCount}[3]{\ensuremath{C^{#1,#2}_{\mathit{#3}}}}
\newcommand{\bucketCountSimple}[2]{\ensuremath{C^{#1,#2}}}

\newcommand{\errorRefTotal}[3]{\ensuremath{\Xi^{#1,#2}_{\mathit{#3}}}}
\newcommand{\deltaErrorRef}[3]{\ensuremath{\xi^{#1,#2}_{\mathit{#3}}}}
\newcommand{\deltaErrorRefOp}[4]{\ensuremath{\xi^{#1,#2}_{#3 \to #4}}}

\newcommand{\expNameEndToEnd}{Proof-of-Concept Pipeline}

\includeappendixtrue

\setcopyright{cc}
\setcctype{by}
\acmJournal{PACMMOD}
\acmYear{2027}
\acmVolume{5}
\acmNumber{1 (SIGMOD)}
\acmArticle{51}
\acmMonth{2} 
\acmDOI{10.1145/3875403}

\title{\algoname{}: A Mergeable, Partitionable, and Resizable Sketch}

\author{Vinh Quang Ngo}
\orcid{0009-0005-6638-9922}
\email{vinhq@chalmers.se}

\author{Martin Hilgendorf}
\orcid{0009-0008-6333-3503}
\email{martin.hilgendorf@chalmers.se}

\author{Marina Papatriantafilou}
\orcid{0000-0001-9094-8871}
\email{ptrianta@chalmers.se}

\affiliation{%
  \department{Department of Computer Science and Engineering}
  \institution{Chalmers University of Technology and University of Gothenburg}
  \city{Gothenburg}
  \country{Sweden}
}



\begin{document}

\received{17 July 2026}
\received[revised]{19 November 2026}
\received[accepted]{12 December 2026}

\begin{abstract}
Tracking item frequencies is fundamental in data-intensive systems.
Sketches offer fast, sublinear-memory solutions with provable accuracy.
However, as recent work noted, a conventional sketch fixes its dimensions, and thus its accuracy, at construction, limiting its ability to adapt to variable possibilities and constraints during execution.
In distributed, parallel, or rolling time-window situations, this is further compounded by the need
to make resources and operations efficient and to scale elastically.
Existing designs address these demands only partially and in isolation.

We formalize three properties that address these challenges: \emph{resizability}, \emph{enhanced mergeability} (merging differently-sized sketches with controllable accuracy), and \emph{partitionability} (splitting accumulated state across workers); we also propose \algoname{}, a novel matrix-based frequency estimation sketch design that achieves all three, enabled by a key observation identifying a common challenge, and an idea
combining consistent hashing, per-bucket quantile sketching, and partition-aware hashing.
We provide an analysis methodology that can be of general interest, bounding the runtime error across
sequences of resize, merge, and partition operations.
Besides, we present an empirical study of the properties and trade-offs of \algoname{}, in comparison with baselines where possible, demonstrating its new functionality and its strong benefits in accuracy, while maintaining competitive and stable timeliness.
As \algoname{} mechanisms are orthogonal to other matrix-based sketches, we expect them to enable new use cases in modern, dynamic systems.

\end{abstract}

\maketitle

\section{Introduction}
\label{sec:intro}

Tracking item frequencies is a fundamental primitive in data-\hspace{0pt}intensive systems: it enables query optimization and join-size estimation in databases~\cite{acharyaJoinSynopsesApproximate1999, punterOmniSketchEfficientMultiDimensional2023, papapetrouSketchbasedQueryingDistributed2012}, heavy-hitter and change detection in networking~\cite{harrisCompressingDistributedNetwork2023, cormodeSketchingStreamsNet2005, yangElasticSketchAdaptive2018}, and load balancing in distributed systems~\cite{rivettiEfficientKeyGrouping2015}.
Since exact counting requires memory linear in the number of distinct items~\cite{garofalakisDataStreamManagement2016} and many applications tolerate approximation, a large body of work uses sublinear \emph{frequency-estimation sketches}~\cite{cormodeImprovedDataStream2005, charikarFindingFrequentItems2004} that provide $(\varepsilon,\delta)$-approximation: item frequencies are estimated within additive error $\varepsilon \streamLength{}$ (\streamLength{} being the dataset/stream size), with probability $\geq 1-\delta$.
These sketches typically use  a $\sketchWidth{} \times \sketchHeight{}$ counter matrix, where the width \sketchWidth{} and depth \sketchHeight{} control $\varepsilon$ and $\delta$, respectively.
Each row $i$ maps an item to one of the \sketchWidth{} buckets via a pairwise-independent hash function $\hashRow{i}$ and a $\bmod\,\sketchWidth$ operation (e.g., in \cms{} (CMS)~\cite{cormodeImprovedDataStream2005} or Count-Sketch (CS)~\cite{charikarFindingFrequentItems2004}).

\subsection{The Need for More Flexible Sketches}
\label{sec:need-flexible-sketches}
There are several scenarios---ranging from a single sketch to multi-sketch deployments---where different types of flexibility (and their synergies) would benefit sketches and their applications:
\SetEnumitemKey{introScenarios}{leftmargin=9pt, topsep=2.5pt, itemsep=3pt}%
\begin{itemize}[introScenarios]
\item \emph{A sketch under changing stream volume or memory budget.}
In typical sketches, core parameters (e.g., sketch width for matrix-based sketches) are fixed at initialization and cannot be altered later.
Thus, the accuracy--memory balance encoded by them holds for the sketch's entire lifetime.
Ideally, a sketch should be able to sharpen its estimates by expanding (i.e., increasing \sketchWidth{} for matrix-based sketches)---implying improved $\varepsilon$---or shrink to release memory, all while preserving already accumulated counts.
Recent works such as~\cite{zhuDynamicCountMinSketch2018,bitonGeometricSketchInflatableShrinkable2025,yangElasticSketchAdaptive2018,harrisCompressingDistributedNetwork2023} contribute different ideas for imbuing sketches with some elasticity in size, also motivating follow-up work.

\item \emph{Multiple sketches aggregated across time windows or workers.}
Applications often maintain multiple sketches, e.g., across rolling time windows or $p$ parallel workers, and combine them via \emph{standard mergeability}~\cite{agarwalMergeableSummaries2012}.
This merges sketches with compatible parameters (common $\sketchWidth \times \sketchHeight$ for matrix-based sketches) into one sketch with the same parameter(s), and hence the same $\varepsilon$ and $\delta$.
However, if a sketch is arbitrarily resized for the reasons discussed above, this compatibility is broken, and it can no longer be combined with others in the same way, as also shown in~\cite{yangElasticSketchAdaptive2018}.
Moreover, even when sketches are compatible for standard merging, e.g., $p$ equal-sized matrix-based sketches (summarizing streams of sizes $\streamWeightId{1},\dots,\streamWeightId{p}$), this collapses all $p \times \sketchWidth \times \sketchHeight$ counters
into a single $\sketchWidth \times \sketchHeight$ matrix with additive error $\varepsilon\sum_{i=1}^{p}\streamWeightId{i}$, thus losing the extra precision captured by the $p$ separate matrices (i.e., additive error of $\varepsilon\sum_{i\in J(\dataKey{})}\streamWeightId{i}$ where $J(\dataKey{})$ is the set of sketches known to contain occurrences of \dataKey{}, and $|J(\dataKey{})| \leq p$).
This motivates a
requirement to control the output size and, consequently, the accuracy of the merged sketch.

\item \spaceskip=.25em plus .125em minus .1em\relax\emph{Multiple sketches partitioning the input workload by key.}
Taking the idea of restricting $J(\dataKey{})$ a step further, recent works on efficient parallel sketches
divide the input domain and assign each partition to a
\emph{single owner's} local sketch (i.e., $|J(\dataKey{})|=1$), which exclusively handles its updates and queries~\cite{stylianopoulosDelegationSketchParallel2020, hilgendorfLMQSketchLagomMultiQuery2025, Ngo2024CuckooHeavyKeeperPaper, jarlowQPOPSSQueryParallelism2025}.
Because each sketch summarizes only a partition of the domain (incurring error only from its local substream $\streamWeightId{i}$), this yields multiple benefits in efficiency (throughput, timeliness, and accuracy).
However, in these works, the partition mapping, and hence the number of partitions and degree of parallelism, are fixed at initialization.
Enabling elastic scaling
would be highly desirable, but requires the ability to dynamically merge or partition states of already existing sketches.
\end{itemize}

\newcommand{\introComparisonTable}[1]{%
\begin{table*}[#1]
\centering
\footnotesize
\captionsetup{skip=2.7pt}
\caption{Related works' capabilities and properties (supported (\cmark); not supported (\xmark); partial (\pmark)): \emph{Resizability} (RQ1): expand/shrink, fine granularity, regardless of initial size, stable throughput (unaffected by resizing). \emph{Enhanced mergeability} (RQ2): can merge different sizes and choose output width. \emph{Partitionability} (RQ3): support state migration across partitions. \emph{Analysis} (RQ4): approximation bound after sequences of operations.}
\label{tab:comparison}
\setlength{\tabcolsep}{3.7pt}
\setlength{\aboverulesep}{0pt}\setlength{\belowrulesep}{1pt}
\begin{tabular}{I}
    \toprule

    \rule{0pt}{6.5pt}
    & \multicolumn{5}{c}{\theadfont{RQ1}}
    & \multicolumn{2}{c}{\theadfont{RQ2}}
    & \theadfont{RQ3}
    & \theadfont{RQ4} \\
    \cmidrule(l{0.25em}r{0.25em}){2-6}\cmidrule(l{0.25em}r{0.25em}){7-8}\cmidrule(l{0.25em}r{0.25em}){9-9}\cmidrule(l{0.25em}r{0.25em}){10-10}
        & \footnotesize Expand
        & \footnotesize Shrink
        & \footnotesize \makecell[c]{Fine-\\grained}
        & \footnotesize \makecell[c]{Shrink\\$<$ initial}
        & \footnotesize \makecell[c]{Stable\\throughput}
        & \footnotesize \makecell[c]{Different\\sizes}
        & \footnotesize \makecell[c]{Control\\output size}
        & \footnotesize \makecell[c]{State\\migration}
        & \footnotesize \makecell[c]{Sequence\\bound\rule[-4pt]{0pt}{0pt}} \\
    \midrule

    \rule{0pt}{9pt}CMS~\cite{cormodeImprovedDataStream2005} / CS~\cite{charikarFindingFrequentItems2004}
        & \normalsize \xmark
        & \normalsize \xmark
        & \normalsize \xmark
        & \normalsize \xmark
        & \normalsize \xmark
        & \normalsize \xmark
        & \normalsize \xmark
        & \normalsize \xmark
        & \normalsize \xmark \\

    DCMS~\cite{zhuDynamicCountMinSketch2018}
        & \normalsize \pmark\rlap{$^a$}
        & \normalsize \xmark
        & \normalsize \xmark
        & \normalsize \xmark
        & \normalsize \xmark\rlap{$^a$}
        & \normalsize \xmark
        & \normalsize \xmark
        & \normalsize \xmark
        & \normalsize \xmark\rlap{$^c$} \\

    GS~\cite{bitonGeometricSketchInflatableShrinkable2025}
        & \normalsize \cmark
        & \normalsize \cmark
        & \normalsize \cmark
        & \normalsize \xmark
        & \normalsize \xmark\rlap{$^e$}
        & \normalsize \xmark
        & \normalsize \xmark
        & \normalsize \xmark
        & \normalsize \xmark\rlap{$^c$} \\

    ES~\cite{yangElasticSketchAdaptive2018}
        & \normalsize \pmark\rlap{\smash{$^b$}}
        & \normalsize \pmark\rlap{\smash{$^b$}}
        & \normalsize \xmark
        & \normalsize \pmark\rlap{\smash{$^b$}}
        & \normalsize \cmark
        & \normalsize \pmark\rlap{\smash{$^d$}}
        & \normalsize \pmark\rlap{\smash{$^d$}}
        & \normalsize \xmark
        & \normalsize \xmark\rlap{$^c$} \\

    CM-SKTC~\cite{harrisCompressingDistributedNetwork2023}
        & \normalsize \xmark
        & \normalsize \cmark
        & \normalsize \cmark
        & \normalsize \cmark
        & \normalsize \xmark\rlap{$^e$}
        & \normalsize \xmark
        & \normalsize \xmark
        & \normalsize \xmark
        & \normalsize \xmark\rlap{$^c$} \\

    \rowcolor{gray!10}%
    \textbf{\algoname{}}
        & \rule[-3.4pt]{0pt}{13pt}\normalsize \cmark
        & \normalsize \cmark
        & \normalsize \cmark
        & \normalsize \cmark
        & \normalsize \cmark
        & \normalsize \cmark
        & \normalsize \cmark
        & \normalsize \cmark
        & \normalsize \cmark \\
    \bottomrule
\end{tabular}
\\[\tablefootnotesep]
\footnotesize
\justifying
\noindent
$^a$Coarse: stacks full sketches; no shrinking; query cost grows with each expansion.
\enskip\smash{$^b$}Heavy part: only doubles/halves; light part: divisor-width only.
\enskip$^c$Single-operation bound only; does not extend to a sequence.
\enskip\smash{$^d$}By resizing heavy parts to a common multiple and compressing light parts to a shared divisor width (lossy); results in saturated sketches with disproportionate heavy/light parts; lacks accuracy guarantees.
\enskip$^e$Throughput degrades as the structure resizes.%
\end{table*}%
}

These observations point to three additional key capabilities for sketches:
\begin{enumerate*}[(i)]
\item \textbf{Resizing}: changing a sketch's width \sketchWidth{} without discarding accumulated counts;
\item \textbf{Enhanced merging}: combining arbitrary-\sketchWidth{} sketches while controlling the output width; and
\item \textbf{Partitioning}: splitting sketch state into two separate sketches.
\end{enumerate*}

\tcbset{monitoringbox/.style={
    paperbox, toptitle=2pt, bottomtitle=2pt, top=2pt, bottom=2pt,
    fontupper={\small\setlength{\baselineskip}{10.5pt}\spaceskip=.25em plus .125em minus .1em\relax}%
}}%
\hypertarget{box:motivating}{}
\tcolorbox[
  monitoringbox,
  title={An Enabled Use Case: Distributed Stream Monitoring},
  before skip=5pt,
  after skip=5pt
]
Consider a distributed network monitoring service where two workers, $A$ and $B$, each maintain a local sketch over a partition of the item domain, sized to their memory budget while sharing node memory with co-located tasks.
Worker~$A$ experiences a traffic surge and wants to \emph{expand} its sketch to improve the relative bound while spare memory is available, and later needs to \emph{shrink} it below its initial size when a co-located high-priority task requires the memory.
When total traffic decreases, and worker~$B$ is reclaimed to save resources, the service needs to \emph{merge} the differently-sized sketches of $A$ and $B$ onto a single node within its memory budget.
Later, when traffic increases again and a new worker joins, to balance the load, the sketch now needs to be \emph{partitioned} into two sketches sized to each worker's memory budget.
\endtcolorbox
\par
Together, these three properties enable the pipeline in the \hyperlink{box:motivating}{distributed monitoring use case}.%

Without native support for all three, the service has to work around the missing capabilities (as detailed below),
which inevitably comes at the cost of degraded accuracy, duplicated memory state, or worsened efficiency (e.g., from routing updates to multiple sketches or aggregating results across them).
\looseness=-1\par
These three capabilities thus complement one another in long-lived deployments.
Yet, only the first two are addressed by recent works, and the proposed mechanisms are specific to one capability and cannot be combined to support several together.
In this work, we investigate these capabilities for $\sketchWidth \times \sketchHeight$ matrix-based frequency sketches, where
we observe that they share \emph{a common challenge: redistributing a bucket's contents to new locations}.
Based on this observation, we ask: \emph{Can a single design achieve all three?}
We first identify the underlying obstacle, then survey how prior works, including non-matrix-based designs, approach each capability separately.

\subsection{Related Work and Open Challenges}
\label{sec:intro:closelyrelwork}
\textit{The Shared Problem: Counter Aggregation.}
Redistribution would be straightforward if each bucket knew how its count breaks down by item.
But it does not:
In row $i$, an item \dataKey{} is mapped to the bucket at index $\hashRow{i}(\dataKey{}) \bmod \sketchWidth$, which accumulates the contributions of every item that lands in it.
The bucket's counter records a sum, but not \emph{which} items contributed and by \emph{how much} each.
Consequently, when a structural change requires redistributing the bucket's aggregated contents across new locations,
there is no information to guide the process.
We now review how prior designs address this limitation, and the gaps that remain (summarized in \autoref{tab:comparison}).

\introComparisonTable{!ht}

\textit{Resizing.}
\label{sec:related-resize}
Several designs work around the fixed-width assumption.
Elastic Sketch (ES)~\cite{yangElasticSketchAdaptive2018} uses a hash table for frequent items (a ``heavy part'') and a CMS for the rest (a ``light part'').
Because keys are stored explicitly, the heavy part can relocate items during resizing.
However, its resizing granularity is coarse: it can only double or halve the capacity, preventing it from expanding if the memory is insufficient to hold double the structure.
The light part loses item identities in aggregation, so it can shrink only via lossy compression and only when the target width divides the current width.
CM-SKTC~\cite{harrisCompressingDistributedNetwork2023} supports fine-grained shrinking to any smaller width, without any divisor restriction, but cannot expand.
DCMS~\cite{zhuDynamicCountMinSketch2018} takes a different approach, expanding by chaining additional full-size sketches internally; expansion is coarse-grained, shrinking is unsupported, and query cost grows with the chain.
Geometric Sketch (GS)~\cite{bitonGeometricSketchInflatableShrinkable2025} takes a similar chaining approach but materializes counter matrices a few cells at a time, enabling fine-grained expanding and shrinking.
However, it cannot shrink below its initial size, and
the growing structure requires operations to traverse multiple internal layers.
This motivates our first
research question:

\hypertarget{box:rq1}{}
\tcolorbox[
  rqbox,
  title=
]
\textbf{RQ1: Resizability}\enskip
Can a matrix-based sketch expand and shrink (its width) at fine granularity, while matching the accuracy and throughput of a sketch initialized at the target size?
\endtcolorbox

\textit{Merging Sketches of Different Sizes.}
\label{sec:related-merge}
Standard mergeability~\cite{agarwalMergeableSummaries2012}, as noted above,
merges summaries with a common $\varepsilon$ parameter (i.e., \sketchWidth{} for matrix-based sketches)
and produces a sketch with the same $\varepsilon$,
which neither supports merging differently-sized sketches nor preserves the extra precision of maintaining multiple sketches.
For resizable sketches, a natural workaround could be to resize them to a compatible size, then merge (\emph{resize-then-merge}).
However, this strategy does not fully apply to existing resizable sketches: GS and DCMS internally stack multiple counter matrices of different sizes, so resizing alone does not align their matrices for merging.
ES describes merging by resizing the heavy parts to a common multiple and the light parts to a shared divisor width, but lacks accuracy guarantees.
CM-SKTC shrinks sketches (via compression) to any smaller width, but differently-sized sketches compressed to a common width use different compression functions; therefore, the same item is mapped to different bucket indices, making them incompatible for merging.
This leads to our second research question:

\hypertarget{box:rq2}{}
\tcolorbox[
  rqbox,
  title=
]
\textbf{RQ2: Enhanced Mergeability}\enskip
Can matrix-based sketches of arbitrary sizes (i.e., arbitrary widths) be merged and the output size controlled to preserve the inputs' collective precision?
\endtcolorbox

\textit{Partitioning Sketch State.}
\label{sec:related-partition}
While domain-partitioned designs exhibit substantial efficiency and balancing gains~\cite{stylianopoulosDelegationSketchParallel2020, hilgendorfLMQSketchLagomMultiQuery2025, Ngo2024CuckooHeavyKeeperPaper, jarlowQPOPSSQueryParallelism2025}, all known approaches define partitions \emph{statically} at initialization.
To modify partitioning, the system needs to re-partition (and migrate) \emph{existing} sketch state, not just redirect future input.
One might attempt to avoid this by, e.g.,
\begin{enumerate*}[(a)]
\item copying the entire sketch to new workers and routing future updates for each partition only to its respective worker, or
\item splitting the $\sketchWidth \times \sketchHeight$ counter matrix along its columns (e.g., assigning the first half to one sketch and the rest to another).
\end{enumerate*}
However, both are ineffective: the first duplicates accumulated state across workers (using extra memory and retaining historical counts from other partitions) and double-counts prior updates if the partitions are later merged again;
in the second, with high probability, an item's hash positions will span both partitions across different rows, requiring its updates
to be routed to both sketches.
This motivates our third research question:

\hypertarget{box:rq3}{}
\tcolorbox[
  rqbox,
  title=
]
\textbf{RQ3: Partitionability}\enskip Can the state of the matrix-based sketch be partitioned and migrated to enable dynamic redistribution of monitoring responsibilities while preserving historical information?
\endtcolorbox

\textit{Approximation Bounds Across Operation Sequences.}
\label{sec:related-analysis}
Resizing, merging, and partitioning modify the size parameters of the sketch, and hence alter its approximation bounds.
In a long-lived sketch that undergoes many such operations, their effects accumulate.
Each prior design that supports a structural operation derives an approximation bound for that single operation in isolation.
Extending such a bound to an arbitrary sequence of operations, and thereby characterizing the cumulative error, is an open analytical challenge.
We therefore pose a fourth research question:

\hypertarget{box:rq4}{}
\tcolorbox[
  rqbox,
  title=
]
\textbf{RQ4: Approximation Bounds Across Operations}\enskip Can the approximation error be bounded after an arbitrary sequence of data processing, resize, merge, and partition operations?
\endtcolorbox

\subsection{Contributions}
We propose \algoname{}, a matrix-based frequency estimation sketch with a new architectural foundation that targets
RQ1--RQ4 by addressing the shared problem (described in \autoref{sec:intro:closelyrelwork}), through a novel coupling of three key ideas:

\bcircle{1} Instead of the modulo-based per-row bucket mapping, we
employ \emph{consistent hashing}~\cite{kargerConsistentHashingRandom1997} to transform each bucket's
domain from discrete to continuous.
The hash space is modeled as a
logical ring,
and the sketch's buckets become contiguous, non-overlapping \emph{segments} that partition the ring.
An item is assigned to the single bucket whose segment covers the item's hash value.
The hash function mapping items to the ring remains fixed for the sketch's lifetime; structural operations such as resizing or partitioning are performed not by changing this function, but by \emph{adjusting segment boundaries}.
These boundaries are initialized as points chosen uniformly at random on the ring by pairwise-independent hash functions, providing a balanced distribution across buckets.

\bcircle{2} We show that with this layout, redistributing items and associated state after adjusting segment boundaries reduces to identifying the portion of a segment (i.e., which \emph{few} items) that should be moved.
To determine \emph{how much} this portion contributes to the bucket's counter, each bucket maintains a mergeable quantile summary of the item hashes.
When a segment is resized or moved,
we query this summary to identify the items and their count-contributions in the transferred portion,
and split or merge the summary itself so the new segments maintain correct distribution state for future operations.
This design enables resizability (\hyperlink{box:rq1}{RQ1}) and, consequently, makes the \emph{resize-then-merge} strategy viable for enhanced mergeability (\hyperlink{box:rq2}{RQ2}).
Any summary supporting these operations suffices; we instantiate our design with KLL quantile sketch~\cite{karninOptimalQuantileApproximation2016},
complemented to support summary splitting.
The information in the bucket's quantile summary also yields an improved frequency estimator, which compensates for the additional memory occupied by it.

\bcircle{3} To enable domain partitioning
(\hyperlink{box:rq3}{RQ3}), we introduce \emph{Partition-Aware Hashing}.
Our approach assigns every item a \emph{fingerprint} that maps it to exactly one partition at a time.
These partitions correspond to segments in a global partition ring (i.e., distinct from the per-row rings discussed, but functioning analogously), each corresponding to a sketch.
During a partition operation, an item may be reassigned to a new partition (sketch).
Its accumulated counts and newer updates can find the new partition through the \emph{fingerprint}.
Importantly, we derive this fingerprint directly from the stored hash values in the aforementioned quantile sketch using \emph{modular multiplicative inverses} with no additional storage overhead.

Furthermore, we analyze \algoname{} and introduce a {methodology} involving the definition of the concept of a \emph{sketch instance-provenance graph} to track how error accumulates across arbitrary sequences of structural operations, and derive a runtime bound that holds for any sketch instance produced by such a sequence (\hyperlink{box:rq4}{RQ4}).

Besides the analysis, we conduct a detailed empirical study of the benefits and trade-offs of \algoname{}'s new functionalities.
Using real-world and synthetic datasets with varying distributions, we perform a sensitivity analysis on \algoname{} and a comparative study of timeliness and accuracy at equal memory with the applicable methods in \autoref{tab:comparison}.
Since long-lived deployments compose these operations over time, we also study them together in a proof-of-concept pipeline (realizing the \hyperlink{box:motivating}{distributed monitoring use case in \autoref{sec:need-flexible-sketches}}) with varying network conditions to assess their practical integration.
The results show that \algoname{} provides versatility, adaptability, and user control through capabilities that the baselines support only partially, enabling use cases that were previously not supported.
Moreover, although these capabilities incur overhead, \algoname{} maintains stable throughput of millions of updates per second with orders of magnitude better accuracy (the first-class citizen among required properties of sketches) compared to alternatives, which makes it reliable for a wide variety of tasks.
We provide our implementation and evaluation artifacts in~\cite{ngoReSketchArtifact2026}.

Because the proposed mechanisms are compatible with any matrix-based sketch (i.e., sketches that organize counters in a $\sketchWidth{}\times \sketchHeight{}$ matrix), other designs (e.g., CS, CMS) can adopt them to also obtain resizability, enhanced mergeability, and partitionability.
We expect \algoname{}'s approach to unlock significant new possibilities for frequency estimation sketches in modern, dynamic systems.

\textit{Roadmap.}
\autoref{sec:preliminaries} provides preliminaries,
\autoref{sec:problem-description} details the three properties,
\autoref{sec:resketch}, \autoref{sec:resketch-analysis} and \autoref{sec:eval} respectively present the design, analysis and evaluation of \algoname{}.
\autoref{sec:relwork} discusses other related work beyond \autoref{tab:comparison}.
Finally, \autoref{sec:conclusion} concludes the paper.

\begin{table}[h!]
        \centering
    \caption{Summary of notations (symbol and description).}
    \label{tab:notations}
    \footnotesize
    \setlength{\tabcolsep}{6pt}
    \renewcommand{\arraystretch}{1.02}
    \setlength{\aboverulesep}{0pt}
    \setlength{\belowrulesep}{0pt}
    \begin{tabular}{ll}
        \toprule
        \rule[-3.5pt]{0pt}{11.5pt}\theadfont{Symbol} & \theadfont{Description} \\
        \midrule
        \rowcolor{gray!10}\multicolumn{2}{l}{\rule[-2.9pt]{0pt}{11.3pt}\textbf{General Stream Notations}} \\
        \rule{0pt}{9.8pt}\dataStream{}, \streamLength{} & Data stream and the number of observed (or processed) items.\\
        $\dataKey{}, \universe{}$ & An item from the item universe \universe{}.\\
        $\frequency{\dataKey{}}, \frequencyEst{\dataKey{}}$ & True and estimated frequency of an item \dataKey{}.\\
        
        \addlinespace[2pt]
        \rowcolor{gray!10}\multicolumn{2}{l}{\rule[-2.9pt]{0pt}{11.3pt}\textbf{KLL Sketch} \textit{(bucket's quantile summary)}} \\
        \rule{0pt}{9.8pt}\kllParam{} & Accuracy parameter controlling size and precision. \\
        \kllEps, \kllDelta{} & Rank error guarantee and failure probability parameters.\\
        \kllComps{} & Internal data structure for storing samples. \\
        
        \addlinespace[2pt]
        \rowcolor{gray!10}\multicolumn{2}{l}{\rule[-2.9pt]{0pt}{11.3pt}\textbf{\algoname{} Notations}} \\
        \rule{0pt}{9.8pt}\sketchInst{}, \sketchWidth{}, \sketchHeight{} & A \algoname{} instance, its width (buckets per row), and depth (rows). \\
        $\varepsilon, \delta$ & Sketch approximation and probability parameters. \\
        \rskSeeds{}, \rskRings{} & Arrays of \sketchHeight{} unique seeds and consistent hash rings. \\
        \partition{}, \hashPlacement{} & \dataKey{}'s fingerprint and per-row placement hash (position on a ring). \\
        \rskIndexed{i}{j} & $\sketchHeight{} \times \sketchWidth{}$ bucket matrix, and its bucket at index $(i, j)$, containing: \\
        $\;\,\hookrightarrow\,.\rskBktCount{}$ & The counter for items mapped to the bucket. \\
        $\;\,\hookrightarrow\,.\rskBktQSketch{}$ & The quantile sketch (here: KLL) within the bucket. \\
        
        \addlinespace[2pt]
        \rowcolor{gray!10}\multicolumn{2}{l}{\rule[-2.9pt]{0pt}{11.3pt}\textbf{Model for Mergeable, Partitionable, and Resizable Sketches}} \\
        \rule{0pt}{9.8pt}\sketchInst{id} & A sketch instance with a unique identifier \textit{id}. \\
        \streamId{id}, \streamWeightId{id} & Logical stream associated with \sketchInst{id} and its number of items. \\
        \rule[-3.8pt]{0pt}{0pt}\frequencyId{id}{\dataKey{}}, \frequencyEstId{id}{\dataKey{}} & True and estimated frequency of item \dataKey{} in stream $\dataStream{}_{\mathit{id}}$. \\
        \bottomrule
    \end{tabular}
\end{table}%

\section{Preliminaries}
\label{sec:preliminaries}

\textit{\cms{} (CMS).}
CMS~\cite{cormodeImprovedDataStream2005} is a probabilistic data structure for frequency estimation.
Let $\dataStream = \langle \dataKey{1}, \dataKey{2}, \ldots \rangle$ be an input stream over universe \universe{}.
The true frequency of $\dataKey{} \in \universe{}$, denoted \frequency{\dataKey{}}, is $\frequency{\dataKey{}} = \mathopen{\big|}\{t \mid \dataKey{t} = \dataKey{}\}\mathclose{\big|}$.
The total stream length is $\streamLength{} = \sum_{\dataKey{} \in \universe{}} \frequency{\dataKey{}}$.
CMS arranges scalar counters in a $\sketchWidth \times \sketchHeight$ matrix (\sketchHeight{} rows, \sketchWidth{} columns), where each row $i$
uses a hash function $\hashRow{i}$ drawn from a pairwise-independent family.
The de facto standard construction defines $\hashRow{i}(x) = ((\hashParamA{i} x + \hashParamB{i}) \bmod \hashPrime) \bmod \sketchWidth$,
where \hashPrime{} is a prime number and $\hashParamA{i}, \hashParamB{i}$ are random coefficients.
When \dataKey{} arrives, CMS increments the counter at position $\hashRow{i}(\dataKey{})$ in every row $i$.
The estimated frequency of \dataKey{} is calculated as $\frequencyEst{\dataKey{}} = \min_{i=0}^{\sketchHeight{}-1} \text{count}[i][\hashRow{i}(\dataKey{})]$.
Hash collisions can make \frequencyEst{} overestimate the true frequency.
However, by setting $\sketchHeight{} = \ln(1/\delta)$ and $\sketchWidth{} = \mathrm{e}/\varepsilon$ (where $\mathrm{e}$ is Euler's constant),
CMS guarantees that with probability at least $1 - \delta$,
$\frequencyEst{\dataKey{}} \leq \frequency{\dataKey{}} +\varepsilon \streamLength{}$ for any $\dataKey{}$.

\textit{Quantile Summary.}
A quantile summary approximates the distribution of items from a totally-ordered universe \universe{}.
For a stream of \streamLength{} items, the \emph{rank} of $\dataKey{} \in \universe{}$, denoted $\quantileRank(\dataKey{})$, is the number of items $\leq \dataKey{}$.
A quantile query at fraction $\phi \in [0, 1]$, asks for an item \dataKey{} such that $\quantileRank(\dataKey{}) \approx \phi \streamLength$.
More generally, a quantile summary can support a \hyperref[fn:kll:get-count-in-range]{\kllGetCountInRangeFn{$\mathit{start}, \mathit{end}$}} to estimate the number of items in $(\!\mathit{start, end}]$, which generalizes rank queries.

KLL~\cite{karninOptimalQuantileApproximation2016} is a state-of-the-art mergeable quantile summary with strong approximation guarantees.
It maintains $L$ varying-capacity arrays of sampled items, called \emph{compactors}, organized in multiple levels.
Although its logical height grows logarithmically with input size, $L$ is kept bounded by replacing bottom levels with a weighted sampler.
Level-\kllLevel{} samples have weight $2^{\kllLevel}$, representing exponentially more input items than lower-level samples (\autoref{fig:kll-overview},~\autoref{alg:kll}).
\hyperref[fn:kll:update]{\kllUpdateFn} adds each new item to the lowest-level compactor (level 0).
When a compactor reaches its capacity, KLL performs a \emph{compaction} (\hyperref[fn:kll:compress]{\kllCompressFn}) that randomly retains either the odd- or even-indexed samples and promotes them to the next level with doubled weights, repeating until all compactors are within their capacity.
The rank estimate \hyperref[fn:kll:get-rank]{\quantileRankInclusive{\dataKey{}}} is the sum of weights of all sampled items $\leq \dataKey{}$ (\hyperref[fn:kll:get-rank]{\kllGetRankFn}), with some error introduced by compaction (\emph{compaction error}).
The accuracy and space of KLL are controlled by a parameter \kllParam{}.
Setting $\kllParam{}=\bigO\big((1/\varepsilon)\sqrt{\log(1/\delta)}\big)$ uses $\bigO(\kllParam)$ space and ensures $\big|\quantileRankInclusive{\dataKey{}}{-}\quantileRank(\dataKey{})\big| \leq \varepsilon \streamLength$
with probability $\geq1-\delta$.
\begin{figure}[t]
  \newcommand{\kllOverview}{%
    \centering
    \newcommand{\kllRangeFigureOp}{\mbox{\protect\FuncSty{\kllGetCountInRange}}}
\begingroup

\newcommand{\kllDotSize}{5.5\figkllunit}
\newcommand{\kllGap}{1.5\figkllunit}
\newcommand{\kllCompHeight}{%
  \dimexpr\kllDotSize+\kllGap*2\relax}
\newcommand{\kllCompWidth}[1]{%
  \dimexpr\kllDotSize*#1+\kllGap*\numexpr#1+1\relax\relax}

\newcommand{\kllVdots}{%
  \vbox{\offinterlineskip
    \hbox{.}\kern\figkllunit
    \hbox{.}\kern\figkllunit
    \hbox{.}%
  }%
}

\tikzset{
  kll picture/.style={
    fig base,
    x=\figkllunit,
    y=\figkllunit
  },
  kll dot/.style={
    fig marker,
    circle,
    fill=#1,
    minimum size=\kllDotSize,
    inner sep=0pt,
    outer sep=0pt
  },
  kll compactor/.style={
    rectangle,
    draw,
    fill=figCompFill,
    minimum height=\kllCompHeight,
    minimum width=\kllCompWidth{#1},
    inner sep=0pt
  },
  kll ellipsis/.style={inner sep=0pt},
  kll hatch/.style={
    dash pattern=on 2pt off 1.5pt,
    line width=\figthinlinewidth
  },
}
\begin{tikzpicture}[
  kll picture,
  node distance=1\figkllunit and 1.5\figkllunit,
  inner xsep=0pt,
]
  \node[kll compactor=5] (top) {};
  \node[kll compactor=4, below=of top] (second) {};
  \node[kll ellipsis, below=of second] (gap1) {\kllVdots};
  \node[kll compactor=3, below=of gap1] (middle) {};
  \node[kll ellipsis, below=of middle] (gap2) {\kllVdots};
  \node[kll compactor=2, below=of gap2] (bottom) {};

  \node[above=of top, minimum width=\kllCompWidth{5}] (comps) {\kllComps};
  \node[base left=of comps] (weight) {Weight};
  \node[base left=of weight, minimum width=20\figkllunit] (capacity) {Capacity};
  \node[base left=of capacity] (level) {Level};

  \foreach \row/\lvl/\cap/\wt in {
    top/{L\!-\!1}/{\kllParam}/{2^{L-1}},
    second/{L\!-\!2}/{c \cdot \kllParam}/{2^{L-2}},
    middle/{\kllLevel}/{c^{L-\kllLevel-1} \cdot \kllParam}/{2^{\kllLevel}},
    bottom/{0}/{c^{L-1} \cdot \kllParam}/{2^{0}}} {
    \node at (level.center |- \row.center) {$\lvl$};
    \node at (capacity.center |- \row.center) {$\cap$};
    \node at (weight.center |- \row.center) {$\wt$};
  }
  \foreach \row in {gap1,gap2} {
    \foreach \column in {level,capacity,weight} {
      \node[kll ellipsis] at (\column.center |- \row.center) {\kllVdots};
    }
  }

  \foreach \row/\colors in {
    top/{figGreen}, second/{figRed,figBlue,figGreen},
    middle/{figRed,figYellow,figBlue}, bottom/{figYellow,figGreen}} {
    \coordinate (\row-item-0) at (\row.west);
    \foreach \colour [count=\i from 1, evaluate=\i as \prev using int(\i-1)] in \colors {
      \node[kll dot=\colour, right=\kllGap of \row-item-\prev]
        (\row-item-\i) {};
    }
  }
\end{tikzpicture}\par
\vspace{12.5pt}
\begin{tikzpicture}[
  kll picture,
  node distance=\kllGap,
  inner sep=0pt,
]
  \draw[fig arrow] (0,0) coordinate (origin) -- (68,0) coordinate (xend);
  \draw[fig arrow] (origin) -- (0,31) coordinate (yend);
  \node[right=2\figkllunit of yend] {Frequency};
  \node[below=2\figkllunit of origin] (zero) {$0$};
  \node[anchor=base] at (xend |- zero.base) {max};

  \newcommand{\kllCurve}{%
    (0,0)
    .. controls (3,13) and (7,17) .. (14,12)
    .. controls (21,7) and (29,10) .. (39,22)
    .. controls (49,34) and (57,27) .. (64,0)}
  \draw[name path=kllcurve] \kllCurve;

  \foreach \colour/\x in {Red/9, Yellow/21, Blue/33, Green/52} {
    \coordinate (sample\colour) at (\x,0);
  }

  \foreach \colour in {Yellow,Green} {
    \path[name path=kllguide] (sample\colour) -- (sample\colour |- yend);
    \path[name intersections={of=kllcurve and kllguide, by=kllcurvehit}];
    \draw (sample\colour) -- (kllcurvehit);
  }

  \begin{scope}
    \clip \kllCurve -- (origin) -- cycle;
    \clip (sampleYellow) rectangle (sampleGreen |- yend);
    \foreach \i in {0,12,24} {
      \draw[kll hatch]
        ($(sampleYellow)+(\i,0)$) -- ++(45:100);
    }
  \end{scope}

  \foreach \colour in {Red,Yellow,Blue,Green} {
    \node[kll dot=fig\colour] at (sample\colour) {};
  }

  \coordinate (query) at ($(sampleYellow)!0.5!(sampleGreen)$);
  \coordinate[below=6\figkllunit of query] (querytip);
  \draw[line width=\figthinlinewidth, -{Triangle[length=3pt, width=3pt]}]
    (query) -- (querytip);
  \node[below=of querytip] (querylabel)
    {\kllGetCountInRangeFn{$\figinlineball[\dimexpr\kllDotSize/3\relax]{figYellow}\;\!,\,\figinlineball[\dimexpr\kllDotSize/3\relax]{figGreen}$}};
  \node[below=of querylabel]
    {$= 2^{L-1} + 2 \cdot 2^{L-2} + \ldots + 2^{\kllLevel} + \ldots + 2^{0}$};
\end{tikzpicture}

\endgroup
    \caption{KLL sketch maintains multi-level compactors where items at level $\kllLevel$ have weight $2^{\kllLevel}$. The \kllRangeFigureOp{} operation estimates counts within any range, which generalizes both rank queries and single-item frequency estimation. }
    \label{fig:kll-overview}
    \Description{KLL sketch maintains multi-level compactors where items at level $\kllLevel$ have weight $2^{\kllLevel}$. The \kllRangeFigureOp{} operation estimates counts within any ranges, which generalizes both rank queries and single-item frequency estimation.}
  }
  \newcommand{\kllAlgoWidth}{226pt}
  \noindent\hbox to \linewidth{%
  \begin{minipage}[t]{\kllAlgoWidth}
    \vspace{0pt}
    \SetAlFnt{\advance\hsize by 14pt\relax\small}
    \SetAlgoHangIndent{10pt}
    \SetInd{3pt}{7pt}
    \input{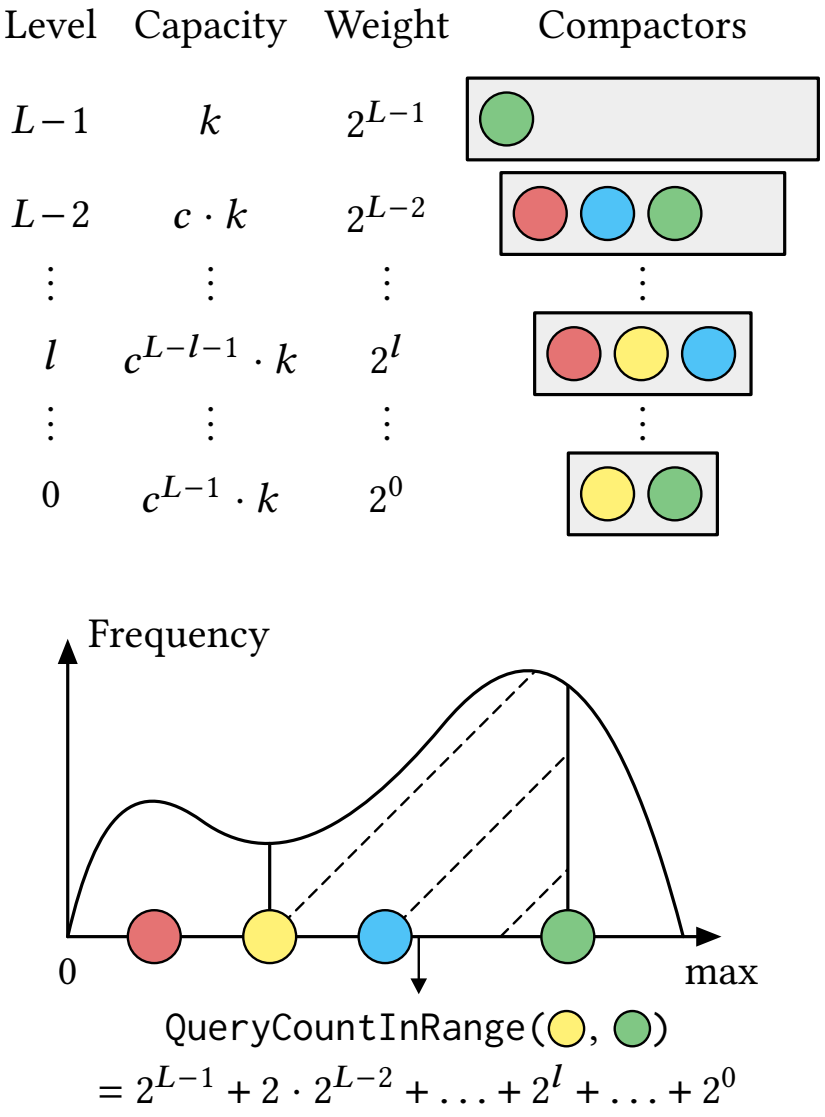}
  \end{minipage}\hfil
  {\color{black!37}\vrule width 0.4pt}\hfil
  \begin{minipage}[t]{\dimexpr\linewidth-\kllAlgoWidth-18pt\relax}
    \vspace{0pt}
    \centering
    \newcommand{\kllRangeFigureOp}{\mbox{\protect\FuncSty{\kllGetCountInRange}}}
\begingroup

\newcommand{\kllDotSize}{5.5\figkllunit}
\newcommand{\kllGap}{1.5\figkllunit}
\newcommand{\kllCompHeight}{%
  \dimexpr\kllDotSize+\kllGap*2\relax}
\newcommand{\kllCompWidth}[1]{%
  \dimexpr\kllDotSize*#1+\kllGap*\numexpr#1+1\relax\relax}

\newcommand{\kllVdots}{%
  \vbox{\offinterlineskip
    \hbox{.}\kern\figkllunit
    \hbox{.}\kern\figkllunit
    \hbox{.}%
  }%
}

\tikzset{
  kll picture/.style={
    fig base,
    x=\figkllunit,
    y=\figkllunit
  },
  kll dot/.style={
    fig marker,
    circle,
    fill=#1,
    minimum size=\kllDotSize,
    inner sep=0pt,
    outer sep=0pt
  },
  kll compactor/.style={
    rectangle,
    draw,
    fill=figCompFill,
    minimum height=\kllCompHeight,
    minimum width=\kllCompWidth{#1},
    inner sep=0pt
  },
  kll ellipsis/.style={inner sep=0pt},
  kll hatch/.style={
    dash pattern=on 2pt off 1.5pt,
    line width=\figthinlinewidth
  },
}
\begin{tikzpicture}[
  kll picture,
  node distance=1\figkllunit and 1.5\figkllunit,
  inner xsep=0pt,
]
  \node[kll compactor=5] (top) {};
  \node[kll compactor=4, below=of top] (second) {};
  \node[kll ellipsis, below=of second] (gap1) {\kllVdots};
  \node[kll compactor=3, below=of gap1] (middle) {};
  \node[kll ellipsis, below=of middle] (gap2) {\kllVdots};
  \node[kll compactor=2, below=of gap2] (bottom) {};

  \node[above=of top, minimum width=\kllCompWidth{5}] (comps) {\kllComps};
  \node[base left=of comps] (weight) {Weight};
  \node[base left=of weight, minimum width=20\figkllunit] (capacity) {Capacity};
  \node[base left=of capacity] (level) {Level};

  \foreach \row/\lvl/\cap/\wt in {
    top/{L\!-\!1}/{\kllParam}/{2^{L-1}},
    second/{L\!-\!2}/{c \cdot \kllParam}/{2^{L-2}},
    middle/{\kllLevel}/{c^{L-\kllLevel-1} \cdot \kllParam}/{2^{\kllLevel}},
    bottom/{0}/{c^{L-1} \cdot \kllParam}/{2^{0}}} {
    \node at (level.center |- \row.center) {$\lvl$};
    \node at (capacity.center |- \row.center) {$\cap$};
    \node at (weight.center |- \row.center) {$\wt$};
  }
  \foreach \row in {gap1,gap2} {
    \foreach \column in {level,capacity,weight} {
      \node[kll ellipsis] at (\column.center |- \row.center) {\kllVdots};
    }
  }

  \foreach \row/\colors in {
    top/{figGreen}, second/{figRed,figBlue,figGreen},
    middle/{figRed,figYellow,figBlue}, bottom/{figYellow,figGreen}} {
    \coordinate (\row-item-0) at (\row.west);
    \foreach \colour [count=\i from 1, evaluate=\i as \prev using int(\i-1)] in \colors {
      \node[kll dot=\colour, right=\kllGap of \row-item-\prev]
        (\row-item-\i) {};
    }
  }
\end{tikzpicture}\par
\vspace{12.5pt}
\begin{tikzpicture}[
  kll picture,
  node distance=\kllGap,
  inner sep=0pt,
]
  \draw[fig arrow] (0,0) coordinate (origin) -- (68,0) coordinate (xend);
  \draw[fig arrow] (origin) -- (0,31) coordinate (yend);
  \node[right=2\figkllunit of yend] {Frequency};
  \node[below=2\figkllunit of origin] (zero) {$0$};
  \node[anchor=base] at (xend |- zero.base) {max};

  \newcommand{\kllCurve}{%
    (0,0)
    .. controls (3,13) and (7,17) .. (14,12)
    .. controls (21,7) and (29,10) .. (39,22)
    .. controls (49,34) and (57,27) .. (64,0)}
  \draw[name path=kllcurve] \kllCurve;

  \foreach \colour/\x in {Red/9, Yellow/21, Blue/33, Green/52} {
    \coordinate (sample\colour) at (\x,0);
  }

  \foreach \colour in {Yellow,Green} {
    \path[name path=kllguide] (sample\colour) -- (sample\colour |- yend);
    \path[name intersections={of=kllcurve and kllguide, by=kllcurvehit}];
    \draw (sample\colour) -- (kllcurvehit);
  }

  \begin{scope}
    \clip \kllCurve -- (origin) -- cycle;
    \clip (sampleYellow) rectangle (sampleGreen |- yend);
    \foreach \i in {0,12,24} {
      \draw[kll hatch]
        ($(sampleYellow)+(\i,0)$) -- ++(45:100);
    }
  \end{scope}

  \foreach \colour in {Red,Yellow,Blue,Green} {
    \node[kll dot=fig\colour] at (sample\colour) {};
  }

  \coordinate (query) at ($(sampleYellow)!0.5!(sampleGreen)$);
  \coordinate[below=6\figkllunit of query] (querytip);
  \draw[line width=\figthinlinewidth, -{Triangle[length=3pt, width=3pt]}]
    (query) -- (querytip);
  \node[below=of querytip] (querylabel)
    {\kllGetCountInRangeFn{$\figinlineball[\dimexpr\kllDotSize/3\relax]{figYellow}\;\!,\,\figinlineball[\dimexpr\kllDotSize/3\relax]{figGreen}$}};
  \node[below=of querylabel]
    {$= 2^{L-1} + 2 \cdot 2^{L-2} + \ldots + 2^{\kllLevel} + \ldots + 2^{0}$};
\end{tikzpicture}

\endgroup
    \caption{KLL sketch maintains multi-level compactors where items at level $\kllLevel$ have weight $2^{\kllLevel}$. The \kllRangeFigureOp{} operation estimates counts within any range, which generalizes both rank queries and single-item frequency estimation. }
    \label{fig:kll-overview}
    \Description{KLL sketch maintains multi-level compactors where items at level $\kllLevel$ have weight $2^{\kllLevel}$. The \kllRangeFigureOp{} operation estimates counts within any ranges, which generalizes both rank queries and single-item frequency estimation.}
  
  \end{minipage}%
  }%
\end{figure}

\textit{Mergeability.}
A summarization is mergeable if summaries \sketchInst{1} and \sketchInst{2} of datasets $D_1$ and $D_2$ with a common $\varepsilon$ error parameter can be combined
into \sketchInst{merged} valid for $D_1 \cup D_2$, without reprocessing the data~\cite{agarwalMergeableSummaries2012}.
The merged summary should preserve the input $\varepsilon$-guarantees.
Many summaries support some form of mergeability.
For frequency estimation, CMS~\cite{cormodeImprovedDataStream2005} and CS~\cite{charikarFindingFrequentItems2004} require sketches to have the same width \sketchWidth{} and depth \sketchHeight{} and yield a sketch of the same dimensions, hence the same $(\varepsilon, \delta)$-bounds.
For membership testing, Bloom filters~\cite{bloomSpaceTimeTradeoffs1970} of equal lengths are mergeable via a bitwise \FuncSty{OR} on the filter arrays.
For heavy hitter detection, counter-based algorithms like Misra\nobreakdashes-Gries~\cite{misraFindingRepeatedElements1982} and SpaceSaving~\cite{metwallyIntegratedEfficientSolution2006} are mergeable~\cite{agarwalMergeableSummaries2012}.
For quantile estimation, KLL~\cite{karninOptimalQuantileApproximation2016} is mergeable for sketches configured with the same parameter \kllParam{}.
While practical implementations (e.g., the Apache DataSketches library~\cite{apacheDataSketchesKLLCpp}) can merge KLLs configured with different \kllParam{} and emit a KLL with the receiving KLL's \kllParam{}, to our knowledge, while error bounds for identical-$k$ merging are established, this is not the case for such an operation.

\section{Problem Description}
\label{sec:problem-description}

Let \sketchInst{}(\sketchWidth{}, \sketchHeight{}) denote a $\sketchWidth \times \sketchHeight$ matrix-based frequency estimation sketch over an input stream \dataStream{} of items from universe \universe{} (we omit (\sketchWidth{}, \sketchHeight{}) when clear, and use subscripts for multiple sketches, e.g., \sketchInst{1}, \sketchInst{2}).
\autoref{tab:notations} summarizes the used notations.
Operations on sketches are grouped into:
\begin{enumerate*}[(1)]
\item \emph{Data Manipulation}: traditional \hyperref[fn:rsk:update]{\rskUpdateFn{$\sketchInst{}, \dataKey{}$}} and \hyperref[fn:rsk:estimate]{\rskEstimateFn{$\sketchInst{}, \dataKey{}$}} process input items and estimate frequencies in sketch \sketchInst{}, and
\item \emph{Structure-Defining}: \hyperref[fn:rsk:resize]{\rskResizeFn}, \hyperref[fn:rsk:merge]{\rskMergeFn}, and \hyperref[fn:rsk:split]{\rskPartitionFn}
modify the structure of existing sketches or create new ones from them, potentially changing their widths.
\end{enumerate*}
We now define requirements for structure-defining operations.

\begin{definition}[Resizability]
\label{def:resizability}
A matrix-based sketch $\sketchInst{}(\sketchWidth, \sketchHeight)$ is resizable
if it supports the operation \hyperref[fn:rsk:resize]{\rskResizeFn{$\sketchInst, \sketchWidthNew$}}\footnote{We use the terms \rskExpand{} and \rskShrink{} when distinguishing $\sketchWidthNew > \sketchWidth$ from $\sketchWidthNew < \sketchWidth$.}: given $\sketchInst{}(\sketchWidth, \sketchHeight)$, this operation produces $\sketchInst{}'(\sketchWidthNew, \sketchHeight)$.
If $\sketchWidthNew > \sketchWidth$, it \emph{expands} the sketch without introducing additional estimation error, and tightens the approximation bound $\varepsilon' < \varepsilon$ for future updates.
If $\sketchWidthNew < \sketchWidth$, it \emph{shrinks} the sketch to reduce memory at the cost of a bounded increase in the approximation bound ($\varepsilon' > \varepsilon$).
Resizability is \emph{fine-grained} if \sketchWidthNew{} can be any positive integer.
\end{definition}

\begin{definition}[Enhanced Mergeability]
\label{def:enhanced-mergeability}
A matrix-based sketch supports enhanced mergeability if sketches of arbitrary
widths  (having the same depth \sketchHeight{})
can be merged into a sketch of user-defined target
width \sketchWidthNew{}; i.e.,  given $\sketchInst{1}(\sketchWidth_{1}, \sketchHeight)$ and $\sketchInst{2}(\sketchWidth_{2}, \sketchHeight)$ summarizing streams $\streamId{1}$ and $\streamId{2}$ of lengths $\streamWeightId{1}$ and $\streamWeightId{2}$, \hyperref[fn:rsk:merge]{\rskMergeFn{$\sketchInst{1},\allowbreak \sketchInst{2}, \sketchWidthNew$}}\footnote{WLOG, \rskMergeFn and \rskPartitionFn are defined pairwise and extend to multiple sketches via successive operations.} produces $\sketchInst{merged}(\sketchWidth_{1} + \sketchWidth_{2}, \sketchHeight)$ over $\streamId{1}\;\cup\;\streamId{2}$, followed by \allowbreak\hyperref[fn:rsk:resize]{\rskResizeFn{$\sketchInst{merged}, \sketchWidthNew$}} if $\sketchWidthNew \neq \sketchWidth_{1} + \sketchWidth_{2}$.
When $\sketchWidthNew = \sketchWidth_{1} + \sketchWidth_{2}$, the enhanced merge
should not introduce additional error in expectation, i.e., querying any item \dataKey{} from \sketchInst{merged} preserves the expected estimation error of aggregating the estimates from \sketchInst{1} and \sketchInst{2}.
When $\sketchWidthNew \neq \sketchWidth_{1} + \sketchWidth_{2}$,
the expected approximation error follows \autoref{def:resizability} for \rskResizeFn.
\end{definition}

\begin{definition}[Partitionability]
\label{def:partitionability}
A matrix-based sketch is partitionable if it supports the operation \hyperref[fn:rsk:split]{\rskPartitionFn{$\sketchInst{}, \sketchWidth_{1}, \sketchWidth_{2}$}}\footnotemark[\value{footnote}]: given $\sketchInst{}(\sketchWidth, \sketchHeight)$,
and target widths $\sketchWidth_{1}$ and $\sketchWidth_{2}$ s.t. $\sketchWidth_1 + \sketchWidth_2 = \sketchWidth$, the operation produces $\sketchInst{1}(\sketchWidth_{1}, \sketchHeight)$ and $\sketchInst{2}(\sketchWidth_{2}, \sketchHeight)$,
to operate on disjoint data subsets $\universe_1$ and $\universe_2$ of $\universe$
while the historical state (i.e., information for frequency estimation) corresponding to any item $\dataKey{} \in \universe_{i}$ is migrated to \sketchInst{i}, which will exclusively handle future updates and queries for $\universe_{i}$.
The migration
should not introduce additional error in expectation, i.e., querying any item $\dataKey{} \in \universe_{i}$ from \sketchInst{i} preserves the expected estimation error of querying from the original \sketchInst{}.

\end{definition}

\textit{Runtime Approximation Bound.}
In static matrix-based sketches,
\sketchWidth{} determines a static relative error parameter $\varepsilon$, which results in an additive approximation bound of $\varepsilon\streamLength{}$ after processing $\streamLength{}$ items.
However, when structure-defining operations (Defs.~\ref{def:resizability}--\ref{def:partitionability}) are interleaved with data manipulation operations,
it is not clear if a sketch's overall accuracy can be expressed by a single static $\varepsilon$.
The width governs the relative error only for the updates processed at that width, whereas its cumulative additive error depends on how the sketch was formed, namely, which earlier sketches and updates contributed to its state (analogous to how the approximation error of the merged sketch in \autoref{sec:intro} depends on the contributing sketches $J(\dataKey{})$) and the sequence of operations they performed.
Addressing \hyperlink{box:rq4}{RQ4} therefore requires an analysis methodology that traces this operational history to track and bound the effective approximation error of any sketch at runtime (\autoref{sec:resketch-analysis}).

\section{\algoname{}}
\label{sec:resketch}

\begin{figure*}[t]
  \newcommand{\rskFigureOp}[1]{\protect\FuncSty{#1}}
  \centering
    \begin{subfigure}[t]{0.45\textwidth}
      \centering
\begin{tikzpicture}[ops picture, baseline=(leftRing.center)]
  \node[ops ring] (leftRing) {};
  \node[ops ring, right=of leftRing] (rightRing) {};

  \foreach \ring in {leftRing,rightRing} {
    \foreach \angle/\colour in {
      163/figGreen,
      180/figGreen,
      198/figGreen,
      86/figRed,
      55/figRed,
      0/figYellow,
      318/figYellow%
    } {
      \node[ops dot=\colour] at (\ring.\angle) {};
    }

    \foreach \angle/\colour/\name in {
      135/figGreenFill/Green,
      22/figPinkFill/Pink,
      298/figYellowFill/Yellow%
    } {
      \node[ops bucket=\colour] (\ring\name) at (\ring.\angle) {};
    }
  }

  \foreach \angle in {221,238,261,279} {
    \opsSplitDot{leftRing.\angle}{figGreen}{figBlue}
  }

  \foreach \angle in {238,261,279} {
    \node[ops dot=figBlue] at (rightRing.\angle) {};
  }

  \node[ops bucket=figBlueFill] (rightRingBlue) at (rightRing.221) {};
  \node[ops dot=figBlue] at (rightRingBlue.center) {};

  \coordinate[below=of leftRing] (leftArray);
  \coordinate[below=of rightRing] (rightArray);

  \node[ops cell=figPinkFill, anchor=north]
    (leftPink) at (leftArray) {};
  \node[ops cell=figYellowFill, left=0pt of leftPink]
    (leftYellow) {};
  \node[ops cell=figGreenFill, right=0pt of leftPink]
    (leftGreen) {};

  \node[ops cell=figPinkFill, anchor=north east]
    (rightPink) at (rightArray) {};
  \node[ops cell=figYellowFill, left=0pt of rightPink]
    (rightYellow) {};
  \node[ops cell=figGreenFill, right=0pt of rightPink]
    (rightGreen) {};
  \node[ops cell=figBlueFill, right=0pt of rightGreen]
    (rightBlue) {};

  \coordinate (arrowLeft) at ($(leftRing.east)+(4,0)$);
  \coordinate (arrowRight) at ($(rightRing.west)-(4,0)$);

  \draw[fig arrow]
    ($(arrowLeft)+(0,3)$) --
    node[above] {\FuncSty{\rskExpand()}}
    ($(arrowRight)+(0,3)$);

  \draw[fig arrow]
    ($(arrowRight)-(0,3)$) --
    node[below] {\FuncSty{\rskShrink()}}
    ($(arrowLeft)-(0,3)$);

  \node[ops label, below left=2\figopsunit and 5\figopsunit of leftRingGreen]
    (bucketLabel) {Bucket};

  \draw[fig arrow]
    (bucketLabel.north east) -- (leftRingGreen.west);

  \node[ops label, left=15\figopsunit of leftRing.207,
        anchor=north east]
    (elementLabel) {$\dataKey{}$};

  \draw[fig arrow, dotted, shorten >=0.5\figopsunit]
    (elementLabel.south east)
    to[out=-40, in=-135] (leftRing.207);

  \node[ops label, below=4\figopsunit of elementLabel,
        anchor=north west]
    {\rskHashFn{$\dataKey{}$}};

  \figkllinset{leftInset}{above=\opsInsetRingGap of leftRing, anchor=south east}{7}{
    \opsInsetDot{leftInset-top}{1}{figGreen}
    \opsInsetSplitDot{leftInset-top}{2}{figGreen}{figBlue}
    \opsInsetSplitDot{leftInset-top}{3}{figGreen}{figBlue}
    \opsInsetDot{leftInset-bottom}{1}{figGreen}
  }

  \draw[fig dotted]
    (leftInset.south west) -- (leftRingGreen.north west);
  \draw[fig dotted]
    (leftInset.south east) -- (leftRingGreen.north east);

  \figkllinset{rightInset}{above=\opsInsetRingGap of rightRing, anchor=south east}{3}{
    \opsInsetDot{rightInset-top}{1}{figGreen}
    \opsInsetDot{rightInset-bottom}{1}{figGreen}
  }

  \draw[fig dotted]
    (rightInset.south west) -- (rightRingGreen.north west);
  \draw[fig dotted]
    (rightInset.south east) -- (rightRingGreen.north east);

  \coordinate (blueInsetCenter) at
    ($(leftRing.east)!0.41!(rightRing.west)$);

  \figkllinset{blueInset}{below=15\figopsunit of blueInsetCenter}{4}{
    \opsInsetDot{blueInset-top}{1}{figBlue}
    \opsInsetDot{blueInset-top}{2}{figBlue}
  }

  \draw[fig dotted]
    (blueInset.north east) -- (rightRingBlue.north west);
  \draw[fig dotted]
    (blueInset.south east) -- (rightRingBlue.south west);
\end{tikzpicture}
      \caption{}
      \label{fig:rsk:expand-shrink}
    \end{subfigure}%
    \hfill
    \begin{subfigure}[t]{0.52\textwidth}
      \centering
\begin{tikzpicture}[ops picture, baseline=(leftRing.center)]
  \node[ops ring] (leftRing) {};
  \node[ops ring, right=10\figopsunit of leftRing] (middleRing) {};
  \node[ops ring, right=24\figopsunit of middleRing] (rightRing) {};

  \foreach \angle/\colour in {
    158/figGreen,
    194/figGreen,
    325/figYellow%
  } {
    \node[ops dot=\colour] at (leftRing.\angle) {};
  }

  \foreach \angle/\topcolour/\bottomcolour in {
    221/figGreen/figBlue,
    261/figGreen/figBlue,
    55/figYellow/figRed%
  } {
    \opsSplitDot{leftRing.\angle}{\topcolour}{\bottomcolour}
  }

  \foreach \angle/\colour in {
    238/figBlue,
    279/figBlue,
     86/figRed%
  } {
    \node[ops dot=\colour] at (middleRing.\angle) {};
  }

  \foreach \angle/\topcolour/\bottomcolour in {
    176/figRed/figGreen,
    4/figBlue/figYellow%
  } {
    \opsSplitDot{middleRing.\angle}{\topcolour}{\bottomcolour}
  }

  \foreach \angle/\colour in {
    158/figGreen,
    176/figGreen,
    194/figGreen,
    238/figBlue,
    261/figBlue,
    279/figBlue,
     86/figRed,
     55/figRed,
      4/figYellow,
    325/figYellow%
  } {
    \node[ops dot=\colour] at (rightRing.\angle) {};
  }

  \foreach \ring in {leftRing,rightRing} {
    \node[ops bucket=figGreenFill] (\ring Green)
      at (\ring.135) {};
    \node[ops bucket=figYellowFill] (\ring Yellow)
      at (\ring.298) {};
  }

  \foreach \ring in {middleRing,rightRing} {
    \node[ops bucket=figPinkFill] (\ring Pink)
      at (\ring.22) {};
    \node[ops bucket=figBlueFill] (\ring Blue)
      at (\ring.221) {};
  }

  \node[ops dot=figBlue] at (rightRingBlue.center) {};

  \coordinate[below=of leftRing] (leftArray);
  \coordinate[below=of middleRing] (middleArray);
  \coordinate[below=of rightRing] (rightArray);

  \node[ops cell=figYellowFill, anchor=north east]
    (leftYellow) at (leftArray) {};
  \node[ops cell=figGreenFill, right=0pt of leftYellow]
    (leftGreen) {};

  \node[ops cell=figPinkFill, anchor=north east]
    (middlePink) at (middleArray) {};
  \node[ops cell=figBlueFill, right=0pt of middlePink]
    (middleBlue) {};

  \node[ops cell=figPinkFill, anchor=north east]
    (rightPink) at (rightArray) {};
  \node[ops cell=figYellowFill, left=0pt of rightPink]
    (rightYellow) {};
  \node[ops cell=figGreenFill, right=0pt of rightPink]
    (rightGreen) {};
  \node[ops cell=figBlueFill, right=0pt of rightGreen]
    (rightBlue) {};

  \node at ($(leftRing.east)!0.5!(middleRing.west)$)
    {$+$};

  \draw[fig arrow]
    ($(middleRing.east)+(4,0)$) --
    node[below=3\figopsunit, align=center, font=\figfont\ttfamily]
      {\rskMergeLabel{\\[-1.5pt]}()}
    ($(rightRing.west)-(4,0)$);

  \figkllinset{leftInset}{above=\opsInsetRingGap of leftRing}{2}{
    \opsInsetDot{leftInset-bottom}{1}{figYellow}
    \opsInsetSplitDot{leftInset-bottom}{2}{figYellow}{figRed}
  }

  \draw[fig dotted]
    (leftInset.south west) -- (leftRingYellow.north west);
  \draw[fig dotted]
    (leftInset.south east) -- (leftRingYellow.north east);

  \figkllinset{middleInset}{above=\opsInsetRingGap of middleRing}{2}{
    \opsInsetDot{middleInset-bottom}{1}{figRed}
    \opsInsetSplitDot{middleInset-bottom}{2}{figRed}{figGreen}
  }

  \draw[fig dotted]
    (middleInset.south west) -- (middleRingPink.north west);
  \draw[fig dotted]
    (middleInset.south east) -- (middleRingPink.north east);

  \figkllinset{rightInset}{above=\opsInsetRingGap of rightRing}{2}{
    \opsInsetDot{rightInset-bottom}{1}{figRed}
    \opsInsetDot{rightInset-bottom}{2}{figRed}
  }

  \draw[fig dotted]
    (rightInset.south west) -- (rightRingPink.north west);
  \draw[fig dotted]
    (rightInset.south east) -- (rightRingPink.north east);
\end{tikzpicture}
      \caption{}
      \label{fig:rsk:merge}
    \end{subfigure}
    \vspace{4pt}
    \begin{subfigure}[b]{0.50\textwidth}
      \centering
\begingroup

\newcommand{\opsSketchCellSize}{3\figopsunit}
\newcommand{\opsPlacementScale}{0.75}
\newcommand{\opsStarScale}{1.15}
\newcommand{\opsBallRadius}{2.6pt}

\newcommand{\opsSketchGrid}[4]{%
  \node[
    inner sep=0pt,
    outer sep=0pt,
    minimum width=\dimexpr\opsSketchCellSize*#3\relax,
    minimum height=\dimexpr\opsSketchCellSize*2\relax
  ] (#1) at (#2) {};

  \foreach \col in {1,...,#3} {
    \node[ops sketch cell=#4, anchor=north west]
      at ($(#1.north west)+
        (\dimexpr\opsSketchCellSize*\numexpr\col-1\relax\relax,0)$) {};

    \node[ops sketch cell=white, anchor=south west]
      at ($(#1.south west)+
        (\dimexpr\opsSketchCellSize*\numexpr\col-1\relax\relax,0)$) {};
  }
}

\newcommand{\tikzstar}[2]{%
  \begin{scope}[shift={#1}, scale=#2]
    \filldraw[fig marker, fill=figPurple, line join=miter]
      (-2.115, 0.565) -- (-0.495, 0.565) -- (0, 2.115)
      -- (0.495, 0.565) -- (2.115, 0.565)
      -- (0.825,-0.475) -- (1.335,-2.115)
      -- (0,-1.105) -- (-1.335,-2.115)
      -- (-0.825,-0.475) -- cycle;
  \end{scope}
}

\newcommand{\figinlinestar}{%
  \vcenter{\hbox{\tikz[x=1pt,y=1pt]{%
    \tikzstar{(0,0)}{\opsStarScale}
  }}}%
}

\begin{tikzpicture}[
  ops picture,
  ops sketch cell/.style={
    rectangle,
    draw,
    fill=#1,
    line width=\figthinlinewidth,
    minimum size=\opsSketchCellSize,
    inner sep=0pt,
    outer sep=0pt
  },
  ops sketch label/.style={
    ops label,
    font=\figtinyfont
  },
  ops placement box/.style={
    fig dotted,
    rectangle,
    draw,
    minimum width=49\figopsunit,
    minimum height=39\figopsunit,
    inner sep=0pt,
    outer sep=0pt
  }
]
  \node[ops ring] (partitionRing) {};

  \opsSketchGrid{sketchC}{partitionRing.158}{3}{white}
  \opsSketchGrid{sketchB}{partitionRing.270}{4}{white}
  \opsSketchGrid{sketchA}{partitionRing.45}{4}{figYellowFill}

  \node[ops sketch label, above=2\figopsunit of sketchC,
        xshift=-7\figopsunit]
    {Sketch C};
  \node[ops sketch label, below=2\figopsunit of sketchB]
    {Sketch B};
  \node[ops sketch label, above=2\figopsunit of sketchA]
    {Sketch A};

  \coordinate (partitionStar) at (partitionRing.101);

  \tikzstar{(partitionStar)}{1}

  \node[ops label, above left=4\figopsunit and 15\figopsunit
        of partitionStar]
    (elementLabel) {$\dataKey{}$};

  \draw[fig arrow, dotted, shorten >=2\figopsunit]
    (elementLabel.north east)
    to[out=45, in=135]
    coordinate[pos=0.25] (hashArrowTop)
    (partitionStar);

  \node[ops label, above=\figopsunit of hashArrowTop]
    {Partition Hash $\hashPart{\dataKey{}}$};

  \node[ops placement box,
        right=12\figopsunit of partitionRing.east,
        anchor=south west]
    (placementBox) {};

  \draw[fig dotted]
    (sketchA.north east) -- (placementBox.north west);
  \draw[fig dotted]
    (sketchA.east) -- (placementBox.south west);

  \node[ops label, below=\figopsunit of placementBox.north]
    (placementTitle) {Placement Hash};

  \node[ops label, below=\figopsunit of placementTitle]
    (placementEquation)
    {$\hashPlacement_i =
      \hashParamA{i} \cdot \partition + \hashParamB{i}$};

  \node[ops ring,
        minimum size={2*\opsPlacementScale*(\opsRingRadius)},
        above=2\figopsunit of placementBox.south]
    (placementRing) {};

  \begin{scope}[
    every node/.append style={scale=\opsPlacementScale}
  ]
    \foreach \angle/\colour in {
      158/figGreen,
      176/figGreen,
      194/figGreen,
      238/figBlue,
      261/figBlue,
      279/figBlue,
      111/figRed,
       55/figRed,
        4/figYellow,
      325/figYellow%
    } {
      \node[ops dot=\colour] at (placementRing.\angle) {};
    }

    \foreach \angle/\colour/\name in {
      135/figGreenFill/Green,
       22/figPinkFill/Pink,
      298/figYellowFill/Yellow,
      221/figBlueFill/Blue%
    } {
      \node[ops bucket=\colour] (placement\name)
        at (placementRing.\angle) {};
    }

    \node[ops dot=figBlue] at (placementBlue.center) {};
  \end{scope}

  \draw[fig arrow, dotted,
        shorten <=2\figopsunit,
        shorten >=2\figopsunit]
    (partitionStar)
    to[out=-70, in=210, looseness=1.2]
    (placementRing.176);

  \node[ops label, below=2\figopsunit of placementBox] {%
    \renewcommand{\arraystretch}{1.1}%
    $\begin{array}{@{}r@{\;}c@{}l@{}}
        & \figinlinestar
          & {}= \hashPart{\dataKey{}} \\
        & \figinlineball[\opsBallRadius]{figGreen}
          & {}= \hashPlacement_i
            = \hashParamA{i}\,\figinlinestar
            + \hashParamB{i} \\
      \to & \figinlinestar
          & {}= (\figinlineball[\opsBallRadius]{figGreen}
            - \hashParamB{i})\,\hashParamA{i}^{-1}
    \end{array}$%
  };
\end{tikzpicture}

\endgroup
      \caption{}
      \label{fig:rsk:reversible-hashing}
    \end{subfigure}
  \caption{\algoname{}'s structure-defining operations: (a) \rskFigureOp{\rskResize{}} (\rskFigureOp{\rskExpand{}} or \rskFigureOp{\rskShrink{}}) operations add or remove boundary points on the consistent hash ring of each sketch row, redistributing counts using per-bucket KLL sketches. (b) \rskFigureOp{\rskMerge{}} of two sketches creates for each row a unified ring of combined width, and redistributes both input sketches to the new ring structure. (c) Partition-aware hashing: an item is mapped to a fingerprint \partition{} via a uniform hash function \hashPart{\dataKey{}}, then to a point on each row $i$ ring via pairwise-independent placement hashing $\hashPlacement = \hashParamA{i} \cdot \partition + \hashParamB{i}$, which determines bucket mapping; \partition{} can be recovered from \hashPlacement{} through modular multiplicative inverse, hence avoiding additional storage needs.%
  }
  \label{fig:resketch-operations}
  \Description{Combined figure showing \algoname{}'s structure-defining operations}
\end{figure*}
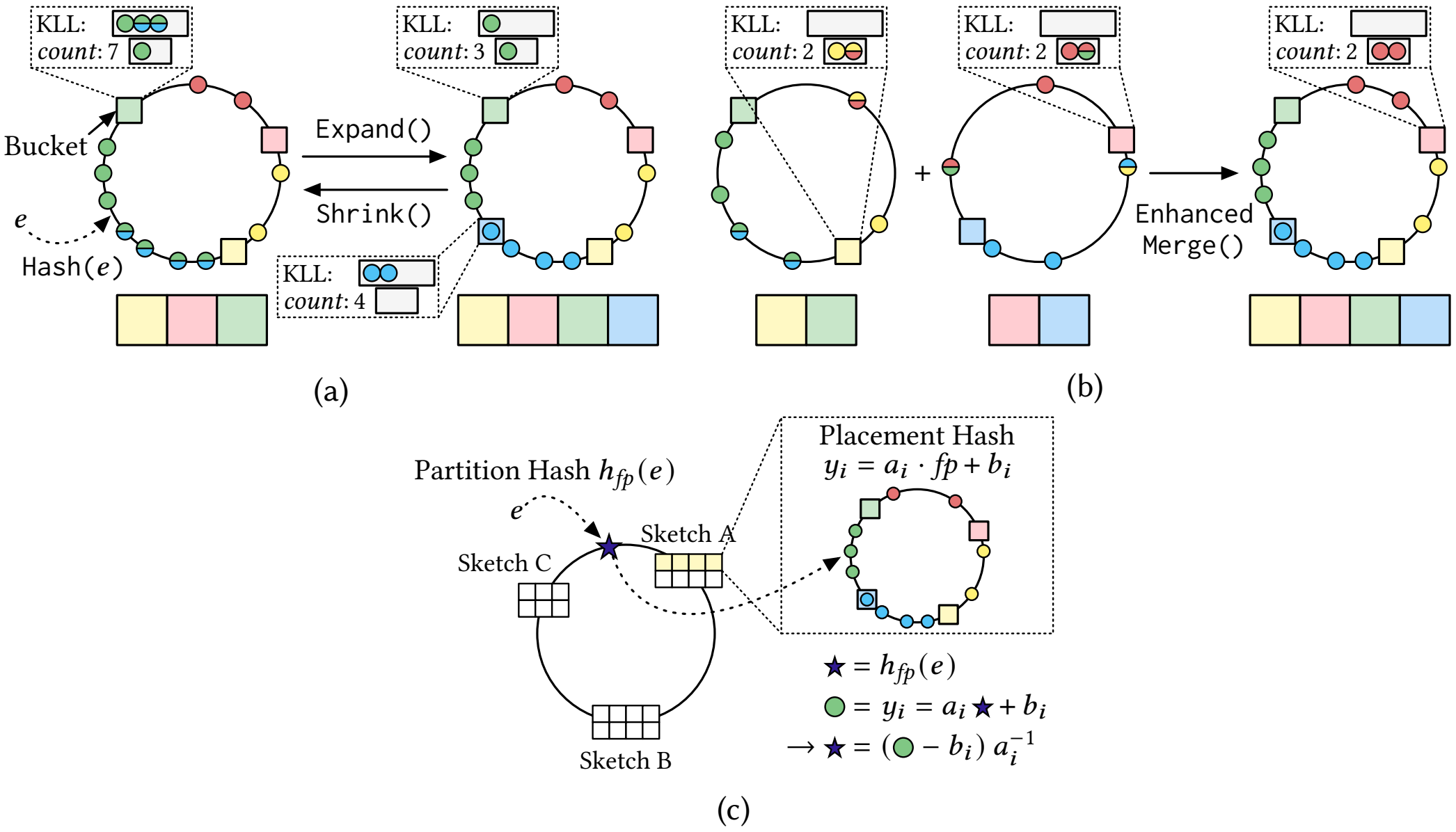

Building upon the rationale outlined in the introduction, this section presents \algoname{}, a matrix-based frequency estimation sketch design that achieves \textit{resizability}, \textit{enhanced mergeability}, and \textit{partitionability}.
We build \algoname{} progressively: \autoref{sec:rsk:overview} introduces the sketch layout, algorithm overview, and intuition, \autoref{sec:rsk:data-operations} explains the data manipulation operations (\FuncSty{\rskUpdate} and \FuncSty{\rskEstimate}), and \autoref{sec:rsk:structure-operations} details bucket redistribution, the shared mechanism behind structure-defining operations, along with those operations (\FuncSty{\rskResize}, \FuncSty{\rskMerge}, and \FuncSty{\rskPartition}).

\subsection{Overview and Intuition}
\label{sec:rsk:overview}
\algoname{} uses a ``sketch of sketches'' architecture: a $\sketchWidth \times \sketchHeight$ matrix of richer buckets rather than simple counters.
Each bucket contains:
\begin{enumerate*}[(1)]
    \item a primary counter, $\rskIndexed{i}{j}.\rskBktCount$, tracking the occurrences of items mapped to the bucket, and
    \item a quantile sketch, $\rskIndexed{i}{j}.\rskBktQSketch$, which summarizes \emph{the distribution of those items' hash values}\footnotemark{};
\end{enumerate*}
all notation is shown in \autoref{tab:notations}.

\footnotetext{Note that it stores hash values, not items, allowing it to track the distribution over the continuous hash domain,
essential for redistribution, as detailed in \autoref{sec:rsk:structure-operations}.}

\textit{Bucket Selection.}
We make two alterations to the de facto standard hashing for bucket selection as used in CMS (\autoref{sec:preliminaries}).
First, we swap the outer $\bmod \sketchWidth$ term for \textbf{consistent hashing} to select buckets, while keeping the inner term $(\hashParamA{i} x + \hashParamB{i}) \bmod \hashPrime$ to generate pairwise-independent values in a hash space $[0, \hashPrime - 1]$.
As described in idea \bcircle{1} in \autoref{sec:intro}, the item's hash values represent positions on a logical ring divided into \sketchWidth{} contiguous segments.
The segment boundary points for each row $i$ are stored in \rskRings\idxd{i}, initialized by sampling \sketchWidth{} random points from the hash space.
The bucket for an item is determined by finding the segment containing the position the item is hashed to on the ring;
\hyperref[fn:rsk:find-bucket]{\rskFindBucketFn} (\autoref{alg:rsk:update-estimate}) uses binary search to perform this in $\bigO(\log \sketchWidth)$ steps.
Because bucket assignments are determined by these boundary points, structure-defining operations simply add, remove, or change them instead of altering the hash functions,
and then, as mentioned in idea \bcircle{2},
redistribute bucket contents accordingly by using the quantile information kept in the \rskBktQSketch{}
of each bucket (detailed in \autoref{sec:rsk:structure-operations}).

\textit{Enabling Partitioning} (idea \bcircle{3}).
Second, we assign each item \dataKey{} an immutable identifier, called \textbf{fingerprint}, via a uniform hash function \hashPart{\dataKey{}}, and use this fingerprint as the input key for the bucket selection hash; the complete hash function as a result of these changes is shown in \hyperref[fn:rsk:hash]{\rskHashFn} (\autoref{alg:rsk:update-estimate}).
The fingerprint lets partitioning become dynamic/flexible in an analogous way to bucket selection.
Partitions are segments on a logical ring over the fingerprint domain, which allows partitioned sketches' states to be further partitioned
or merged by adding or removing boundaries.

\begin{algorithm}[t]
    \caption{\algoname{} -- \rskUpdate{} \& \rskEstimate{} Operations}
    \label{alg:rsk:update-estimate}

    \nonl\tcp{\rskSeeds{}[\sketchHeight{}]: Array of \sketchHeight{} unique seeds for hashing}
    \tcp{\rskRings[\sketchHeight{}]: \sketchHeight{} consistent hash rings, with ring segments sorted by end point}
    \tcp{\rskBuckets[\sketchHeight{}][\sketchWidth{}]: 2D matrix of \{\rskBktCount, \rskBktQSketch\} structs}
    \BlankLine

    \nl\Fn{\rskHashFn{\dataKey{}, \hashPartSeed{i}}}{\label{fn:rsk:hash}
        $\partition \gets \hashPart{\dataKey{}}$\tcp*{A uniform hash function}\label{line:rsk:hash:fp}
        \Return $\hashPartSeed{i}.a \cdot \partition + \hashPartSeed{i}.b$\label{line:rsk:hash:pairwise}
    }
    \BlankLine

    \Fn{\rskFindBucketFn{$\itemHash$, $\rskRing$}}{\label{fn:rsk:find-bucket}
        \Return{$\mathit{id}$ of first segment in \rskRing{} whose $\mathit{end\_point} \geq \itemHash$ \tcp*{With wrap-around handling}}\label{line:rsk:find-bucket:find-segment}
    }
    \BlankLine

    \Fn{\rskUpdateFn{\dataKey}}{\label{fn:rsk:update}
        \ForEach{row $i \gets 0$ \KwTo $\sketchHeight-1$}{
            $\hashPlacement \gets \hyperref[fn:rsk:hash]{\FuncCall{\rskHash}{\dataKey{}, \rskSeeds\idxd{i}}}$\;\label{line:rsk:update:hash}
            $\mathit{id} \gets \hyperref[fn:rsk:find-bucket]{\FuncCall{\rskFindBucket}{\hashPlacement{}, \rskRings\idxd{i}}}$\;\label{line:rsk:update:findbucket}
            $\rskIndexed{i}{id}.\rskBktCount{} \pluseq 1$\;
            $\rskIndexed{i}{id}.\rskBktQSketch{}.\hyperref[fn:kll:update]{\FuncCall{\kllUpdate}{\hashPlacement}}$\;
        }
    }
    \BlankLine

    \Fn{\rskEstimateFn{\dataKey}}{\label{fn:rsk:estimate}
        $\mathit{estimates} \gets \text{array with \sketchHeight{} entries}$\;
        \ForEach{row $i \gets 0$ \KwTo $\sketchHeight-1$}{
            $\hashPlacement \gets \hyperref[fn:rsk:hash]{\FuncCall{\rskHash}{\dataKey{}, \rskSeeds\idxd{i}}}$\;
            $\mathit{id} \gets \hyperref[fn:rsk:find-bucket]{\FuncCall{\rskFindBucket}{\hashPlacement, \rskRings\idxd{i}}}$\;
            $\mathit{estimates}\idxd{i} \gets \rskIndexed{i}{id}.\rskBktQSketch{}.\hyperref[fn:kll:estimate-frequency]{\FuncCall{\kllEstimateFrequency}{\hashPlacement}}$\;\label{line:rsk:query:kll-estimate}
        }
        \Return{$\mathrm{median}(\mathit{estimates})$ \tcp*{Estimator: median of KLL estimates}}
    }
\end{algorithm}

\textit{Intuition and Quantile Sketch Instantiation.}
To build the intuition for \algoname{}'s structure---a matrix of quantile sketches---let us first consider the static setting (i.e., without structure-defining operations).
Each bucket's quantile sketch (\rskBktQSketch{}) summarizes the distribution of hash values mapped to it.
Taking the difference between an item's \emph{inclusive} and \emph{exclusive} ranks (the counts of hash values $\leq$ and $<$ its hash value, respectively) gives the estimated frequency of the item.
Maintaining \sketchHeight{} rows independently and returning the median of their estimates amplifies the confidence.
Items are hashed into \sketchWidth{} buckets, so a frequent item can only dominate the \rskBktQSketch{} within its own bucket, allowing less frequent items in other buckets to be estimated more accurately.
We instantiate each \rskBktQSketch{} with a ``fixed-\kllParam{}'' (i.e., fixed memory budget) KLL for its mergeability and well-established analysis, and extend it by \autoref{alg:kll:extended} to support summary splitting (\hyperref[fn:kll:rebuild]{\kllRebuildFn}) and the above frequency estimator (\hyperref[fn:kll:estimate-frequency]{\kllEstimateFrequencyFn}).
In dynamic settings, \algoname{} supports structure-defining operations by changing the number of ``fixed-\kllParam{}'' KLLs per row while still leveraging the established analysis of KLL.

\subsection{Data Manipulation Operations}
\label{sec:rsk:data-operations}

\begin{algorithm}[t]
    \caption{Extensions to KLL Quantile Sketch (\rskBktQSketch{})}
    \label{alg:kll:extended}

    \Fn{\kllEstimateFrequencyFn{\itemHash{}} \tcp*[f]{For {\rmfamily\algoname{}} \hyperref[fn:rsk:estimate]{\rskEstimateFn}}}{\label{fn:kll:estimate-frequency}
        $\mathit{estimated\_count} \gets 0$\;
        \ForEach{level \kllLevel{}}{
            \ForEach{$\mathit{value}$ in compactor at level \kllLevel{}}{
                \lIf{$\mathit{value} = \itemHash{}$}{%
                    $\mathit{estimated\_count} \pluseq \smash{2^{\kllLevel}}$
                }
            }
        }
    \Return{$\mathit{estimated\_count}$}\;
    }
    \BlankLine

    \Fn{\kllRebuildFn{$\mathit{start}$, $\mathit{end}$}%
        \tcp*[f]{For structure-defining operations (\autoref{sec:rsk:structure-operations})}
    }{\label{fn:kll:rebuild}
        $\mathit{new\_kll} \gets$ new KLL()%
        \tcp*{With the same \kllParam{} as this sketch}
        \tcp{Filter values within specified range to build new KLL}
        \ForEach{level \kllLevel{} of this sketch's \kllComps}{
            \ForEach{$\mathit{value}$ in compactor at level \kllLevel{}}{
                \If{$\mathit{start} < \mathit{value} \le \mathit{end}$}{
                    Add $\mathit{value}$ to compactor at level \kllLevel{} in $\mathit{new\_kll}$\;
                    $\mathit{new\_kll}.\mathit{total\_count} \pluseq \smash{2^{\kllLevel}}$%
                    \tcp*{Auxiliary variable for \autoref{sec:resketch-analysis}}\label{line:kll:filter:total-count}
                }
            }
        }
        \Return{$\mathit{new\_kll}$}\;
    }
\end{algorithm}

Update and Query operate on one bucket in each row, and we now describe how they build and use the state kept in each bucket.

\textit{Update.}
An incoming item \dataKey{} is processed according to \hyperref[fn:rsk:update]{\rskUpdateFn} (\autoref{alg:rsk:update-estimate}), using the described bucket selection scheme:
compute the pairwise-independent (inner) hash of its fingerprint using the per-row seeds (\autoref{line:rsk:update:hash}), then find the responsible bucket in the respective row (\autoref{line:rsk:update:findbucket}).
In this bucket, increment \rskBktCount{} and add the element to the \rskBktQSketch{}
using \hyperref[fn:kll:update]{\kllUpdateFn} (\autoref{alg:kll}).
Updates take $\bigO\big(\sketchHeight(\log \sketchWidth + \log \kllParam)\big)$ steps, which accounts for \sketchHeight{} bucket selections ($\bigO(\log \sketchWidth)$ each) and KLL updates ($\bigO(\log\kllParam)$ each).
The term $\log\kllParam$ is achieved by using the lazy compaction strategies from~\cite{ivkinStreamingQuantilesAlgorithms2022} (compared to $\bigO(\kllParam)$ in the standard version~\cite{karninOptimalQuantileApproximation2016}).

\textit{Query.}
To estimate the frequency of item \dataKey{}, \hyperref[fn:rsk:estimate]{\rskEstimateFn} (\autoref{alg:rsk:update-estimate}) collects an estimate from each row by
finding the bucket containing \dataKey{}, then
obtaining a
frequency estimate \frequencyEst{\dataKey{}} from the KLL stored there using the \hyperref[fn:kll:estimate-frequency]{\kllEstimateFrequencyFn} extension (\autoref{alg:kll:extended}).
To obtain \frequencyEst{\dataKey{}}, \hyperref[fn:kll:estimate-frequency]
{\kllEstimateFrequencyFn} calculates the difference between the \emph{inclusive} and \emph{exclusive} ranks of \dataKey{}'s hash value by scanning the contents of the KLL for occurrences of \dataKey{}'s hashed representation \hashPlacement{}
and returns their summed weights; \autoref{lem:kll-frequency-error} analyzes this estimator and its approximation bounds.
The final estimate is the median of the per-row estimates; since KLL estimates have two-sided error, the minimum estimator (as in CMS) is unsuitable
and, unlike the mean, the median is robust against outliers caused by heavy collisions in specific rows.
The approximation bounds for this method are derived in \autoref{sec:resketch-analysis}.
Queries take $\bigO\big(\sketchHeight(\log \sketchWidth + \kllParam)\big)$ steps.

\subsection{Structure-Defining Operations}
\label{sec:rsk:structure-operations}
Each structure-defining operation makes use of the bucket's
\rskBktQSketch{} to redistribute counts when bucket boundaries change.
We first explain how this works, followed by detailing each operation.

\begin{algorithm}[t]
    \caption{\algoname{} -- Redistribute Row}
    \label{alg:rsk:redistribute-row}

    \Fn{\rskRedistributeRowFn{in\_ring, in\_buckets, out\_ring}}{\label{fn:rsk:redistribute-row}
        $\mathit{out\_buckets} \gets$ new array of empty buckets for \FuncArgSty{out\_ring}\;

        $\mathit{union\_ring} \gets \FuncArgSty{in\_ring} \cup \FuncArgSty{out\_ring}$\tcp*{All unique boundary points}\label{line:rsk:redist:union}

        \ForEach(\tcp*[f]{With wrap-around for the last segment}){segment ($\mathit{start}$, $\mathit{end}$) in $\mathit{union\_ring}$}{

            \tcp{Find source and destination buckets for this range}
            $\mathit{in\_id} \gets \hyperref[fn:rsk:find-bucket]{\FuncCall{\rskFindBucket}{\mathit{end}, \FuncArgSty{in\_ring}}}$\;\label{line:rsk:redist:find-in-bkt}
            $\mathit{out\_id} \gets \hyperref[fn:rsk:find-bucket]{\FuncCall{\rskFindBucket}{\mathit{end}, \FuncArgSty{out\_ring}}}$\;\label{line:rsk:redist:find-out-bkt}
            $\mathit{in\_bucket} \gets \FuncArgSty{in\_buckets}\idxd{in\_id}$\;

            $\mathit{count} \gets \mathit{in\_bucket}.\rskBktQSketch{}.\hyperref[fn:kll:get-count-in-range]{\FuncCall{\kllGetCountInRange}{\mathit{start}, \mathit{end}}}$\;\label{line:rsk:redist:get-count}

            \If{$\mathit{count} > 0$}{
                \tcp{Move the data for this range to its destination}
                $\mathit{out\_buckets}\idxd{out\_id}.\rskBktCount{} \pluseq{} \mathit{count}$\;\label{line:rsk:redist:move-count}
                $\mathit{sub\_sketch} \gets \mathit{in\_bucket}.\rskBktQSketch{}.\hyperref[fn:kll:rebuild]{\FuncCall{\kllRebuild}{\mathit{start}, \mathit{end}}}$\;\label{line:rsk:redist:filter-kll}
                $\mathit{out\_buckets}\idxd{out\_id}.\rskBktQSketch{}.\hyperref[fn:kll:merge]{\FuncCall{\kllMerge}{\mathit{sub\_sketch}}}$\;\label{line:rsk:redist:merge-kll}
            }
        }
        \Return $\mathit{out\_buckets}$\;
    }
\end{algorithm}

\textit{Bucket Redistribution.}
When a bucket's boundaries change during structural changes,
its quantile information must also be redistributed to the new buckets accordingly, to be available for future operations.
To this end, \hyperref[fn:rsk:redistribute-row]{\rskRedistributeRowFn} (\autoref{alg:rsk:redistribute-row}) transforms \FuncArgSty{in\_buckets} with \sketchWidth{} buckets (and corresponding segment boundaries \FuncArgSty{in\_ring}) to a new bucket array conforming to \sketchWidthNew{} boundary points given in \FuncArgSty{out\_ring}.
It first builds the sorted union of the old (\FuncArgSty{in\_ring}) and new (\FuncArgSty{out\_ring}) segment endpoints (\autoref{line:rsk:redist:union}).
For each resulting segment, it finds the source and destination bucket (lines~\ref{line:rsk:redist:find-in-bkt}--\ref{line:rsk:redist:find-out-bkt}), and counts the sampled items in the source \rskBktQSketch{} that fall into this segment (\autoref{line:rsk:redist:get-count}).
To transfer these items to the destination bucket, \hyperref[fn:kll:rebuild]{\kllRebuildFn} scans the contents of the source bucket's \rskBktQSketch{} (\autoref{line:rsk:redist:filter-kll}) to build a KLL containing only these items (\autoref{lem:kll-preservation} in \autoref{sec:resketch-analysis} shows that the resulting summary is a valid KLL), which is then merged into \rskBktQSketch{} of the target bucket with \hyperref[fn:kll:merge]{\kllMergeFn} (a level-wise union of their compactors, triggering compaction as needed) to perform the transfer (\autoref{line:rsk:redist:merge-kll}).
For source and target widths \sketchWidth{} and \sketchWidthNew{}, redistribution takes $\bigO\big((\sketchWidth + \sketchWidthNew)(\log \sketchWidth + \log \sketchWidthNew + \kllParam)\big)$
steps, arising from creating the union ring in $\bigO(\sketchWidth + \sketchWidthNew)$, followed by iterating through the resulting $\bigO(\sketchWidth + \sketchWidthNew)$ segments: for each, identifying the source and destination buckets using binary search takes $\bigO(\log \sketchWidth)$ and $\bigO(\log \sketchWidthNew)$, respectively,
followed by the KLL operations, which perform linear scans of compactors in $\bigO(\kllParam)$.
The accuracy guarantees are shown in \autoref{sec:resketch-analysis}.

\begin{algorithm}
    \caption{\algoname{} -- \rskResize{} Operation}
    \label{alg:rsk:resize}

    \Fn{\rskResizeFn{\sketchInst{}, \sketchWidthNew{}}}{\label{fn:rsk:resize}
    $\mathit{buckets} \gets \text{new bucket array of size } \FuncArgSty{\sketchInst{}}.\sketchHeight{} \times \FuncArgSty{\sketchWidthNew};
    \ \: \Delta \gets \FuncArgSty{\sketchWidthNew} - \FuncArgSty{\sketchInst{}}.\sketchWidth$\;

    \ForEach{row $i \gets 0$ \KwTo $\sketchInst{}.\sketchHeight{}-1$} {
        $\mathit{prev\_ring} \gets \text{copy of } \FuncArgSty{\sketchInst{}}.\rskRings\idxd{i}$\tcp*{N.B.: not $\sketchInst{}.\rskBuckets\idxd{i}$}\label{line:rsk:resize:copy-ring}

        \lIf{$\Delta > 0$}{%
            add $\Delta$ random points to $\FuncArgSty{\sketchInst{}}.\rskRings\idxd{i}$
        }
        \lElse{%
            remove $\smash{|\Delta|}$ random points from $\FuncArgSty{\sketchInst{}}.\rskRings\idxd{i}$
        }

        $\rskBuckets\idxd{i} \gets \hyperref[fn:rsk:redistribute-row]{\FuncCall{\rskRedistributeRow}{\mathit{prev\_ring}, \sketchInst{}.\rskBuckets\idxd{i}, \sketchInst{}.\rskRings\idxd{i}}}$\;\label{line:rsk:resize:redist-row}
    }

    $\FuncArgSty{\sketchInst{}}.\rskBuckets \gets \mathit{buckets};
    \ \: \FuncArgSty{\sketchInst{}}.\sketchWidth \gets \FuncArgSty{\sketchWidthNew}$\;
    }
\end{algorithm}

\begin{algorithm}[t]
    \caption{\algoname{} -- \rskMerge{} Operation}
    \label{alg:rsk:merge}

    \Fn{\rskMergeFn{\sketchInst{1}, \sketchInst{2}, \sketchWidthNew{}}}{\label{fn:rsk:merge}%
        \sketchInst{merged} $\gets$ new \algoname{}($\sketchInst{1}.\sketchWidth{} + \sketchInst{2}.\sketchWidth{}$, \sketchInst{1}.\sketchHeight{}, \sketchInst{1}.\rskSeeds{})\;
        \ForEach{row $i \gets 0$ \KwTo $\sketchInst{1}.\sketchHeight{}-1$} {
            $\sketchInst{merged}.\rskRings\idxd{i} \gets \sketchInst{1}.\rskRings\idxd{i} \cup \sketchInst{2}.\rskRings\idxd{i}$\;\label{line:rsk:merge:new-ring}
            $\mathit{T1} \gets$ \hyperref[fn:rsk:redistribute-row]{\FuncCall{\rskRedistributeRow}{\sketchInst{1}.\rskRings\idxd{i}, \sketchInst{1}.\rskBuckets\idxd{i}, \sketchInst{merged}.\rskRings\idxd{i}}}\;\label{line:rsk:merge:redist-t1}
            $\mathit{T2} \gets$ \hyperref[fn:rsk:redistribute-row]{\FuncCall{\rskRedistributeRow}{\sketchInst{2}.\rskRings\idxd{i}, \sketchInst{2}.\rskBuckets\idxd{i}, \sketchInst{merged}.\rskRings\idxd{i}}}\;\label{line:rsk:merge:redist-t2}
            \ForEach{bucket $\mathit{j} \gets 0$ \KwTo $\sketchInst{1}.\sketchWidth{} + \sketchInst{2}.\sketchWidth{}-1$}{
                $\sketchInst{merged}$.\rskIndexed{i}{j}.\rskBktCount{} $\gets \mathit{T1}\idxd{j}$.\rskBktCount{} $+$ $\mathit{T2}\idxd{j}$.\rskBktCount{}\;\label{line:rsk:merge:merge-count}
                $\sketchInst{merged}$.\rskIndexed{i}{j}.\rskBktQSketch{} $\gets \mathit{T1}\idxd{j}$.\rskBktQSketch{}\;
                $\sketchInst{merged}$.\rskIndexed{i}{j}.\rskBktQSketch{}.\hyperref[fn:kll:merge]{\FuncCall{\kllMerge}{$\mathit{T2}\idxd{j}$.\rskBktQSketch{}}}\;\label{line:rsk:merge:merge-kll}
            }
        }
        \lIf{$\FuncArgSty{\sketchWidthNew} \neq \sketchInst{1}.\sketchWidth{} + \sketchInst{2}.\sketchWidth{}$}{%
            \hyperref[fn:rsk:resize]{\FuncCall{\rskResize}{\sketchInst{merged}, \FuncArgSty{\sketchWidthNew}}}%
        }
        \Return{\sketchInst{merged}}\;
    }
\end{algorithm}

\textit{Resize.}
The \hyperref[fn:rsk:resize]{\rskResizeFn} operation (\autoref{alg:rsk:resize}, \autoref{fig:rsk:expand-shrink}) adjusts the row width from \sketchWidth{} to \sketchWidthNew{}.
It first calculates $\Delta = \sketchWidthNew - \sketchWidth$;
if $\Delta > 0$, the sketch expands by adding $\Delta$ new points to each row's ring, effectively splitting buckets to increase granularity, else (if $\Delta < 0$), shrinks by removing $|\Delta|$ points, thus merging adjacent buckets.
Then, the contents of affected buckets are redistributed using \hyperref[fn:rsk:redistribute-row]{\rskRedistributeRowFn} (\autoref{alg:rsk:redistribute-row}) (as described above).
The cost of \hyperref[fn:rsk:resize]{\rskResizeFn} is $\bigO\big(\sketchHeight  (\sketchWidth + \sketchWidthNew)  (\log \sketchWidth + \log \sketchWidthNew + \kllParam)\big)$, given by the cost of \hyperref[fn:rsk:redistribute-row]{\rskRedistributeRowFn} on each of \sketchHeight{} rows.

\textit{\rskMerge{}.}
To combine $\sketchInst{1}(\sketchWidth_{1}, \sketchHeight)$ and $\sketchInst{2}(\sketchWidth_{2}, \sketchHeight)$ into a sketch $\sketchInst{merged}(\sketchWidth_{1}+\sketchWidth_{2}, \sketchHeight)$, \linebreak\hyperref[fn:rsk:merge]{\rskMergeFn} (\autoref{alg:rsk:merge},~\autoref{fig:rsk:merge}) merges the state as follows:
for each row $i$, a new merged ring is formed by the union of the bucket boundary points of the input rings \sketchInst{1}.\rskRings\idxd{i} and \sketchInst{2}.\rskRings\idxd{i}
(\autoref{line:rsk:merge:new-ring}), followed by redistributing the contents of \sketchInst{1}.\rskBuckets\idxd{i} and \sketchInst{2}.\rskBuckets\idxd{i} into temporary bucket arrays conforming to the new ring's bucket boundaries (using \hyperref[fn:rsk:redistribute-row]{\rskRedistributeRowFn}, lines \ref{line:rsk:merge:redist-t1}--\ref{line:rsk:merge:redist-t2}), and finally merging the resulting buckets by summing their \rskBktCount{} and merging their \rskBktQSketch{} (using \hyperref[fn:kll:merge]{\kllMergeFn}, lines \ref{line:rsk:merge:merge-count}--\ref{line:rsk:merge:merge-kll}).
An optional resize can be applied to achieve a desired target size.
To merge more sketches, \hyperref[fn:rsk:merge]{\rskMergeFn} can be generalized either by unioning all rings simultaneously or by iterative pairwise merging.
Note that all input sketches must have a common \sketchHeight{} and per-row \rskSeeds{}.
\hyperref[fn:rsk:merge]{\rskMergeFn} takes $\bigO\big(\sketchHeight(\sketchWidth_1 + \sketchWidth_2)(\log(\sketchWidth_1 + \sketchWidth_2) + \kllParam)\big)$ steps,
arising from redistributing each of \sketchHeight{} rows to $\sketchWidth_1 + \sketchWidth_2$ buckets, and then merging their KLLs in $\bigO(\kllParam)$ steps~\cite{karninOptimalQuantileApproximation2016}.

\begin{algorithm}
    \caption{\algoname{} -- \rskPartition{} Operation}
    \label{alg:rsk:split}

    \Fn{\rskModInverseFn{$a$}}{\label{fn:rsk:mod-inverse}
        \Return{$a^{-1}$} \tcp*{$(a \cdot \smash{a^{-1}}) \bmod \smash{2^W} = 1$, where $W$ is CPU word width}
    }
    \BlankLine

    \Fn{\rskRecoverPartitionHashFn{\hashPlacement, \hashPartSeed{i}}}{\label{fn:rsk:recover-partition-hash}
        \tcp{$\hashPlacement = \hashPartSeed{i}.a \cdot \partition + \hashPartSeed{i}.b \ \implies \ \partition = (\hashPlacement - \hashPartSeed{i}.b) \cdot \smash{(\hashPartSeed{i}.a)^{-1}}$}
        \Return{$(\hashPlacement - \hashPartSeed{i}.b) \ \cdot \ $\hyperref[fn:rsk:mod-inverse]{\FuncCall{\rskModInverse}{$\hashPartSeed{i}.a$}}}\;
    }
    \BlankLine

    \Fn{\rskPartitionFn{\sketchInst{}, $\sketchWidth_1$, $\sketchWidth_2$}}{\label{fn:rsk:split}

        \sketchInst{1} $\gets$ new \algoname{}($\sketchWidth_1$, \sketchInst{}.\sketchHeight{}, \sketchInst{}.\rskSeeds{})\;
        \sketchInst{2} $\gets$ new \algoname{}($\sketchWidth_2$, \sketchInst{}.\sketchHeight{}, \sketchInst{}.\rskSeeds{})\;

        \tcp{Split proportionally to sizes of the outputs}
        $\mathit{split\_point} \gets \smash{\big(\sketchWidth_1 / (\sketchWidth_1 + \sketchWidth_2)\big)} \cdot \text{ \sketchInst{}'s  fingerprint range}$\label{line:rsk:partition:split-point}\;

        \ForEach{(row $i$, item \hashPlacement{}, $\mathit{weight}$) in \FuncArgSty{\sketchInst{}}}{
            \partition{} $\gets$ \hyperref[fn:rsk:recover-partition-hash]{\FuncCall{\rskRecoverPartitionHash}{\hashPlacement{}, \sketchInst{}.\rskSeeds\idxd{i}}}\;
            \lIf{$\partition < \mathit{split\_point}$}{%
                \hyperref[fn:rsk:reinsert]{\FuncCall{\rskReinsert}{\sketchInst{1}, $i$, \hashPlacement{}, $\mathit{weight}$}}%
            }
            \lElse{%
                \hyperref[fn:rsk:reinsert]{\FuncCall{\rskReinsert}{\sketchInst{2}, $i$, \hashPlacement{}, $\mathit{weight}$}}%
            }
        }
        \Return{\sketchInst{1}, \sketchInst{2}}\;
    }
    \BlankLine

    \Fn{\rskReinsertFn{\sketchInst{}, $i$, \hashPlacement, $\mathit{weight}$}}{\label{fn:rsk:reinsert}
        Find \hashPlacement{}'s bucket in \sketchInst{}.\rskBuckets\idxd{i} (via \hyperref[fn:rsk:find-bucket]{\FuncSty{\rskFindBucket}}), increment its \rskBktCount{} by $\mathit{weight}$ and insert $(\!\hashPlacement, \mathit{weight})$ directly to the correct level $\kllLevel = \log_2(\mathit{weight})$ of its \rskBktQSketch{}; no compaction is induced\;
    }
\end{algorithm}

\textit{Partition.}
The \hyperref[fn:rsk:split]{\rskPartitionFn} operation (\autoref{alg:rsk:split}, \autoref{fig:rsk:reversible-hashing}) splits $\sketchInst{}(\sketchWidth, \sketchHeight)$ into two smaller, separate instances $\sketchInst{1}(\sketchWidth_1, \sketchHeight)$ and $\sketchInst{2}(\sketchWidth_2, \sketchHeight)$ (where $\sketchWidth = \sketchWidth_1 + \sketchWidth_2$).
As noted in \autoref{sec:intro}, simply splitting the sketch's state into two halves undermines the purpose of partitioning (e.g., efficient distributed/parallel processing) as the hash domain remains unpartitioned and updates may need to touch both halves.
Instead, we use the immutable fingerprint (see \autoref{sec:rsk:overview} and \autoref{line:rsk:hash:fp})
of each item and alter the fingerprint-to-partition mapping, analogous to how bucket selection is adjusted during \rskResizeFn.
Since each bucket's \rskBktQSketch{} already stores the hash value \hashPlacement{} (hashed from \partition{} using the row's seed), also storing \partition{} would add memory overhead; thus, \partition{} must be recoverable from \hashPlacement{}.
Since the hash value results from a modulo-$p$ operation, multiple fingerprints may map to the same hash value.
To recover \partition{} from \hashPlacement{}, we can map the \partition{} to a general finite field $\mathbb{GF}(2^W)$ to perform all arithmetic operations~\cite{mitzenmacherProbabilityComputingRandomized2012}.
Here, the linear transformation $\hashParamA{i}\!\cdot\!x + \hashParamB{i}$ is a bijection for all $\hashParamA{i} \neq 0$, so \partition{} can always be recovered from the hash value.
As shown in \autoref{alg:rsk:split}, \hyperref[fn:rsk:split]{\rskPartitionFn} leverages this reversibility: it iterates over every sampled item in the sketch, recovers \partition{} to determine which of the two new sketches the sample belongs to, and moves the sample to the same level in the target KLL using \hyperref[fn:rsk:reinsert]{\rskReinsertFn}.
With $\sketchWidth \times \sketchHeight$ buckets each storing $\bigO(\kllParam)$ items, and considering that reinserting each item requires finding the target bucket ($\bigO(\log \sketchWidth)$) and inserting it in $\bigO(1)$ steps, this operation has a total cost of $\bigO( \sketchWidth \sketchHeight \kllParam \log \sketchWidth)$ steps.

Note that if partitioning support is not required, it is possible to forego calculating \partition{} in \hyperref[fn:rsk:hash]{\rskHashFn} (skipping \autoref{line:rsk:hash:fp}) and directly hash \dataKey{} on \autoref{line:rsk:hash:pairwise} instead.
The cost added by fingerprinting is nonetheless small, as evaluated in a dedicated micro-benchmark in \autoref{sec:eval:sensitivity}.

\hypertarget{box:practical-implementation}{}
\tcolorbox[
paperbox,
float=t,
title=Practical Implementation of Partition-Aware Hashing
]
Operating in $\mathbb{GF}(2^W)$ can be expensive for arbitrary $W$, as it requires polynomial multiplication and modular reductions.
We identify an efficient alternative, leveraging the native 2's complement integer arithmetic of modern processor architectures (e.g., x86).
Using the native machine word size (commonly 64 bits) for $W$ allows us to treat the fingerprint \partition{} and hash values \hashPlacement{} as standard machine words;
on $W$-bit registers, multiplication discards overflow bits, which is equivalent to performing $\bmod\ 2^W$, and we can apply the linear transformation $\hashPlacement = \hashParamA{i} \cdot \partition + \hashParamB{i}$, with $\hashParamA{i}$ constrained to be odd, without an explicit $\bmod\ p$ operation.
\autoref{fig:rsk:reversible-hashing} illustrates this mechanism.
For a uniform input, this preserves uniformity and guarantees reversibility.
Regarding uniformity, Fact 3.4 from Thorup~\cite{thorupHighSpeedHashing2020} states that for any modulus $m$ and multiplier $a$ coprime to $m$, the linear map $x$ to $ax + b \pmod m$ preserves the uniform distribution of the input.
Because \partition{} is uniformly distributed, and $\hashParamA{i}$ is odd (coprime to $2^W$), the resulting hash values are uniform over the ring.
Regarding reversibility, also because $\hashParamA{i}$ is coprime to $2^W$, a multiplicative inverse $\hashParamA{i}^{-1}$ is guaranteed to exist.
This allows us to recover \partition{} from a stored hash value \hashPlacement{} via the operation $\partition = (\hashPlacement - \hashParamB{i}) \cdot \hashParamA{i}^{-1} \pmod{2^W}$.
\endtcolorbox

\section{\algoname{} Analysis}
\label{sec:resketch-analysis}
In this section, we analyze \algoname{}'s frequency estimation approximation bounds, first for a static single sketch (\autoref{sec:static-resketch}), and then extend to dynamic and distributed sketches that can be resized, merged, and partitioned (\autoref{sec:dynamic-resketch}).
For the latter, we introduce an \emph{instance provenance} graph to track expected accumulated error and derive our main theorem (\autoref{thm:dynamic-resketch}),
bounding the error for any sketch instance produced by an arbitrary sequence of operations.
This bound can be used at runtime to verify the error against a target $\varepsilon\streamLength$ or to compute the new effective error after changes.

\subsection{Static Single \algoname{} Bound}
\label{sec:static-resketch}
We first analyze the expected collision load in \algoname{}'s consistent hashing scheme.
For a queried item \dataKey{}, let $\bucketCountSimple{i}{\dataKey{}}$ denote the load from items other than \dataKey{} in the row-$i$ bucket to which \dataKey{} is hashed.

\begin{lemma}[Expected Collision Load]
\label{lem:expected-bucket-load}
For a static $\sketchInst{}(\sketchWidth{}, \sketchHeight{})$ processing a stream of length \streamLength{}, given any arbitrary item \dataKey{}, its expected collision load in row-$i$ bucket satisfies $\mathbb{E}[\bucketCountSimple{i}{\dataKey{}}]\!=\!\frac{2(\streamLength-\frequency{\dataKey{}})}{\sketchWidth+1}\!\le\!\frac{2\streamLength}{\sketchWidth}$.
\end{lemma}

\begin{proof}
Placing \sketchWidth{} random bucket boundaries and \dataKey{}'s hash on the ring partitions it into $\sketchWidth+1$ intervals, each with expected length $\frac{1}{\sketchWidth+1}$ by uniformity.
The bucket containing \dataKey{} consists of the interval between the boundary preceding \dataKey{}'s hash and the one succeeding it and hence has expected length $\frac{2}{\sketchWidth+1}$.
Each of the $\streamLength-\frequency{\dataKey{}}$ updates of other items falls in this interval with that probability, which yields the stated expectation. The inequality follows from $\frequency{\dataKey{}} \ge 0$.
\end{proof}

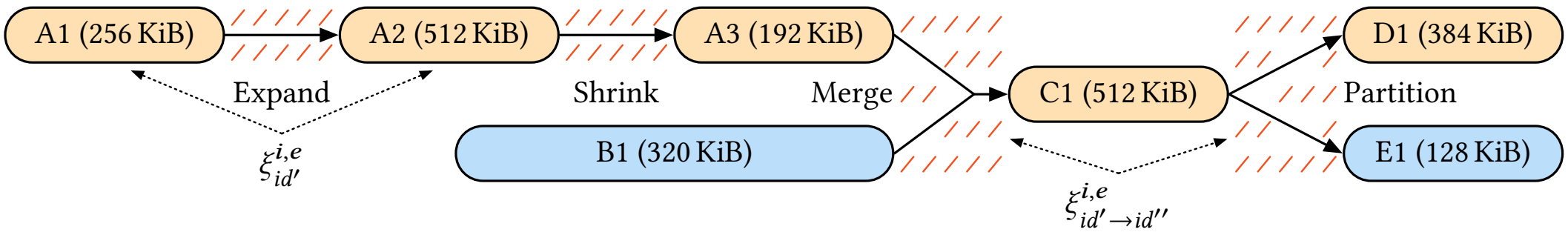
\begin{figure}[t]
  \centering
\begingroup

\newcommand{\figdagradius}{6.88pt}

\begin{tikzpicture}[
  fig base,
  x=\figdagunit,
  y=\figdagunit,
  dag pill/.style={
    draw,
    fill=figOrangeFill,
    rounded corners=\figdagradius,
    minimum width=25\figdagunit
  },
  dag dotted/.style={
    fig dotted,
    -{Triangle[length=3.4pt, width=2.4pt]}
  },
  dag label/.style={
    anchor=base,
    inner sep=0pt
  },
  node distance=7\figdagunit and 13\figdagunit,
]
  \node[dag pill] (A1) {A1 (\qty{256}{\kib})};
  \node[dag pill, right=of A1] (A2) {A2 (\qty{512}{\kib})};
  \node[dag pill, right=of A2] (A3) {A3 (\qty{192}{\kib})};
  \node[dag pill, fill=figBlueFill,
        below=of A3.south east, anchor=north east,
        minimum width=50\figdagunit]
    (B1) {B1 (\qty{320}{\kib})};

  \coordinate (mergeLeft) at ($(A3.east)!0.5!(B1.east)$);

  \node[dag pill, right=of mergeLeft]
    (C1) {C1 (\qty{512}{\kib})};
  \node[dag pill, right=of C1]
    (D1) at (C1.east |- A3.center) {D1 (\qty{384}{\kib})};
  \node[dag pill, fill=figBlueFill, below=of D1]
    (E1) {E1 (\qty{128}{\kib})};

  \coordinate (expand) at ($(A1.east)!0.5!(A2.west)$);
  \coordinate (shrink) at ($(A2.east)!0.5!(A3.west)$);
  \coordinate (merge) at ($(mergeLeft)!0.5!(C1.west)$);
  \coordinate (partition) at ($(C1.east)!0.5!(D1.west |- C1.east)$);

  \foreach \op in {expand,shrink} {
    \foreach \dx in {-5,-2.5,0,2.5,5} {
      \foreach \dy in {-2,2} {
        \dagHatch{\op}{\dx}{\dy}
      }
    }
  }

  \foreach \dy/\xs in {
     8/{-5,-2.5,0,2.5,5},
     4/{0,2.5,5},
     0/{-5,-2.5},
    -4/{0,2.5,5},
    -8/{-5,-2.5,0,2.5,5}%
  } {
    \foreach \dx in \xs {
      \dagHatch{merge}{\dx}{\dy}
    }
  }

  \foreach \dy/\xs in {
     8/{-5,-2.5,0,2.5,5},
     4/{-5,-2.5,5},
     0/{0,2.5,5},
    -4/{-5,-2.5,5},
    -8/{-5,-2.5,0,2.5,5}%
  } {
    \foreach \dx in \xs {
      \dagHatch{partition}{\dx}{\dy}
    }
  }

  \draw[fig arrow] (A1.east) -- (A2.west);
  \draw[fig arrow] (A2.east) -- (A3.west);
  \coordinate (mergeJoin) at ($(mergeLeft)!0.7!(C1.west)$);
  \draw (A3.east) -- (mergeJoin);
  \draw (B1.east) -- (mergeJoin);
  \draw[fig arrow] (mergeJoin) -- (C1.west);
  \draw[fig arrow] (C1.east) -- (D1.west);
  \draw[fig arrow] (C1.east) -- (E1.west);

  \node[dag label] at (expand |- C1.base) {\rskExpand};
  \node[dag label] at (shrink |- C1.base) {\rskShrink};
  \node[dag label, anchor=base east] at (A3.east |- C1.base) {Merge};
  \node[dag label, anchor=base west] at (D1.west |- C1.base) {\rskPartition};

  \coordinate (instanceErrorRef) at ($(expand |- B1.north)-(0,1)$);

  \draw[dag dotted, shorten >=2\figdagunit] (instanceErrorRef) -- (A1.south);
  \draw[dag dotted, shorten >=2\figdagunit] (instanceErrorRef) -- (A2.south);

  \node[below=\figdagunit of instanceErrorRef, inner sep=0pt]
    {$\deltaErrorRef{i}{\dataKey{}}{id'}$};

  \coordinate (opErrorRef) at ($(C1.center |- B1.south)+(0,1)$);

  \draw[dag dotted, shorten >=7\figdagunit] (opErrorRef) -- ($(merge)-(0,3)$);
  \draw[dag dotted, shorten >=7\figdagunit] (opErrorRef) -- ($(partition)-(0,3)$);

  \node[below=\figdagunit of opErrorRef, inner sep=0pt]
    {$\deltaErrorRefOp{i}{\dataKey{}}{\mathit{id}'}{\mathit{id}''}$};
\end{tikzpicture}

\endgroup
  \caption{Instance provenance DAG modeling the \protect\hyperlink{box:motivating}{distributed network monitoring use case} and error tracking across operations. Each node (colored by worker) represents a sketch instance, its size, and the substream of new input items it processes (error reference $\deltaErrorRef{i}{\dataKey{}}{id'}$); solid edges across hatched regions mark structure-defining operations ($\deltaErrorRefOp{i}{\dataKey{}}{\mathit{id}'}{\mathit{id}''}$). Error accumulates along provenance paths to \sketchInst{id} (e.g., $\sketchInst{C1}$ inherits from $\sketchInst{A1}{\rightarrow}\sketchInst{A2}{\rightarrow}\sketchInst{A3}$ and $\sketchInst{B1}$). The DAG is also used for evaluating a proof-of-concept data pipeline.
  }
  \label{fig:rsk:dag}
  \Description{Instance provenance DAG}
\end{figure}

\begin{lemma}[KLL Frequency Estimation]
\label{lem:kll-frequency-error}
Consider a KLL (with parameter \kllParam{}, resulting in a rank estimate with additive error $\leq \kllEps\streamLength$ and failure probability $\leq \kllDelta$)
over \streamLength{} items,
and let \frequency{\dataKey{}} be the true frequency of an item \dataKey{}.
Let \quantileRankInclusive{\dataKey{}} and \quantileRankExclusive{\dataKey{}} estimate the numbers of input items at or below \dataKey{} and strictly below \dataKey{}, respectively.
Then (i) the frequency estimate $\frequencyEst{\dataKey{}}=\quantileRankInclusive{\dataKey{}}-\quantileRankExclusive{\dataKey{}}$ differs from the true frequency \frequency{\dataKey{}} by at most $2\kllEps\streamLength$ with probability at least $1-2\kllDelta$; and (ii) this estimate can be computed directly by summing the weights of all sampled items equal to \dataKey{}.
\end{lemma}

\begin{proof}
(i) Let $\xi_{\leq}$ and $\xi_{<}$ be the errors of the two rank estimates.
When both satisfy their bounds: $\big|\frequencyEst{\dataKey{}}-\frequency{\dataKey{}}\big|=|\xi_{\leq}-\xi_{<}|\leq|\xi_{\leq}|+|\xi_{<}|\leq2\kllEps\streamLength$.
Each error exceeds $\kllEps\streamLength$ with probability  $\leq\kllDelta$, so $\Pr[\text{either rank bound fails}]\le \kllDelta{+}\kllDelta=2\kllDelta$.
Thus, the frequency bound holds with probability at least $1-2\kllDelta$.
(ii) The inclusive and exclusive rank estimates contain the same sampled items below \dataKey{}, which cancel in their difference.
What remains are the samples equal to \dataKey{}.
\hyperref[fn:kll:estimate-frequency]{\kllEstimateFrequencyFn} (\autoref{alg:kll:extended}) computes the difference directly by summing their weights.
\end{proof}

\begin{lemma}[Median Amplification]
\label{lem:median-amplification}
Let $\frequencyEstId{1}{\dataKey{}}, \dots, \frequencyEstId{\sketchHeight}{\dataKey{}}$ be independent estimators of $\frequency{\dataKey{}}$.
If each satisfies $\big|\frequencyEstId{i}{\dataKey{}} - \frequency{\dataKey{}}\big| \le \eta$
with probability at least $1 - p$ for some $p < 1/2$, then their median satisfies the same bound with probability $\geq 1 - \delta$, provided $\sketchHeight = \bigO(\log(1/\delta))$.
\end{lemma}

The claim follows directly from the Chernoff bound.

\begin{theorem}[Static \algoname{} Approximation Bound]
\label{thm:static-resketch}
For a static $\sketchInst{}(\sketchWidth{}, \sketchHeight{})$ processing a stream of length \streamLength{},
the estimate satisfies $\big|\frequencyEst{\dataKey{}} - \frequency{\dataKey{}}\big| \le \varepsilon \streamLength$ with probability $\ge 1 - \delta$ using space $\bigO\left(\frac{1}{\varepsilon}\log\frac{1}{\delta}\right)$.
\end{theorem}

\begin{proof}
The row-$i$ estimate fails to be within the bound if either (1) the KLL's estimation ``fails'' (prob.~$\le 2\kllDelta$ by \autoref{lem:kll-frequency-error}),
or (2) the KLL total load is too high, exceeding the targeted bound, i.e.,
$2\kllEps \cdot (\frequency{\dataKey{}} + \bucketCountSimple{i}{\dataKey{}}) > \varepsilon \streamLength$ (the factor 2 follows from \autoref{lem:kll-frequency-error}).
Set $\kllEps \le \varepsilon/2$.
Since the queried bucket contains at most $\streamLength$ updates, i.e., $\frequency{\dataKey{}} + \bucketCountSimple{i}{\dataKey{}} \le \streamLength$, $2\kllEps \cdot (\frequency{\dataKey{}} + \bucketCountSimple{i}{\dataKey{}}) \le 2\kllEps\streamLength \le \varepsilon\streamLength$.
Thus, event (2) cannot occur, so $P_{\text{row\_fail}} \le \Pr[\text{(1)}] \le 2\kllDelta$.
The final estimator takes the median of \sketchHeight{} independent row estimates.
To apply \autoref{lem:median-amplification},
set $\kllDelta = 1/6$ for event (1), giving $P_{\text{row\_fail}} \le 1/3$.
By \autoref{lem:median-amplification} with $\sketchHeight = \bigO\big(\!\log(1/\delta)\big)$, the median fails with probability $\le \delta$.

Each bucket stores a KLL of size $\bigO(\kllParam)$.
Since $\kllParam = \bigO\big(1/\kllEps\big)$ for fixed $\kllDelta$, choosing $\kllEps = \varepsilon/2$ and a constant width $\sketchWidth \ge 1$ gives:
$\text{Space} = \sketchHeight\!\cdot\!\sketchWidth\!\cdot\!\kllParam = \bigO\big(\!\log\frac{1}{\delta}\big)\!\cdot\!{\bigO(1)}\!\cdot\!\bigO\big(\frac{1}{\varepsilon}\big)= \bigO\big(\frac{1}{\varepsilon}\log\frac{1}{\delta}\big)$.
\end{proof}

\subsection{Dynamic Distributed \algoname{} Bound}
\label{sec:dynamic-resketch}%
We now extend the static single-sketch bound to a sketch after an arbitrary sequence of operations in a dynamic (distributed or parallel) system, which involves not only data manipulation operations, but also structure-defining operations.

To account for the substream processed before and after each structure-defining operation, we formalize the term \emph{sketch instance}, which could previously be interpreted as an individual sketch for its entire lifetime.
Here, we treat the sketch before and after each structure-defining operation as separate instances, even when resizing can modify the existing sketch rather than creating a new one.
This simplifies the notation and makes it easier to reason about what happens at each step, as clarified below.

\begin{definition}[Sketch Instance]
\label{def:sketch-instance}
A \emph{sketch instance} $\sketchInst{id}(\sketchWidth_{\mathit{id}}, \sketchHeight)$, uniquely identified by $\mathit{id}$, represents a sketch from its creation or a structure-defining operation until the next such operation involving it.
Its logical stream \streamId{id} is the conceptual multiset of all input items it summarizes,
with \streamWeightId{id} items in total (see the explanation below).
The new input received forms a substream of \streamId{id} containing \deltaStreamWeight{id} items.
\end{definition}

Elaborating on the definition, an instance's logical stream combines the new input it receives with any items inherited from its predecessor(s): none upon creation, all items from its predecessor under \rskResize{}, the multiset union of its predecessors' items under \rskMerge{}, or only the predecessor items in its assigned subset of \universe{} under \rskPartition{}.
To see how these dependencies develop across operations,
considering the example in \autoref{fig:rsk:dag}, each instance and its substream of new input are represented by one node.
In this example,  \rskMerge{} produces \sketchInst{C1}, whose logical stream initially contains all items from \streamId{A3} and \streamId{B1}.
After \sketchInst{C1} receives \deltaStreamWeight{C1} new input items through \hyperref[fn:rsk:update]{\rskUpdateFn}, its logical stream \streamId{C1} has $\streamWeightId{C1} = \streamWeightId{A3} + \streamWeightId{B1} + \deltaStreamWeight{C1}$ items.
The approximation bound for \sketchInst{C1} now must also consider its new input, as well as the earlier input and structure-defining operations leading to \sketchInst{C1}.
We represent this history through an \emph{instance provenance DAG} (also illustrated in \autoref{fig:rsk:dag}) as follows:

\begin{definition}[Instance Provenance DAG]
\label{def:lineage-dag}
Given an execution involving data manipulation and structure-defining operations over sketch instances, its \emph{instance provenance DAG}
is a directed acyclic graph whose nodes are the sketch instances created during the execution.
An edge $\mathit{id}' {\to} \mathit{id}''$ represents a structure-defining operation from an input instance \sketchInst{id'} to a resulting instance \sketchInst{id''}.
For an instance \sketchInst{id}, \processingPeriods{id} and \structureOps{id} denote, respectively, the sets of instance identifiers and edges on all paths from source nodes
to \sketchInst{id}.
\end{definition}

Together, \processingPeriods{id} and \structureOps{id} specify the history
of input processing and structure-defining operations for \sketchInst{id}.
To derive bounds, we calculate the contributions from the input processing and from each structure-defining operation.
We formalize these contributions by evaluating their effect on the collision load.
From this point, one can also see structural similarity between the current dynamic distributed bound and the proven static single-sketch bound.

For an analyzed \sketchInst{id}, we write $\bucketCount{i}{\dataKey{}}{id}$ for the collision load of \dataKey{} in its bucket in row $i$.
In the static single-sketch-instance case, an item is always mapped to the same bucket in each row, and its collision load $\bucketCountSimple{i}{\dataKey{}}$ increases monotonically.
However, structure-defining operations can move items between buckets; therefore, the collision load of the bucket containing \dataKey{} may increase or decrease.

A change in collision load does not directly capture the change in approximation error.
For example, in KLL, approximation error is introduced during compaction, as described in \autoref{sec:preliminaries} and~\cite{karninOptimalQuantileApproximation2016}.
Redistribution does not undo earlier KLL compactions, so their error contributions remain even if collision load decreases.
The following lemma shows that \hyperref[fn:kll:rebuild]{\kllRebuildFn} preserves the effect of prior compactions without introducing additional approximation error for frequency estimation:

\begin{lemma}[KLL Preservation]
\label{lem:kll-preservation}
For any interval $(\!\mathit{start}, \mathit{end}]$,
\kllRebuildFn produces a valid KLL sketch, and no additional frequency estimation error is introduced.
\end{lemma}

\kllRebuildFn scans the existing compactors and copies sampled hash values in $(\mathit{start}, \mathit{end}]$
to the same compactor level, preserving \kllParam{} and the weights.
It performs no sampling or compaction; hence, no additional KLL approximation error is introduced.

Because prior compaction error persists even when collision load decreases, the collision load alone cannot bound the frequency approximation error
as in \autoref{thm:static-resketch}.
Instead, we track the nonnegative increase in collision load that can trigger new compactions using an \emph{error reference variable}, defined as follows:

\begin{definition}[Error Reference Variable]
\label{def:error-reference}
For item \dataKey{} in row $i$ at \sketchInst{id}, let \deltaErrorRef{i}{\dataKey{}}{id} denote the \emph{incremental error reference for data processing}, defined as the collision load from the substream of input to \sketchInst{id}.
For an edge $\mathit{id} \to \mathit{id}'$ representing a structure-defining operation,
\deltaErrorRefOp{i}{\dataKey{}}{\mathit{id}}{\mathit{id}'} denotes the additional collision load added.
The \emph{cumulative error reference} at \sketchInst{id}, denoted \errorRefTotal{i}{\dataKey{}}{id}, sums these incremental references along the provenance paths from source nodes to \sketchInst{id}:
\[
\errorRefTotal{i}{\dataKey{}}{id} = \sum_{\mathit{id}' \in \processingPeriods{id}} \deltaErrorRef{i}{\dataKey{}}{id'}+ \sum_{\mathit{id}' \to \mathit{id}'' \in \structureOps{id}} \deltaErrorRefOp{i}{\dataKey{}}{\mathit{id}'}{\mathit{id}''}
\]
\end{definition}

To bound $\errorRefTotal{i}{\dataKey{}}{id}$, the following lemma bounds the expected incremental error references for each contributing operation, fulfilling Defs.~\ref{def:resizability}, \ref{def:enhanced-mergeability}, and~\ref{def:partitionability} (proofs in \proofsref{}).

\begin{lemma}[Operation Error References]
\label{lem:error-reference-operations}
\mbox{}
\begin{lemmaenum}
\item Data processing: Processing \deltaStreamWeight{id} items at $\sketchInst{id}(\sketchWidth_{\mathit{id}}, \sketchHeight)$ yields
$\expectedValue{\deltaErrorRef{i}{\dataKey{}}{id}}\!\le\!\frac{2\,\deltaStreamWeight{id}}{\sketchWidth_{\mathit{id}}+1}$.

\item Expand: Resizing $\sketchInst{id}(\sketchWidth, \sketchHeight)$ to $\sketchInst{id'}(\sketchWidthNew\!>\!\sketchWidth, \sketchHeight)$ yields
$\deltaErrorRefOp{i}{\dataKey{}}{\mathit{id}}{\mathit{id}'}\!=\!0.$

\item Shrink: Resizing $\sketchInst{id}(\sketchWidth, \sketchHeight)$ to $\sketchInst{id'}(\sketchWidthNew{<}\sketchWidth, \sketchHeight)$ after processing $\streamWeightId{id}$ total items yields
$\expectedValue{\deltaErrorRefOp{i}{\dataKey{}}{\mathit{id}}{\mathit{id}'}} \le \frac{2\streamWeightId{id}}{\sketchWidthNew+1} - \frac{2\streamWeightId{id}}{\sketchWidth+1}.$

\item Enhanced merge: Merging $\sketchInst{1}(\sketchWidth_{1}, \sketchHeight)$ and $\sketchInst{2}(\sketchWidth_{2}, \sketchHeight)$ into $\sketchInst{id'}(\sketchWidth_{1}{+}\sketchWidth_{2}, \sketchHeight)$ yields \newline
$\expectedValue{\deltaErrorRefOp{i}{\dataKey{}}{(\mathit{id}_{1}, \mathit{id}_{2})}{\mathit{id}'}}\!=\!0.$

\item Partition: Partitioning $\sketchInst{id}(\sketchWidth, \sketchHeight)$ into $\sketchInst{1}(\sketchWidth_{1},\allowbreak \sketchHeight)$ and $\sketchInst{2}(\sketchWidth_2, \sketchHeight)$ with $\sketchWidth_{1} + \sketchWidth_{2} = \sketchWidth$ yields
$\expectedValue{\deltaErrorRefOp{i}{\dataKey{}}{\mathit{id}}{(\mathit{id}_1, \mathit{id}_2)}} = 0.$
\end{lemmaenum}
\end{lemma}

Substituting these bounds into \autoref{def:error-reference} gives $\expectedValue{\errorRefTotal{i}{\dataKey{}}{id}}$.
This yields our main bound:

\begin{theorem}[Dynamic
\algoname{} Approximation Bound]
\label{thm:dynamic-resketch}
For $\sketchInst{id}(\sketchWidth, \sketchHeight)$ summarizing a total stream length $\streamWeightId{id}$,
the frequency estimate satisfies $\big|\frequencyEst{\dataKey{}} - \frequency{\dataKey{}}\big| \le \varepsilon \streamWeightId{id}$ with probability $\ge 1-\delta$, provided $\kllEps \le \varepsilon/4$,
$\kllDelta \le 1/6$, $\sketchHeight = \bigO(\log(1/\delta))$, and:
\[
\sum_{\mathit{id}' \in \processingPeriods{id}} \frac{\deltaStreamWeight{id'}}{\sketchWidth_{\mathit{id}'}+1} + \sum_{\substack{(\mathit{id}' \to \mathit{id}'') \in \structureOps{id} \\ \text{is \rskShrink}}} \streamWeightId{id'} \left(\frac{1}{\sketchWidth_{\mathit{id}''}+1} - \frac{1}{\sketchWidth_{\mathit{id}'}+1}\right) \le \frac{\varepsilon \streamWeightId{id}}{96\kllEps}
\]
\end{theorem}

The proof in \proofsref{} applies Markov's inequality to  $\expectedValue{\errorRefTotal{i}{\dataKey{}}{id}}$, combines the result with \autoref{lem:kll-frequency-error} to bound each row's failure probability, and uses \autoref{lem:median-amplification} to establish the result.

The values used in \autoref{thm:dynamic-resketch} can be tracked via auxiliary variables (e.g., \texttt{total\_count} in \autoref{alg:kll:extended}, line~\ref{line:kll:filter:total-count}), allowing the users to estimate the approximation error at runtime against a target $\varepsilon\streamWeightId{id}$ or to compute the new effective error after changes.

\newcommand{\overviewgoal}{%
  \spaceskip=2pt plus 1pt minus 0.65pt\relax\hangindent=5pt\makebox[5pt][l]{\textbullet}%
}
\newcommand{\overviewexperiment}[3]{%
  \textbf{#1}~(\autoref{#2})\par%
}
\begin{evaloverviewfloat}
\footnotesize\captionsetup{skip=2pt}
\caption{Empirical study overview.
Free parameters appear as lists of tested values; controlled ones are fixed at the value given.}
\label{tab:eval:overview}
\setlength{\tabcolsep}{3pt}
\renewcommand{\arraystretch}{1.12}
\setstretch{1.0}%
\setlength{\normallineskiplimit}{0pt}%
\setlength{\normallineskip}{0.4pt}%
\setlength{\aboverulesep}{0pt}%
\setlength{\belowrulesep}{0pt}%
\begin{tabularx}{\linewidth}{E}
\toprule
\rule[-3.6pt]{0pt}{11.4pt}\textbf{Experiment and goals} & \textbf{Setup} \\
\midrule

\rowcolor{gray!10}
\overviewexperiment{Sensitivity}{sec:eval:sensitivity}{{6}{*}[2.5pt]}
\overviewgoal Demonstrate alignment with analytical bounds (\autoref{sec:resketch-analysis}).\par
\overviewgoal Select parameters \sketchHeight{} and \kllParam{} for subsequent experiments.\par
\overviewgoal Provide a micro-benchmark of intra-operation costs.
& %
\textbf{Metrics}: Accuracy, throughput.
\textbf{Parameters}:
Memory budget $\sketchMemory{} = \qty{512}{\kib}$,
Rows $\sketchHeight{} = [3, 4, 5, 6, 7, 8]$,
KLL parameter $\kllParam{} = [10, 30, 50, 70, 90]$.
\textbf{Datasets}: Zipf 0.5, CAIDA, IMC, Zipf 1.5.
\textbf{Method}:
For each combination of \sketchHeight{} and \kllParam{}, set \sketchWidth{} to satisfy \sketchMemory{}, and measure update throughput while building a \algoname{} over the complete dataset.
Then query each item; record accuracy and query throughput.
For the selected configuration ($\sketchHeight\!=\!4, \kllParam\!=\!10$), profile per-row \rskUpdate{} and \rskEstimate{} to provide a micro-benchmark of intra-operation costs (partition/placement hashing, ring lookup, counter update, and KLL update/compaction/estimation).\rule[-4.2pt]{0pt}{0pt}
\\\addlinespace[3pt]

\overviewexperiment{\rskResize{}}{sec:eval:resize}{{10}{*}[2pt]}
\overviewgoal Compare accuracy with theoretical analysis (RQ4).\par
\overviewgoal Evaluate performance through repeated resizing, comparison with baselines (RQ1, RQ4).
& %
\textbf{Metrics}: Accuracy, throughput.
\textbf{Parameters}: $\sketchHeight\!=\!4$, $\kllParam\!=\!10$,
Initial memory budget $\sketchMemory_{0}\!=\!\qty{64}{\kib}$.
\rskExpand{}: Target memory $\sketchMemory_{1}\!=\!\qty{864}{\kib}$, memory increment $\sketchMemory{}_{\Delta}\!=\!\qty{32}{\kib}$, stream length $\streamLength{}_{\text{Expand}}\!=\!\qty{20}{M}$ items.
\rskShrink{}: Target memory $\sketchMemory_{2}\!=\!\qty{16}{\kib}$, stream length $\streamLength{}_{\text{Shrink}}\!=\!\qty{6}{M}$ items.
\textbf{Baselines}: DCMS$^{a,b}$, GS$^{c}$, ES, CM-SKTC$^{d}$, fixed-\kllParam{} KLL$^{a}$.
\textbf{Datasets}: CAIDA, IMC.
\textbf{Method}:
For each sketch, create two instances at $\sketchMemory{}_{0}$ memory: one fixed and one resizable.
The experiment proceeds in two phases:
\begin{enumerate*}
    \item \emph{\rskExpand{}}: In each round, process the next \qty{800}{k} items with each sketch and record throughput, measure accuracy, then increase the budget \sketchMemory{} by $\sketchMemory_{\Delta}$ and expand resizable sketches up to \sketchMemory{}.
    Repeat until $\sketchMemory\!=\!\sketchMemory_{1}$ (25 rounds; coincides with \qty{20}{M} processed items).
    \item \emph{\rskShrink{}}: Using sketches from (1), continue round-based updating but now decrease \sketchMemory{} by half each round until reaching $\sketchMemory\!=\!\sketchMemory_{2}$ (6 rounds total).
    In \emph{each round}: process a fraction $n$ of the input stream ($n\!\cdot\!\streamLength{}_{\text{Shrink}}$ items), where $n$ follows the same exponential decrease as \sketchMemory{},
    record metrics, then decrease \sketchMemory{} and shrink non-fixed sketches to fit.
\end{enumerate*}
\\\addlinespace[3pt]

\rowcolor{gray!10}
\overviewexperiment{Merge \& Partition}{sec:eval:merge+part}{{6}{*}[2.5pt]}
\overviewgoal Evaluate achieved accuracy after merge/partition (RQ2, RQ3, RQ4).\par
\overviewgoal Compare accuracy of merging/partitioning with different-sized inputs/outputs (RQ2, RQ3, RQ4).
& %
\looseness=-1\textbf{Metrics}: Accuracy.
\textbf{Parameters}: $\sketchHeight{}\!=\!4$, $\kllParam{}\!=\!10$,
Memory $\sketchMemory{}\!=\!\qty{512}{\kib}$,
\mbox{Ratio}~$= [1{:}9, 3{:}7, 5{:}5]$.
\textbf{Baselines}: ES$^{e}$.
\textbf{Datasets}: CAIDA.
\textbf{Method}: For each ratio A:B, split \sketchMemory{} and the dataset into parts A and B, and perform two experiments, shown in \autoref{fig:eval:merge-part-method}:
\begin{enumerate*}
    \item \emph{Merge} (\autoref{fig:eval:merge:dag}): process fraction A of the dataset using a sketch of size A; similar for B.
    Merge them into sketch C of size \sketchMemory{}, and compare accuracy relative to \emph{direct sketch} D of size \sketchMemory{} built from the complete dataset.
    \item \emph{\rskPartition{}} (\autoref{fig:eval:part:dag}): process the full dataset into sketch C at size \sketchMemory{}, then \rskPartition{} into sketches A' and B', selecting sizes of A' and B' (and hence the domain split point, \autoref{line:rsk:partition:split-point}) by the ratio.
    Compare the accuracy of A' and B' relative to the respective sketches A and B built directly at target sizes from corresponding dataset partitions.\rule[-4.2pt]{0pt}{0pt}
\end{enumerate*}
\\\addlinespace[3pt]

\overviewexperiment{Proof-of-Concept}{sec:eval:endtoend}{{11}{*}[2pt]}
\overviewgoal Demonstrate benefit of advanced capabilities of \algoname{} in a realistic distributed data analytics pipeline, relative to state-of-the-art techniques
(for the features and functionality provided by them$^{f}$).
& %
\looseness=-1\tolerance=2500\textbf{Metrics}: Throughput (\unit{\text{updates}\per\second}), accuracy, latency.
\textbf{Parameters}: $\sketchHeight{}\!=\!4$, $\kllParam{}\!=\!10$,
Execution DAG (\autoref{fig:rsk:dag}),
Node parameters (Memory budget \sketchMemory{}, stream length $\streamLength{}\!=\!\qty{2}{M}$ items), Networking configuration = [\emph{local}, \emph{distributed}, \emph{contention}] with one controller and two workers in a star topology in Mininet.
The \emph{local} and \emph{distributed} setups have worker--controller RTTs of \qty{0.1}{\milli\second} and \qty{20}{\milli\second}, with \qty{10}{\giga\bit\per\second} and \qty{1}{\giga\bit\per\second} links, respectively; \emph{contention} adds background UDP traffic to the \emph{distributed} setup that saturates \qty{80}{\percent} of the capacity on all links.
\textbf{Baselines}: DCMS$^{g}$, GS$^{g}$, CM-SKTC$^{g}$, ES$^{g}$.
\textbf{Datasets}: CAIDA.
\textbf{Method}: For each algorithm, execute the sample pipeline in \autoref{fig:rsk:dag}.
DAG nodes represent periods of processing input data under a fixed memory constraint, and edges represent the structure-defining operations.
Processing location (worker) in the system is indicated by the color of the node; a central controller facilitates coordination for operations (merge, partition) involving sketch instances of multiple workers.
Throughput and accuracy are recorded at each DAG node; latency is the elapsed time from the coordinator sending the first message to invoke an operation until its completion is signaled by an acknowledgment from the worker.\rule[-3.8pt]{0pt}{0pt}
\\
\bottomrule
\end{tabularx}
\\[\tablefootnotesep]
\footnotesize\setstretch{0.92}
\justifying
\looseness=-1\tolerance=3000\spaceskip=1.9pt plus 1pt minus 0.65pt\relax%
\noindent
$^a$Expand phase only (\autoref{tab:comparison}).
\enskip\smash{$^b$}Fixed DCMS = plain CMS.
\enskip$^c$Note that $\sketchMemory_{2}\!<\!\sketchMemory_{0}$, but GS cannot shrink below its initial size (\autoref{tab:comparison}) and stays at $\sketchMemory_{0}$ with memory advantage.
\enskip\smash{$^d$}Shrink phase only (\autoref{tab:comparison}).
\enskip$^e$Merge only, possibly requiring a subsequent resize due to lack of control over output size. Merging different-sized sketches requires resizing heavy and light parts to compatible dimensions first (\autoref{tab:comparison}, note $d$).
\enskip\smash{$^f$}All algorithms are given iso-memory budgets; strawman emulation that would require significantly more resources is not applicable.
\enskip$^g$Processing until reaching first non-supported operation (\autoref{tab:comparison}).
\end{evaloverviewfloat}

\section{Empirical Study}
\label{sec:eval}

Besides the mathematical analysis in the previous section, we present an extensive empirical study of performance properties and trade-offs to balance, and discuss costs and benefits of \algoname{} in three parts:
\begin{enumerate*}
    \item sensitivity analysis of \algoname{}'s parameters,
    \item benchmarks of the structure-defining operations, and
    \item a demonstration of the flexibility benefits enabled by \algoname{} for a \emph{realistic proof-of-concept distributed data analytics} scenario.
\end{enumerate*}
\autoref{tab:eval:overview} details the goals and design of each experiment.

\textit{Environment.}
Experiments are conducted on an Intel Xeon E5-2695 v4 CPU (\qty{2.1}{\giga\hertz}, \qty{32}{\kib}/\allowbreak\qty{256}{\kib}/\allowbreak\qty{45}{\mib} L1/L2/L3 caches).
\algoname{} and baselines are implemented in C++\footnote{Open-source, available at \url{\coderepo}~\cite{ngoReSketchArtifact2026}.}, compiled with GCC 16.2.1 \texttt{-O3} on openSUSE Tumbleweed 20261021, using Mininet~\cite{lantzNetworkLaptopRapid2010} for network emulation for the distributed experiment.
Results are averaged over \num{10} runs.

\textit{Hashing.}
We use 64-bit xxHash~\cite{colletXxHash2026} for partition hashing \hashPart{\dataKey{}} (\autoref{sec:rsk:overview}, \autoref{line:rsk:hash:fp}) due to its efficiency and other properties regarding collisions and random dispersion of hash values~\cite{xxhashcontributorsPerformanceComparisonBenchmarks2024}.

\textit{Metrics.}
Following the properties of interest, we define several metrics to evaluate:
\begin{enumerate*}
    \item \emph{Accuracy}, measured via \emph{Average Relative Error (ARE)}:
    the mean deviation between true and estimated frequencies across all items: $\frac{1}{|\dataStream{}|}\sum_{\dataKey{} \in \dataStream{}}\frac{|\frequency{\dataKey{}} - \frequencyEst{\dataKey{}}|}{\frequency{\dataKey{}}}$.
    ARE is reported for percentiles top-\qty{1}{\percent}, \qtyrange{1}{10}{\percent}, and \qtyrange{10}{100}{\percent} to show accuracy for heavy hitters and less frequent items independently.
    To compare the accuracy of two sketches A and B of the same type, the \emph{ARE ratio} of A and B is used, i.e., their relative accuracy.
    \item \emph{Throughput}: updates or queries processed per second.
    \item \emph{Latency}: the duration of structure-defining operations, both for a local (single-node) and a distributed setup, i.e., including communication latency.
\end{enumerate*}

\begin{figure*}[tbh]
    \centering
    \includegraphics{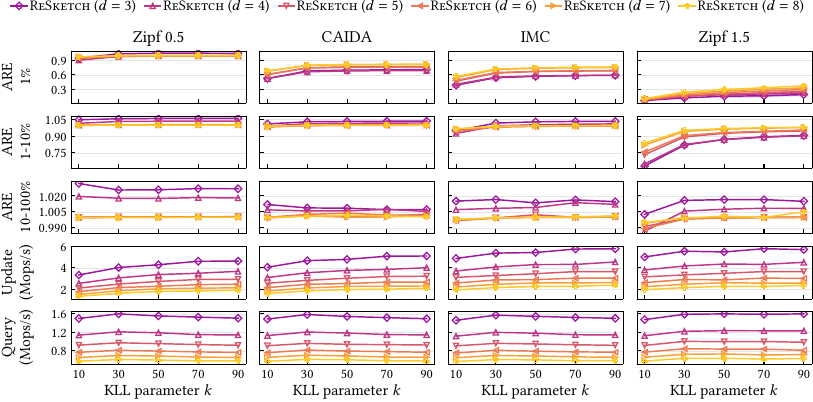}
    \caption{Sensitivity Analysis: Varying \kllParam{} and \sketchHeight{} for \algoname{} with $\sketchMemory{} = \qty{512}{\kib}$ for processing each dataset.}
    \Description{Sensitivity Analysis: Varying \kllParam{} and \sketchHeight{} for \algoname{} with $\sketchMemory{} = \qty{512}{\kib}$ for processing each dataset.}
    \label{fig:eval:sens}
\end{figure*}

\textit{Parameters \& Baselines.}
Experiments study \algoname{} performance with the sketches in \autoref{tab:comparison} at \emph{iso-memory}, ensuring a ``common denominator'' for comparable results.
\sketchMemory{} is kept equal by setting \sketchWidth{} while keeping \sketchHeight{} fixed (ensuring hash calculation work remains constant).
Experiments commonly use $\sketchMemory{} = \qty{512}{\kib}$, less than the amount needed by exact frequency counting for all datasets used.
The set of baselines varies between experiments according to the operations they support (\autoref{tab:eval:overview}).
While some of the methods that lack support for certain structure-defining operations might work around by using additional resources (e.g.,
replacing an \rskExpand{} by allocating a new sketch
and maintaining all prior sketches indefinitely for queries to iterate over and aggregate), permitting such strawman approaches to consume unbounded memory can violate constraints and also render results incomparable.
Hence, only comparable sketch configurations are evaluated and discussed.
In addition, we include static (fixed-size) configurations at $\sketchMemory_{0}$ to evaluate basic frequency-estimation accuracy and throughput without structure-defining operations.
KLL with our \hyperref[fn:kll:estimate-frequency]{\kllEstimateFrequencyFn} extension also becomes a frequency estimation sketch and is thus included as part of the evaluation.

\textit{Datasets.}
Data-dependent behavior is studied using several datasets:
real-world 5-tuples (source and destination IPs and ports, and protocol) from CAIDA Network Traces~\cite{caidaCAIDAUCSDAnonymized2018} (\qty{20}{M} packets, \qty{1}{M} uniques, Zipfian skew $z \approx 0.85$) and from data center traffic (IMC)~\cite{bensonNetworkTrafficCharacteristics2010} (\qty{17.3}{M} packets, \qty{557}{k} uniques, $z \approx 1.13$).
To investigate the broader skewness space, two synthetic datasets (\qty{20}{M} items each) with $z=0.5$ (\qty{1}{M} uniques) and $z=1.5$ (\qty{89}{k} uniques) are used.

\subsection{Sensitivity Analysis of \algoname{}}
\label{sec:eval:sensitivity}

Results for $\sketchMemory{}=\qty{512}{\kib}$ and all datasets are shown in \autoref{fig:eval:sens}.
Throughput increases with smaller \sketchHeight{} as the number of rows to read/update decreases.
At constant \sketchMemory{}, this implies larger \sketchWidth{}, thus decreasing the expected collision load per bucket and improving ARE, particularly for heavy items (top-\qty{1}{\percent}).
While large \kllParam{} incurs compactions less frequently (visible as marginally higher update throughput),
smaller \kllParam{} permits more buckets per row (larger \sketchWidth{} at iso-\sketchMemory{}), thereby reducing collision load in each bucket (\autoref{lem:expected-bucket-load}); $\kllParam=10$ achieves the highest accuracy for any dataset, particularly for frequent elements.
Data skew does not affect query throughput, though update throughput increases with skew as the smaller set of frequently accessed buckets enjoys better cache locality.
Similarly, higher skewness gives better accuracy, especially for heavy items.

\begin{figure}[tbh]
    \centering
    \includegraphics{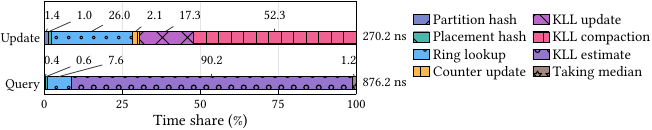}
    \caption{Micro-benchmark of intra-operations for \algoname{}'s \rskUpdate{} and \rskEstimate{} ($\sketchMemory\!=\!\qty{512}{\kib}$, $\sketchHeight\!=\!4$, $\kllParam\!=\!10$).}
    \label{fig:eval:profiling}
    \Description{Micro-benchmark of intra-operations and total latency for \algoname{}'s \rskUpdate{} and \rskEstimate{} ($\sketchMemory\!=\!\qty{512}{\kib}$, $\sketchHeight\!=\!4$, $\kllParam\!=\!10$).}
\end{figure}

To configure \algoname{} for subsequent experiments, we select $\kllParam{}=10$ to maximize \sketchWidth{} at \sketchMemory{}, while
to achieve similar throughput as configurations with larger \kllParam{}, we select $\sketchHeight{}=4$,
balancing throughput and accuracy (note that $\sketchHeight{}=3$ is less accurate due to median amplification operating on fewer estimators (\autoref{lem:median-amplification})).

\textit{Micro-Benchmark of Intra-Operation Costs.}
\autoref{fig:eval:profiling} breaks down update and query execution time for $\sketchMemory\!=\!\qty{512}{\kib}, \sketchHeight\!=\!4, \kllParam\!=\!10$.
During \rskUpdateFn, partition-aware hashing and counter updates are negligible (\qty{4.5}{\percent} combined); ring lookup (\hyperref[fn:rsk:find-bucket]{\rskFindBucketFn}, $\bigO(\log \sketchWidth)$ binary search) takes \qty{26}{\percent} of the time.
The dominant cost is
KLL maintenance at \qty{69.6}{\percent} (\qty{17.3}{\percent} update + \qty{52.3}{\percent} compaction).
This explains why larger \kllParam{} (fewer compactions) has higher update throughput in \autoref{fig:eval:sens}.
Similarly, query time is dominated by KLL frequency estimation (\qty{90.2}{\percent}), whereas ring lookup takes only \qty{7.6}{\percent}.

\begin{figure*}[tbh]
    \centering
    \includegraphics{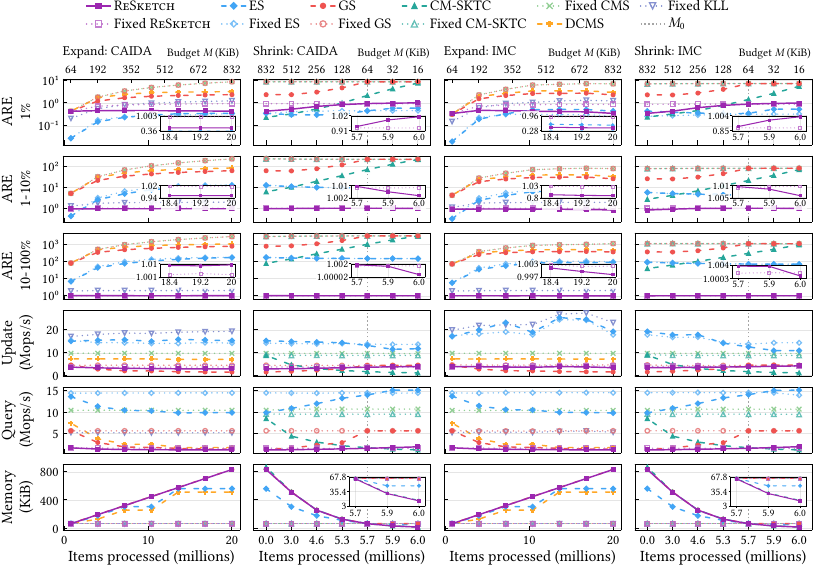}
    \caption{\rskResize{}: Performance subject to resizing operations.
    Comparison with baselines supporting them (even partially), and fixed-size baselines (labeled ``Fixed'') kept at $\sketchMemory_0 = \qty{64}{\kib}$.
    The left two columns show \rskExpand{} and \rskShrink{} on CAIDA data; the right two on IMC.
    Each row reports one metric.
    Magnified insets compare dynamic and fixed \algoname{} towards the end of each experiment.
    Current memory budget \sketchMemory{} is shown on the top x-axis; bottom plots show actual sketch sizes.
    \rskExpand{} results are plotted every 4th round, \rskShrink{} is plotted every round.%
    }
    \Description{\rskResize{}: Performance subject to resizing operations.
    Comparison with baselines supporting them (even partially), and fixed-size baselines (labeled ``Fixed'') kept at $\sketchMemory_0 = \qty{64}{\kib}$.
    The left two columns show \rskExpand{} and \rskShrink{} on CAIDA data; the right two on IMC.
    Each row reports one metric.
    Magnified insets compare dynamic and fixed \algoname{} towards the end of each experiment.
    Current memory budget \sketchMemory{} is shown on the top x-axis; bottom plots show actual sketch sizes.
    \rskExpand{} results are plotted every 4th round, \rskShrink{} is plotted every round.}
    \label{fig:eval:resize}
\end{figure*}

\subsection{Benchmarks}
\subsubsection{\rskResize{}} \label{sec:eval:resize}
\autoref{fig:eval:resize} shows performance results of resizing operations, alongside fixed-size configurations (``Fixed'' traces, at $\sketchMemory_{0}=\qty{64}{\kib}$).
\algoname{} exhibits high accuracy (ARE below or near \num{1} in all percentiles) regardless of size, fill level, or the number of performed resizing operations.
\algoname{}'s fine-grained resizability enables it to capitalize even on small changes in \sketchMemory{}.
In comparison, baselines either cannot expand and shrink (\autoref{tab:comparison}), or can do so but only at coarse granularity (ES, DCMS), while incurring unrecoverable decreases in throughput and/or accuracy.
Note that although ES initially achieves high accuracy for heavy items, as it is designed to do, this is not maintained when \streamLength{} grows, even when expanding the heavy part.
Other baselines consistently have \numrange{2}{3} orders of magnitude higher ARE, decaying over time, and with practically no improvement despite expanding.
The high accuracy of \algoname{} sees further improvement compared to its fixed-size counterpart when expanding to make use of additional memory, most notably for top-\qty{1}{\percent} heavy items;
the subsequent shrinks bring sketch size and ARE back to similar values as the fixed sketch.
This flexibility and accuracy come with a throughput trade-off, yet \algoname{} exhibits stable throughput performance around \qtyrange{3}{4}{\mops},
only varying when expanding/shrinking past the \qty{256}{\kib} L2 cache capacity.
While \algoname{} has lower throughput than the ES, DCMS, and standalone fixed-\kllParam{} KLL baselines---which is expected as these baselines do not offer support for all of the desired flexibility features or, in fixed-\kllParam{} KLL, just need to update a single KLL---\algoname{}'s update throughput exceeds GS (the only baseline with fine-grained resizability) after a few expansions.

\textit{Takeaways.} \algoname{}'s fine-grained resizability enables significant flexibility for use in pipelines and shows orders of magnitude higher accuracy than state-of-the-art works, demonstrating the benefits shown in the analysis of the design.
\algoname{} keeps stable throughput despite the extra bookkeeping for its additional functionality.

\subsubsection{Merge \& \rskPartition{}} \label{sec:eval:merge+part}
\begin{figure}[h]
    \centering
    \subcaptionbox{Merge\label{fig:eval:merge:dag}}{
\begin{tikzpicture}[eval picture]
  \node[eval box, fill=figEvalData] (dataA) {Data A};
  \node[eval box, fill=figEvalData, below=of dataA] (dataB) {Data B};
  \node[eval pill, fill=figOrangeFill, right=of dataA] (sketchA) {A};
  \node[eval pill, fill=figBlueFill, right=of dataB] (sketchB) {B};

  \coordinate (mergeLeft) at ($(sketchA.east)!0.5!(sketchB.east)$);

  \node[eval pill, fill=figGreenFill,
        minimum width=29\figevalunit, right=of mergeLeft]
    (sketchC) {C (\qty{512}{\kib})};

  \coordinate (merge) at ($(mergeLeft)!0.5!(sketchC.west)$);
  \coordinate (mergeJoin) at ($(mergeLeft)!0.6!(sketchC.west)$);

  \draw[fig arrow] (dataA.east) -- (sketchA.west);
  \draw[fig arrow] (dataB.east) -- (sketchB.west);
  \draw (sketchA.east) -- (mergeJoin);
  \draw (sketchB.east) -- (mergeJoin);
  \draw[fig arrow] (mergeJoin) -- (sketchC.west);

  \foreach \dy/\xs in {
    5/{-1.5,1,3.5},
    0/{-3},
    -5/{-1.5,1,3.5}%
  } {
    \foreach \dx in \xs {
      \dagHatch{merge}{\dx}{\dy}
    }
  }

  \coordinate (dividerLeft) at ($(dataB.south west)-(0,2)$);
  \coordinate (dividerRight) at (dividerLeft -| sketchC.east);

  \draw[eval div] (dividerLeft) -- (dividerRight);

  \node[eval box, fill=figEvalData, anchor=north west]
    (baselineDataA) at ($(dividerLeft)-(0,2)$) {Data A};
  \node[eval box, fill=figEvalData,
        right=-\pgflinewidth of baselineDataA]
    (baselineDataB) {Data B};
  \node[eval pill, fill=figYellowFill,
        minimum width=29\figevalunit, anchor=west]
    (baselineSketchD) at
    (baselineDataA.east -| sketchC.west) {D (\qty{512}{\kib})};

  \draw[fig arrow] (baselineDataB.east) -- (baselineSketchD.west);
\end{tikzpicture}}\hfill
    \subcaptionbox{\rskPartition{}\label{fig:eval:part:dag}}{
\begin{tikzpicture}[eval picture]
  \node[eval box, fill=figEvalData] (dataA) {Data A};
  \node[eval box, fill=figEvalData,
        right=-\pgflinewidth of dataA] (dataB) {Data B};
  \node[eval pill, fill=figGreenFill,
        minimum width=29\figevalunit, right=of dataB] (sketchC) {C (\qty{512}{\kib})};

  \coordinate[right=of sketchC] (partitionRight);
  \coordinate (partition) at ($(sketchC.east)!0.5!(partitionRight)$);

  \node[eval pill, fill=figEvalOrangeLight, anchor=south west] (sketchA')
    at ($(partitionRight)+(0,0.75)$) {A$'$};
  \node[eval pill, fill=figEvalBlueLight, below=of sketchA'] (sketchB') {B$'$};

  \draw[fig arrow] (dataB.east) -- (sketchC.west);
  \draw[fig arrow] (sketchC.east) -- (sketchA'.west);
  \draw[fig arrow] (sketchC.east) -- (sketchB'.west);

  \foreach \dy/\xs in {
    5/{-3.5,-1,1.5},
    0/{3},
    -5/{-3.5,-1,1.5}%
  } {
    \foreach \dx in \xs {
      \dagHatch{partition}{\dx}{\dy}
    }
  }

  \coordinate (dividerLeft) at ($(sketchB'.south west -| dataA.west)-(0,2)$);
  \coordinate (dividerRight) at (dividerLeft -| sketchB'.east);

  \draw[eval div] (dividerLeft) -- (dividerRight);

  \node[eval box, fill=figEvalData, anchor=north west]
    (baselineDataA) at ($(dividerLeft)-(0,2)$) {Data A};

  \node[eval pill, fill=figBlueFill, anchor=east]
    (baselineSketchB) at
    (baselineDataA.east -| sketchB'.east) {B};

  \node[eval box, fill=figEvalData,
        left=8\figevalunit of baselineSketchB]
    (baselineDataB) {Data B};

  \node[eval pill, fill=figOrangeFill,
        right=8\figevalunit of baselineDataA]
    (baselineSketchA) {A};

  \draw[fig arrow] (baselineDataA.east) -- (baselineSketchA.west);
  \draw[fig arrow] (baselineDataB.east) -- (baselineSketchB.west);
\end{tikzpicture}}
    \caption{Sketch instances for Merge \& \rskPartition{} experiments.}
    \label{fig:eval:merge-part-method}
    \Description{Sketch instances for Merge \& \rskPartition{} experiments.}
\end{figure}
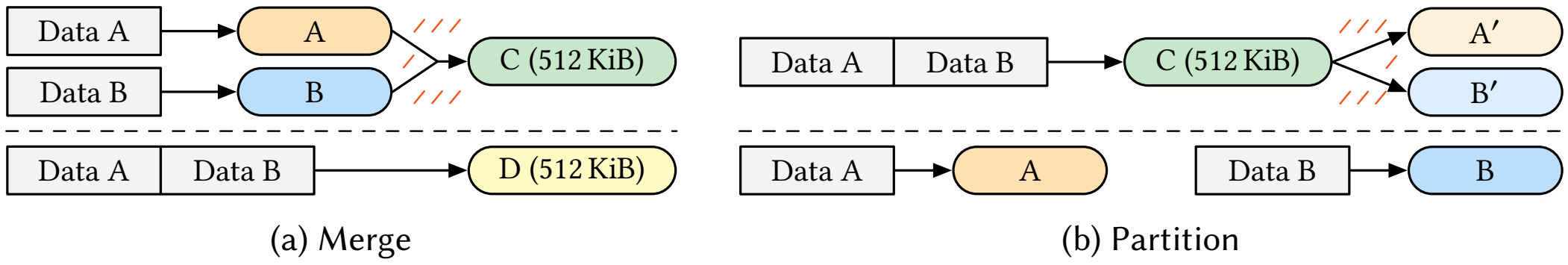

\begin{figure}[tbh]
    \centering
    \includegraphics{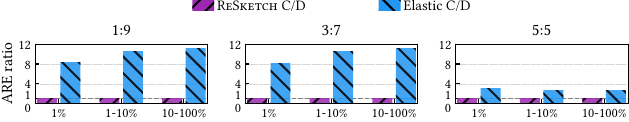}
    \caption{Merge: Comparing accuracy of merged sketch C with direct sketch D, as the ratio of their ARE for input size ratios $1{:}9$, $3{:}7$, and $5{:}5$.}
    \label{fig:eval:merge:caida:ratio}
    \Description{Merge: Comparing accuracy of merged sketch C with direct sketch D, as the ratio of their ARE for input size ratios $1{:}9$, $3{:}7$, and $5{:}5$.}

    \vspace{8pt}

    \includegraphics{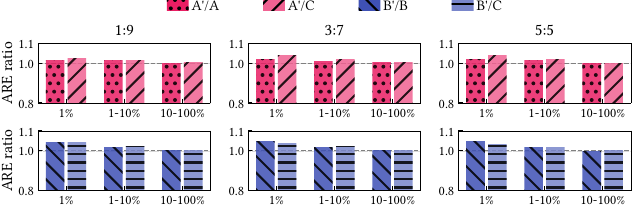}
    \caption{\rskPartition{}: Accuracy of partitioned \algoname{} instances relative to direct counterparts, as the ratio of their ARE for split ratios $1{:}9$, $3{:}7$, and $5{:}5$. No baseline supports such an operation.}
    \label{fig:eval:part:caida:ratio}
    \Description{\rskPartition{}: Accuracy of partitioned \algoname{} instances relative to direct counterparts, as the ratio of their ARE for split ratios $1{:}9$, $3{:}7$, and $5{:}5$. No baseline supports such an operation.}
\end{figure}

Using the sketch instances shown in \autoref{fig:eval:merge:dag} and the method outlined in \autoref{tab:eval:overview},
\autoref{fig:eval:merge:caida:ratio} shows the accuracy of \emph{merged} sketch C relative to \emph{direct} sketch D.
The resulting ARE ratios near 1 highlight that the merged and direct \algoname{} sketches have similar accuracy, regardless of the sizes of the merged instances.
In contrast, merging unevenly-sized ES instances is \numrange{8}{12}$\times$ inferior relative to D, and $3\times$ inferior for same-size merges.
Enhanced mergeability of \algoname{} maintains high accuracy across all percentile ranges and input ratios,
aligning with \autoref{lem:error-reference-operations}.

Similarly, \autoref{fig:eval:part:caida:ratio} shows \rskPartition{} accuracy (see \autoref{fig:eval:part:dag}).
Regardless of how the summary is partitioned, \algoname{} maintains high accuracy for both produced sketches, both in comparison to sketch C and the direct baselines A and B.
The relative change in ARE is at or near \num{1} in all cases, confirming that partitioning does not introduce additional inaccuracy, aligning with \autoref{lem:error-reference-operations}.

\begin{table}[t]
    \centering
    \footnotesize
    \setlength{\tabcolsep}{2.2pt}
    \renewcommand{\arraystretch}{0.88}
    \renewcommand{\tabularxcolumn}[1]{m{#1}}
    \caption{Distributed DAG performance (\autoref{fig:rsk:dag}).
    Rows for DAG nodes (A1, A2, etc.) report sketch size (\kib{}), ARE, and update throughput (\mops{}).
    DAG edges (A1 $\to$ A2, etc.) report operation latency (\unit{\milli\second}) in the \emph{local}, \emph{distributed}, and \emph{contention} setups.
    Dashes (--) denote unsupported or inapplicable entries.}
    \label{tab:eval:endtoend}

    \begin{tabularx}{\columnwidth}{
        >{\centering\arraybackslash}Q{m{0.125\columnwidth}}
        m{0.105\columnwidth}
        >{\hsize=.62\hsize\linewidth=\hsize\centering\arraybackslash}X
        >{\hsize=.98\hsize\linewidth=\hsize\centering\arraybackslash}X
        >{\hsize=1.00\hsize\linewidth=\hsize\centering\arraybackslash}X
        >{\hsize=1.15\hsize\linewidth=\hsize\centering\arraybackslash}X
        >{\hsize=1.25\hsize\linewidth=\hsize\centering\arraybackslash}X
    }
        \toprule
        \theadfont{Stage} & \theadfont{Metric} & \theadfont{DCMS} & \theadfont{GS} & \theadfont{CM-SKTC} & \theadfont{ES} & \theadfont{\algoname{}} \\
        \midrule
        \multirow[t]{3}{*}{A1}
          & Size & 256 & 256 & 256 & 256 & 255 \\
          & ARE & 13.505 & 13.456 & 13.553 & 1.835 & \textbf{0.982} \\
          & Throughput & 12.15 & 8.87 & 16.39 & 17.38 & 2.96 \\

        \addlinespace[1pt]
        \rowcolor{gray!10}
            Expand \mbox{A1 $\to$ A2}
            & Latency
            & --\rlap{$^a$}
            & $0.4\,/\,20.3\,/\,20.7$
            & --\rlap{$^b$}
            & $1.4\,/\,21.3\,/\,21.5$
            & $8.9\,/\,29.0\,/\,29.5$ \\

        \addlinespace[1pt]
        \multirow[t]{3}{*}{A2}
          & Size & 256\rlap{$^a$} & 512 & 256\rlap{$^b$} & 448\rlap{$^c$} & 511 \\
          & ARE & 31.368 & 25.951 & 31.578 & 4.380 & \textbf{0.977} \\
          & Throughput & 12.13 & 5.26 & 16.37 & 17.29 & 2.70 \\

        \addlinespace[1pt]
        \multirow[t]{3}{*}{B1}
          & Size & 320 & 320 & 320 & 320 & 319 \\
          & ARE & 10.105 & 10.139 & 10.132 & 1.281 & \textbf{0.981} \\
          & Throughput & 12.12 & 8.76 & 16.25 & 16.89 & 2.86 \\

        \addlinespace[1pt]
        \rowcolor{gray!10}
            Shrink \mbox{A2 $\to$ A3}
            & Latency
            & --\rlap{$^d$}
            & --\rlap{$^d$}
            & $1.2\,/\,21.0\,/\,21.9$
            & $6.9\,/\,25.9\,/\,26.3$
            & $14.0\,/\,33.3\,/\,34.0$ \\

        \addlinespace[1pt]
        \multirow[t]{3}{*}{A3}
          & Size & -- & -- & 192 & 192 & 191 \\
          & ARE & -- & -- & 101.629 & 9.057 & \textbf{0.998} \\
          & Throughput & -- & -- & 9.14 & 11.14 & 2.99 \\

        \addlinespace[1pt]
        \rowcolor{gray!10}
            Merge \mbox{A3, B1 $\to$ C1}
            & Latency
            & --
            & --
            & --
            & $9.1\,/\,230.5\,/\,236.6$
            & $57.6\,/\,329.5\,/\,341.2\smash{^e}$ \\

        \addlinespace[1pt]
        \multirow[t]{3}{*}{C1}
          & Size & -- & -- & -- & 368 & 511 \\
          & ARE & -- & -- & -- & 56.352 & \textbf{0.993} \\
          & Throughput & -- & -- & -- & 17.24 & 2.63 \\

        \addlinespace[1pt]
        \rowcolor{gray!10}
            Partition \mbox{C1 $\to$ D1, E1}
            & Latency
            & --
            & --
            & --
            & --
            & $66.2\,/\,286.4\,/\,309.6\smash{^f}$ \\

        \addlinespace[1pt]
        \multirow[t]{2}{*}{D1}
          & Size & -- & -- & -- & -- & 383 \\
          & ARE & -- & -- & -- & -- & \textbf{1.000} \\

        \addlinespace[1pt]
        \multirow[t]{2}{*}{E1}
          & Size & -- & -- & -- & -- & 127 \\
          & ARE & -- & -- & -- & -- & \textbf{1.002} \\
        \bottomrule
    \end{tabularx}
    \\[\tablefootnotesep]
    \footnotesize
    \justifying
    \noindent
    $^a$DCMS requires each added layer to be larger than the preceding layer, so cannot expand from \qty{256}{\kib} to \qty{512}{\kib}.
    \enskip\smash{$^b$}CM-SKTC cannot expand; it remains at \qty{256}{\kib} in A2.
    \enskip$^c$ES supports coarse-grained expand only, and cannot fully occupy the budget.
    \enskip\smash{$^d$}DCMS and GS cannot shrink below their initial \qty{256}{\kib} size; subsequent stages are not executed.
    \enskip$^e$At the same memory budget, \algoname{} has higher distributed communication cost due to KLL serialization (using~\cite{apacheDataSketchesKLLCpp}) requiring inclusion of additional metadata which increases transmission size.
    \enskip\smash{$^f$}Only \algoname{} supports partitioning.
\end{table}

\subsection{\expNameEndToEnd{}} \label{sec:eval:endtoend}
To study the benefits and trade-offs of \algoname{} in long-lived, real-world deployments that require adaptability, user control, consistent timeliness, and accuracy, we implement a proof-of-concept pipeline that could execute any DAG (the method is described in \autoref{tab:eval:overview}) and use the \hyperlink{box:motivating}{distributed network monitoring use case} (\autoref{fig:rsk:dag}) as a representative instantiation for the evaluation.
Results are shown in \autoref{tab:eval:endtoend}.
\algoname{} is the only design that executes the entire pipeline, whereas other baselines eventually halt when an unsupported operation cannot be omitted without violating resource budgets (\autoref{tab:eval:endtoend} footnotes). 
Specifically, although DCMS and CM-SKTC disregard the unsupported expansion to A2 by staying at \qty{256}{\kib}, DCMS and GS halt at A3 because they cannot shrink to a \qty{192}{\kib} budget; CM-SKTC halts at the merge into C1; and ES halts when partitioning C1.
In terms of accuracy, \algoname{} consistently maintains the highest accuracy throughout the execution, while baselines see significant degradation both during updates (e.g., ARE for CM-SKTC in A2 relative to A1) and structure-defining operations (e.g., merging ES increases ARE from \num{9.057} and \num{1.281} in the inputs to \num{56.352} in C1).
Similarly, \algoname{} demonstrates stable
throughput, whereas both CM-SKTC and ES see significant drops after shrink operations (\qty{44}{\percent} for CM-SKTC, \qty{36}{\percent} for ES) and can decrease further with additional shrinks (\autoref{fig:eval:resize}).
\algoname{} is always able to make full use of the memory budget, whereas baselines with limited resizability need to leave available memory unused (e.g., DCMS, CM-SKTC and ES in A2, and ES in C1).
Latency for ES is lower in local configurations, but the relative difference in distributed systems is much smaller due to (de-)serialization and communication overheads.
Under network contention from background traffic, \algoname{}'s distributed operation latencies remain stable, increasing only modestly as the compact sketch payloads consume only a small fraction of the available bandwidth.

\subsection{Takeaways and Discussion}
\label{sec:eval:takeaway-and-discussion}

The evaluation demonstrates that \algoname{}, which provides novel critical structural flexibility
for data summaries,
achieves substantially better accuracy than all baselines and sustains throughput of millions of operations per second (sufficient for many workloads).
Unlike baselines whose throughput degrades after resizing, \algoname{} maintains stable throughput across operations and modest latency increases under network contention, though its capabilities do incur some throughput and latency overhead.
The overhead stems from maintaining \sketchHeight{} per-bucket KLLs on every update.
Since KLL is a full quantile summary and may be richer than required, whether a lighter summary can achieve similar accuracy at lower cost is an interesting follow-up question.

Further, a motivation for \algoname{} in \autoref{sec:intro} is the need for elasticity in parallelized sketching; a future fusion of these techniques would boost throughput.
\algoname{} offers the primitives for structural flexibility; selecting \emph{when} and \emph{by how much} to invoke them, considering gains and trade-offs in both sequential and parallel settings under stress cases (frequent churn, oscillation, heterogeneous workers, long-lived applications) is an avenue for further research.

\section{Other Related Work}
\label{sec:relwork}
Dynamic resizing has received considerable attention in approximate membership testing.
Representatives include CCF and I2CF~\cite{luoConsistentCuckooFilter2019,luoCapacityElasticCuckooFilter2021}, BECF~\cite{zhangBucketLevelElasticCuckoo2025}, and InfiniFilter~\cite{dayanInfiniFilterExpandingFilters2023}.
The first two use consistent hashing, as does \algoname{}, but the resizing problem is different in the two settings.
Cuckoo filters keep per-item fingerprints in buckets, so the affected entries are known and can be moved directly.
A frequency sketch's bucket stores only an aggregate count, not how much of the count belongs to it.
\algoname{} closes this gap with mechanisms as elaborated in the article that have no counterpart in the membership-filter literature.

\section{Conclusions}
\label{sec:conclusion}

\algoname{}
delivers three critical properties---\emph{resizability}, \emph{enhanced mergeability}, and \emph{partitionability}---for matrix-based sketches.
Moreover, this work also lays the foundation for analyzing approximation error in dynamic distributed sketches through the \emph{instance provenance DAG}, a
framework that enables users to  estimate and bound cumulative errors across sequences of operations, and dynamically derive the new effective bound after arbitrary structural changes.
Empirically, \algoname{} demonstrates high accuracy and competitive throughput, validating its practicality.

Overall, the blueprint for transforming rigid, matrix-based sketches into resizable, partitionable structures with enhanced mergeability provided by \algoname{} paves the way for a new generation of adaptive approximate query processing systems with seamless elastic scaling and rebalancing.

\begin{acks}
The work is supported by the EU Horizon Europe \grantsponsor{mcdn}{Marie Skłodowska-Curie Doctoral Network}{https://marie-sklodowska-curie-actions.ec.europa.eu/} RELAX-DN (Grant No.~\grantnum{mcdn}{101072456}); the \grantsponsor{vr}{Swedish Research Council}{https://www.vr.se/} (``EPITOME'', \grantnum{vr}{2021-05424}); \grantsponsor{energimyndigheten}{Swedish Energy Agency}{https://www.energimyndigheten.se/} SESBC (TANDEM, \grantnum{energimyndigheten}{2021-035871/IEM2022-08}); and Chalmers AoA Energy (``INDEED'') \& Production (``Scalability, Big Data and AI'').
\end{acks}

\clearpage
\bibliographystyle{ACM-Reference-Format}
\bibliography{refs-manual,refs-zotero}

\ifincludeappendix
\clearpage
\appendix
\section{Proofs}
\label{app:proofs}

\begin{proof}[Proof of \autoref{lem:error-reference-operations}]
We consider an arbitrary item \dataKey{} in row $i$ and prove the cases in order.

\textit{Data Processing.}
By \autoref{lem:expected-bucket-load}, if instance \sketchInst{id} has width $\sketchWidth_{\mathit{id}}$ and processes \deltaStreamWeight{id} items during this period, the expected collision-load increment in \dataKey{}'s bucket is at most $2 \deltaStreamWeight{id} / (\sketchWidth_{\mathit{id}}+1)$.
This increment is the processing error reference, and therefore $\expectedValue{\deltaErrorRef{i}{\dataKey{}}{id}} \le 2\deltaStreamWeight{id} / (\sketchWidth_{\mathit{id}}+1)$.

\textit{Expand.}
The \rskResize{} operation with $\sketchWidthNew > \sketchWidth$ adds $\sketchWidthNew - \sketchWidth$ new boundary points to each row's consistent hash ring, which splits some existing buckets into smaller segments.
There is no re-hashing, random sampling, or compaction that occurs during this process.
Since the original hash values are preserved and no new compaction is performed, the operation introduces no new estimation errors beyond those already present in the old KLL sketches.
Although the collision load \bucketCount{i}{\dataKey{}}{id'} may decrease (as items redistribute to finer buckets), the existing KLL compaction errors from prior compactions remain unchanged.
Thus, $\deltaErrorRefOp{i}{\dataKey{}}{\mathit{id}}{\mathit{id}'} = 0$.
In fact, it could reduce errors for future data processing since less contention in buckets leads to less compaction.

\textit{Shrink.}
The \rskShrink{} operation removes $\sketchWidth - \sketchWidthNew$ boundary points, which merges some buckets together.
Let $\streamLength_{\mathit{id}}$ denote the total number of items processed by instance \sketchInst{id} before the shrink.
By \autoref{lem:expected-bucket-load}, before shrink, the expected collision load in \dataKey{}'s bucket is $2(\streamLength_{\mathit{id}}-\frequencyId{id}{\dataKey{}})/(\sketchWidth+1)$; after shrink it is $2(\streamLength_{\mathit{id}}-\frequencyId{id}{\dataKey{}})/(\sketchWidthNew+1)$.
Their difference is at most $2\streamLength_{\mathit{id}}(1/(\sketchWidthNew+1) - 1/(\sketchWidth+1))$.
This increase in collision load causes additional KLL compaction when the KLL sketches are merged (via \kllMerge{} operation), which introduces additional error reference proportional to the collision-load increment.
Thus, $\expectedValue{\deltaErrorRefOp{i}{\dataKey{}}{\mathit{id}}{\mathit{id}'}} \le 2\streamLength_{\mathit{id}}(1/(\sketchWidthNew+1) - 1/(\sketchWidth+1))$.

\textit{\rskMerge{}.}
Let $\streamLength_{1}$ and $\streamLength_{2}$ denote the total number of items processed by the two input instances.
As established in the expansion case above, expanding both sketches to width $\sketchWidth_{1} + \sketchWidth_{2}$ introduces no additional error reference.
After expansion, both inputs use the same union ring, meaning the bucket containing \dataKey{} corresponds to the same interval (i.e., same bucket) in both expanded sketches and in the merged sketch.
The merge operation combines exactly these two corresponding buckets without incorporating any other intervals.
Thus, the expected collision load in \dataKey{}'s merged bucket in the merged sketch is the sum of the expected collision loads in these two input buckets.
Therefore, the merge introduces zero additional expected error reference:
$\expectedValue{\deltaErrorRefOp{i}{\dataKey{}}{(\mathit{id}_1, \mathit{id}_2)}{\mathit{id}'}} = 0$.

\textit{Partition.}
The \rskPartition{} operation uses reversible hashing to recover fingerprints $\partition = \hashPart{\dataKey{}}$ for each item, then partitions items based on whether $\partition < \mathit{split\_point}$, where $\mathit{split\_point}$ splits $\sketchInst{id}$'s fingerprint range proportionally to $\sketchWidth_1$ and $\sketchWidth_2$ ($\sketchWidth_1 + \sketchWidth_2 = \sketchWidth$).
By the uniform distribution property of \hashPart{},
the expected number of other items assigned to descendant $j$ is $\sketchWidth_j\big(\streamLength_{\mathit{id}}-\frequencyId{id}{\dataKey{}}\big)/\sketchWidth$.
Before partition, by \autoref{lem:expected-bucket-load}, the expected collision-load bound is $2\big(\streamLength_{\mathit{id}}-\frequencyId{id}{\dataKey{}}\big)/(\sketchWidth+1)$.
For \dataKey{} assigned to descendant $j$, the expected
collision-load bound after partition is at most $\frac{2\sketchWidth_j(\streamLength_{\mathit{id}}-\frequencyId{id}{\dataKey{}})}{\sketchWidth(\sketchWidth_j+1)}$, which is at most $\frac{2(\streamLength_{\mathit{id}}-\frequencyId{id}{\dataKey{}})}{\sketchWidth+1}$ since $\sketchWidth_j \le \sketchWidth$.
Thus, partitioning does not increase the expected collision-load bound.
Therefore, for each descendant $j\in\{1,2\}$, the partition introduces zero additional expected error reference:
$\expectedValue{\deltaErrorRefOp{i}{\dataKey{}}{\mathit{id}}{\mathit{id}_{j}}} = 0$.
\end{proof}

\begin{proof}[Proof Sketch of \autoref{thm:dynamic-resketch}]
For row $i$, the cumulative error reference upper-bounds the current collision load, so the KLL's total mass is at most $\frequencyId{id}{\dataKey{}} + \errorRefTotal{i}{\dataKey{}}{id}$.
Thus, by \autoref{lem:kll-frequency-error}, the KLL sketch satisfies $\big|\frequencyEstId{i}{\dataKey{}} - \frequency{\dataKey{}}\big| \le 2\kllEps \cdot \big(\frequencyId{id}{\dataKey{}} + \errorRefTotal{i}{\dataKey{}}{id}\big)$ with probability $1 - 2\kllDelta$,
where the two terms account for \dataKey{}'s own frequency and the cumulative collision-error reference, respectively.
By \autoref{def:error-reference} and \autoref{lem:error-reference-operations}, we have:
\[
\expectedValue{\errorRefTotal{i}{\dataKey{}}{id}} \le \sum_{\mathit{id}' \in \processingPeriods{id}} \frac{2\deltaStreamWeight{id'}}{\sketchWidth_{\mathit{id}'}+1} + \sum_{\substack{(\mathit{id}' \to \mathit{id}'') \in \structureOps{id} \\ \text{is \rskShrink}}} \left(\frac{2\streamLength_{\mathit{id}'}}{\sketchWidth_{\mathit{id}''}+1} - \frac{2\streamLength_{\mathit{id}'}}{\sketchWidth_{\mathit{id}'}+1}\right).
\]
In the following, we apply the methodology in the proof of \autoref{thm:static-resketch}. Note that the row-$i$ estimate ``fails'' if either:
\begin{enumerate*}
\item the KLL's frequency estimation ``fails'' internally (with probability $\le 2\kllDelta$, by \autoref{lem:kll-frequency-error}), or
\item the KLL ``succeeds'', but the cumulative error reference is so high that the KLL-frequency estimation bound exceeds the targeted bound, i.e.,
$2\kllEps \cdot \big(\frequencyId{id}{\dataKey{}} + \errorRefTotal{i}{\dataKey{}}{id}\big)\allowbreak > \varepsilon\streamLength_{\mathit{id}}$.
\end{enumerate*}
Setting $\kllEps \le \varepsilon/4$ implies
$2\kllEps \cdot \frequencyId{id}{\dataKey{}} \le \varepsilon \streamLength_{\mathit{id}}/2$, since $\frequencyId{id}{\dataKey{}} \le \streamLength_{\mathit{id}}$.
By Markov's inequality,
$\Pr\big[2\kllEps \cdot \errorRefTotal{i}{\dataKey{}}{id} \ge \varepsilon \streamLength_{\mathit{id}}/2\big] \le \frac{4\kllEps \cdot \expectedValue{\errorRefTotal{i}{\dataKey{}}{id}}}{\varepsilon \streamLength_{\mathit{id}}}$.
Let $Q$ denote the left-hand side of the inequality targeted in the theorem statement.
Then $\expectedValue{\errorRefTotal{i}{\dataKey{}}{id}} \le 2Q$.
Substituting $Q \le \frac{\varepsilon \streamLength_{\mathit{id}}}{96\kllEps}$, we get:
$\Pr[\text{(2)}] \le \frac{4\kllEps \cdot 2 (\varepsilon \streamLength_{\mathit{id}} / (96\kllEps))}{\varepsilon \streamLength_{\mathit{id}}} = \frac{1}{12}$.
Thus, $P_{\text{row\_fail}} \le 2\kllDelta + 1/12$.
Setting $\kllDelta = 1/6$ gives $P_{\text{row\_fail}} \le 5/12 < 1/2$.
Taking the median of $\sketchHeight = \bigO\big(\log(1/\delta)\big)$ independent row estimates, \autoref{lem:median-amplification} ensures the estimate succeeds with probability $\ge 1-\delta$.
\end{proof}

\fi

\end{document}